\documentclass[11pt]{article}

\usepackage[a4paper,margin=2.6cm]{geometry}
\usepackage[T1]{fontenc}
\usepackage{lmodern}
\usepackage{amsmath,amssymb,amsthm}
\usepackage{mathtools}
\usepackage{booktabs}
\usepackage{tabularx}
\usepackage{longtable}
\usepackage{array}
\usepackage{enumitem}
\usepackage[hidelinks]{hyperref}
\usepackage{aliascnt}
\usepackage{etoolbox}
\usepackage[capitalise,noabbrev]{cleveref}

\usepackage{tikz}

\newtheorem{theorem}{Theorem}
\newaliascnt{lemma}{theorem}
\newtheorem{lemma}[lemma]{Lemma}
\aliascntresetthe{lemma}
\crefname{lemma}{Lemma}{Lemmas}
\newaliascnt{corollary}{theorem}
\newtheorem{corollary}[corollary]{Corollary}
\aliascntresetthe{corollary}
\crefname{corollary}{Corollary}{Corollaries}
\newaliascnt{proposition}{theorem}
\newtheorem{proposition}[proposition]{Proposition}
\aliascntresetthe{proposition}
\crefname{proposition}{Proposition}{Propositions}
\theoremstyle{definition}
\newaliascnt{definition}{theorem}
\newtheorem{definition}[definition]{Definition}
\aliascntresetthe{definition}
\crefname{definition}{Definition}{Definitions}
\theoremstyle{remark}
\newaliascnt{remark}{theorem}
\newtheorem{remark}[remark]{Remark}
\newcommand{\remarkend}{\leavevmode\unskip\penalty9999 \hbox{}\nobreak\hfill\quad\hbox{$\lrcorner$}}
\AtBeginEnvironment{remark}{\pushQED{\remarkend}}
\AtEndEnvironment{remark}{\popQED}
\aliascntresetthe{remark}
\crefname{remark}{Remark}{Remarks}
\crefname{appendix}{Appendix}{Appendices}

\DeclareMathOperator{\poly}{poly}
\DeclareMathOperator{\Var}{Var}
\DeclareMathOperator{\Cov}{Cov}
\newcommand{\Ring}{R}
\newcommand{\Z}{\mathbb{Z}}
\newcommand{\E}{\mathbb{E}}
\newcommand{\one}{\mathbf{1}}
\newcommand{\bits}{\{0,1\}}
\newcommand{\SAT}{\textnormal{\textsc{3-SAT}}}
\newcommand{\kSAT}{\textnormal{\#$k$-\textsc{SAT}}}
\newcommand{\rowo}{\mathrm{row}}
\newcommand{\colo}{\mathrm{col}}
\newcommand{\cI}{\mathcal{I}}
\newcommand{\cC}{\mathcal{C}}
\newcommand{\Dom}{\mathrm{Dom}}
\newcommand{\wt}{\mathrm{wt}}
\newcommand{\Trow}{T_{\mathrm{row}}}
\newcommand{\Tcol}{T_{\mathrm{col}}}
\newcommand{\Lrow}{\Lambda_{\mathrm{row}}}
\newcommand{\Lcol}{\Lambda_{\mathrm{col}}}

\title{A Refutation of \#ETH via Ring CSPs,\\ and Its Algorithmic Consequences}
\author{Serge Gaspers\\[2pt]\small UNSW Sydney, Australia}
\date{}

\begin{document}
\maketitle

\begin{abstract}
  We generalize the recent subexponential-time algorithms for \#k-SAT to Ring CSPs. We start with a short proof that implies the refutation of \#ETH, then recover the running times of the original algorithms, and analyse the algorithmic consequences in terms of simplicity and generality.

  A Ring CSP gives every constraint a
  function into a commutative ring, and its partition function sums
  their product over all assignments.
  The width of a constraint is the sum of the logarithms of its domain sizes.
  Our fastest algorithm computes the partition function of an instance whose constraint
  widths are at most $B$ and sum to $L$ using
  $2^{O(L/\sqrt{\log(2+L/B)})}$ operations in polynomial space, with a decomposition of the crossing test that
  needs no division.
  This decomposition also writes the product of two sums of $N$ squares
  as a sum of $N^{\sqrt2+o(1)}$ products of two bilinear forms with
  integer coefficients, an identity that holds over every commutative ring.

  Several problems have simpler
  reductions to Ring CSPs than to CNF formulas, and we give a toolkit for
  such reductions. Among its applications, the chromatic number of a
  graph is computed in time subexponential in its number of edges. For
  integer weights, we give deterministic algorithms whose running times
  are polynomial in the largest weight: for \textsc{Weighted $k$-Set
  Cover}, in the running time previously known without weights; for
  \textsc{TSP} on digraphs of any density, in time subexponential in the
  number of vertices; and for \textsc{Maximum-Weight $d$-Set Packing}, in
  time subexponential in the solution size and in polynomial space, which
  partially answers an open question of Kundu, Panolan, Saurabh and
  Zehavi. Finally, for quantum circuits with $m$ gates, each acting on a
  bounded number of qubits, we compute the amplitudes exactly when the
  entries of the gates lie in a fixed number field, and within any given
  additive error $\varepsilon$ for gates of operator norm at most~$1$ whose entries can
  be approximated efficiently,
  in time $2^{O(m/\sqrt{\log m})}$ times a polynomial in the input size and
  $\log(1/\varepsilon)$.
\end{abstract}

\section{Introduction}\label{sec:intro}

A Ring CSP, in the sense of Scott and Sorkin~\cite{ScottSorkin2009}, is a constraint satisfaction problem
whose constraints take values in a commutative ring; its partition function
sums, over all assignments, the product of the values of the constraints,
and counting the satisfying assignments of a formula is a special case.
\Cref{thm:rcsp} computes the partition function with a number of
operations that is subexponential in the total width of the instance when
its constraints have bounded width. Together with the counting sparsification lemma, this gives
a short proof that for every fixed $k$ and every
$\delta>0$ the satisfying assignments of a $k$-CNF formula on $n$ variables
can be counted in time $O(2^{\delta n})$ (\cref{cor:main}), which refutes
the Exponential Time Hypothesis and its counting version.

Algorithms for \SAT{} with running time $2^{o(n)}$ were first claimed in
October 2026 in two preprints, one by OpenAI~\cite{OpenAI2026ETH} and the other by
Anthropic~\cite{Claude2026ETH}; we call them the
OpenAI ETH preprint and the Anthropic ETH preprint. We follow the
Anthropic route.

\paragraph{Ring CSPs.}
Let $\Ring$ be a commutative ring with multiplicative identity~$1$. An \emph{instance} $\cI$ of Ring CSP over
$\Ring$~\cite{ScottSorkin2009} consists of a finite set $X$ of variables,
each $x\in X$ with a finite domain $\Dom_x$, and a finite set $\cC$ of
constraints. Each constraint $c$ has a \emph{scope} $S_c\subseteq X$ and a
\emph{constraint function} $f_c\colon\Dom(S_c)\to\Ring$, where
$\Dom(S)=\prod_{x\in S}\Dom_x$ is the set of assignments to $S\subseteq X$.
The \emph{partition function} of $\cI$ is
\[
  Z(\cI)=\sum_{\varphi\in \Dom(X)}\ \prod_{c\in\cC}f_c(\varphi|_{S_c}).
\]
This is the weighted counting CSP with weights in $\Ring$.

Our logarithms are binary, and subscripts of $O(\cdot)$ name the
parameters on which the hidden constant depends.
The \emph{width} of a
variable $x$ is $w(x)=\log|\Dom_x|$, the width of a set $S$ of variables is
$w(S)=\sum_{x\in S}w(x)=\log|\Dom(S)|$, and the width of a constraint $c$ is
$w(c)=w(S_c)$; if all domains have size $d$, this is $|S_c|\log d$, and for
Boolean variables it is the arity $|S_c|$ of~$c$. The
\emph{total width} of $\cI$ is $\sum_{c\in\cC}w(c)$. Brute force computes $Z(\cI)$ with
$2^{w(X)}$ operations, up to a polynomial factor.

\begin{theorem}\label{thm:rcsp}
  For every $\varepsilon>0$ there is a constant $C_\varepsilon\ge1$ such that the
  partition function of an instance of Ring CSP with total width $L$ and
  largest constraint width $B$ can be computed with
  $C_\varepsilon^{\,B}\,2^{\varepsilon L}$ operations.
\end{theorem}

Operations are defined in \cref{sec:model}.

\paragraph{ETH and \#ETH.}
Let $k\ge2$ be an integer. A \emph{$k$-CNF formula} is a set of clauses, each
a disjunction of at most $k$ literals; \kSAT{} asks for the number $\#F$ of
satisfying assignments of a $k$-CNF formula~$F$. Let $F$ have $n$ variables
and $m$ clauses, and let $\cI_F$ be the instance
of Ring CSP over $\Z$ with the variables of $F$, each with domain $\bits$, and one
constraint for each clause, whose function is $1$ on the assignments that
satisfy the clause and $0$ on the others. Then $Z(\cI_F)=\#F$, the constraint
widths are at most $k$, and the total width is at most $km$.
The sparsification lemma of Impagliazzo, Paturi and
Zane~\cite{ImpagliazzoPaturiZane2001}, in its counting
version~\cite{DellEtAl2014}, reduces the general case to $m=O(n)$
(\cref{lem:lemmaA}), where \cref{thm:rcsp} applies with $B=k$ and $L=O(n)$.

\begin{corollary}\label{cor:main}
  For every integer $k\ge2$ and every $\delta>0$, \kSAT{} on $n$ variables can
  be solved in time $O_{\delta,k}(2^{\delta n})$.
\end{corollary}

The Exponential Time Hypothesis (ETH) of Impagliazzo and
Paturi~\cite{ImpagliazzoPaturi2001} asserts that for some $c>0$ no algorithm
solves \SAT{} on $n$ variables in time $O(2^{cn})$, and its counting version
\#ETH~\cite{DellEtAl2014} asserts the same for counting the satisfying
assignments. Since $F$ is satisfiable exactly when $\#F>0$, \cref{cor:main}
contradicts both.

\paragraph{Further contributions.}
\begin{itemize}
  \item \emph{Running time.} We prove the bound of
    $2^{O(L/\sqrt{\log(2+L/B)})}$ operations for Ring CSPs
    (\cref{thm:rcsp-sqrt}) by a decomposition of the crossing test of
    \cref{sec:overview}, on variables of width~$\lambda$, into a polynomial
    number of pieces with integer values; for every piece, the logarithms
    of its ranks across the two cuts sum to at most $2\sqrt2\,\lambda$ up
    to lower-order terms (\cref{lem:pieces}). The decomposition uses no
    division.
  \item \emph{Sums of squares.} For every integer $N\ge1$,
    \cref{lem:pieces} writes $(\sum_{i=1}^NX_i^2)(\sum_{i=1}^NY_i^2)$ as a
    sum of $N^{\sqrt2+o(1)}$ products of two bilinear forms with integer
    coefficients, with an explicit $o(1)$, over every commutative ring
    (\cref{thm:sum-squares}, for powers of two, from which the other~$N$
    follow by setting indeterminates to~$0$). \Cref{rem:sum-squares}
    compares it with the bounds of Hrube\v{s}~\cite{Hrubes2024} and of
    Siemaszko~\cite{Zenodo24024689}.
  \item \emph{Weighted counting in the number of variables.} For a
    $k$-CNF formula on $n$ variables, we compute the sum over its
    satisfying assignments of products of constraints of width at most $k$
    and total width $O(n)$, with values in any commutative ring in which
    $2^\nu=0$ for some $\nu=O(n)$, with
    $2^{O_k(n\log\log n/\sqrt{\log n})}$ operations
    (\cref{thm:weighted-rate}). This generalises counting the satisfying
    assignments, which both preprints do within this
    bound~\cite{Claude2026ETH,OpenAI2026ETH}.
  \item \emph{Toolkit.} \Cref{sec:toolkit} collects ready-to-use bounds
    (\cref{tab:toolkit}), in which integer costs enter as exponents of an
    indeterminate and multiply the running time only by a factor polynomial
    in the largest cost (\cref{tab:weighted}); unlike encodings into CNF
    formulas, they need no counter circuits for sizes and weights. Among
    them, \cref{cor:value} decides every bounded-arity constraint
    satisfaction problem with nonnegative integer costs parameterised by
    the value, and \cref{cor:large-constraints} counts over every
    commutative ring for constraints of arity up to $n^{1-\alpha}$; our algorithms use space
    polynomial in the input size and in the bit length of a ring element,
    and for integer costs, written in binary, polynomial in the input
    size, with the exceptions named in \cref{prop:space} and after its proof.
  \item \emph{Sparsification.} One container lemma with a short proof
    (\cref{prop:containers}, after Koana, Kumabe and
      Nederlof~\cite{KoanaKumabeNederlof2026} and with heavy elements as in
      Ajaykrishnan, Lokshtanov, Saurabh and
    Xue~\cite{AjaykrishnanEtAl2026Hamiltonicity}) gives the
    sparsifications of our applications, including one for weighted
    packing that runs in polynomial space (\cref{prop:packing-sparsify}).
    The container lemma of Campos and Samotij~\cite{CamposSamotij2026} gives
    \cref{lem:lemmaA} again, with a weaker bound on the occurrences that
    suffices for \cref{thm:weighted-rate}.
  \item \emph{Applications.} \Cref{sec:applications} treats weighted
    \textsc{$k$-Set Cover}, whose least weight we compute in the running
    time in which Koana, Kumabe and
    Nederlof~\cite{KoanaKumabeNederlof2026} compute the least size of a
    cover, times a factor polynomial in the largest weight~$W$, and in
    space polynomial in the input size and in $\log W$
    (\cref{thm:setcover}); \textsc{Maximum-Weight
    $d$-Set Packing} and \textsc{Max $k$-Coverage} with integer weights,
    deterministically and in polynomial space (\cref{thm:packing}), which
    partially answers an open question of Kundu, Panolan, Saurabh and
    Zehavi~\cite{KunduPanolanSaurabhZehavi2026Packing}, whose algorithm
    needs constant weights and stores lists of packings of superpolynomial
    length; the chromatic
    number of a graph with $m$ edges in time
    $2^{O(m\log\log m/\sqrt{\log m})}$ (\cref{cor:chromatic});
    \textsc{TSP} on digraphs of any density with integer arc weights
    (\cref{thm:tsp}), deterministically, in time subexponential in the
    number of vertices and polynomial in the largest weight; and
    amplitudes of quantum circuits with arbitrary
    gates whose entries can be approximated efficiently
    (\cref{thm:circuits}). \Cref{tab:further} lists further consequences; each is faster, more
    general or, given the toolkit, simpler than in the papers that derive
    it from the preprints.
\end{itemize}
\Cref{sec:related} compares these results in detail with the preprints
and with other related work.
A Lean development~\cite{GaspersRingCSPRepository} proves all formal
statements of this paper; see \cref{app:lean} for details.

\section{Preliminaries}\label{sec:rcsp}

We write $[t]=\{1,\dots,t\}$ for an integer $t\ge0$, and $\one[\cdot]$ for
the indicator of a statement: $1$ if the statement is true and $0$
otherwise.

\subsection{Model of computation}\label{sec:model}

Our algorithms are deterministic, except those with one-sided error of
\cref{cor:parity-isolation,prop:tsp-randomised} and of the rows of
\cref{tab:further} that use \cref{cor:parity-isolation}. The algorithms
over an arbitrary ring, such as those of
\cref{thm:rcsp,prop:rcsp-rate,thm:rcsp-sqrt}, and the constants in their
bounds do not depend on the ring, which is accessed only through additions
and multiplications, starting from $0$, $\pm1$ and values of constraint
functions; for \cref{thm:weighted-rate} the same holds among the rings
with $2^\nu=0$ for a given~$\nu$. We use two measures of cost.

Over an arbitrary ring we count \emph{operations}: the steps of a
random-access machine on which a ring operation and an evaluation of a
constraint function of the input, given as a table or by an oracle, are
single steps, and arithmetic on $b$-bit integers takes $\poly(b)$ steps.
Statements over an arbitrary ring bound this number. The \emph{running
time} is the usual bit complexity on a concrete input, such as a formula
or an instance over $\Z/2^N\Z$ for an integer $N\ge1$; \cref{rem:cost}
converts operations into running time. Integers are mapped into $\Ring$ by the ring homomorphism
$\Z\to\Ring$, so an instance over $\Z$ is also an instance over~$\Ring$.

Widths are logarithms of positive integers and are never rounded. Where an
algorithm compares sums of widths, or rounds up a bound that combines
widths, integers and the constant $\log12$ with rational coefficients, it
decides an inequality between products of integer powers of positive
integers, in exact integer arithmetic. The rounding in the proof of
\cref{lem:amplify-pieces} combines integers with $\sqrt2$ and is decided
by squaring.

\begin{remark}[from operations to running time]\label{rem:cost}
  If each ring operation and each evaluation of a constraint function takes
  time at most $t_{\mathrm{op}}\ge1$, an algorithm runs in time $O(t_{\mathrm{op}})$
  times its number of operations.
  For an integer $N\ge1$,
  a ring operation in $\Z/2^N\Z$ takes time $\poly(N)$. A factor polynomial in the input size is absorbed
  into bounds of the form $2^{O(f)}$ with $f$ at least the logarithm of the
  input size, and, for a parameter $n$ and an input of size $2^{o(n)}$,
  into bounds $O_\delta(2^{\delta n})$ for every $\delta>0$.
\end{remark}

\paragraph{Reduced instances.}
Let $L$ be the total width of an instance and $B$ its largest constraint
width. If some domain is empty, the partition function is~$0$. Otherwise we
remove the variables whose domain has one element, the variables in no
scope and the constraints with empty scope; the partition function is that
of the reduced instance times the product of the domain sizes of the
removed variables in no scope and of the values of the removed constraints.
If no constraint is left, the reduced instance has partition function~$1$.
Otherwise $\cC\neq\emptyset$, $S_c\neq\emptyset$ for every $c\in\cC$, and
$|\Dom_x|\ge2$ and $x\in\bigcup_{c\in\cC}S_c$ for every $x\in X$, so
$w(x)\ge1$ for every $x$ and
\[
  |S_c|\le w(c)\ \ (c\in\cC),\qquad B\ge1,\qquad |X|\le w(X)\le L,\qquad |\cC|\le L .
\]
Our bounds on operations and running times are stated for the reduced
instance. Reading the input, which lists the variables and gives the
constraint functions as tables, removing the parts that do not affect the
answer (the parts above; for formulas, variables in no clause, repeated
  clauses and clauses with complementary literals; for costs, constraints of
cost identically zero) and multiplying
by the factor of the removed parts add a number of operations linear in the
input size, which our statements do not repeat.

\subsection{Formulas and sparsification}\label{sec:formulas}

The proof of \cref{cor:main} reduces a $k$-CNF formula to formulas with
$O(n)$ clauses by the counting form of the sparsification lemma.

\begin{lemma}[counting sparsification \cite{DellEtAl2014}]\label{lem:lemmaA}
  For every integer $k\ge2$ there are a computable function $\gamma_k$ with
  positive integer values and an algorithm that, given a $k$-CNF formula $F$ on $n\ge1$ variables and
  $\varepsilon\in\{2^{-1},2^{-2},\dots\}$, outputs, in time
  $2^{\varepsilon n}(n/\varepsilon)^{O_k(1)}$, a list $F_1,\dots,F_t$ of $k$-CNF
  formulas on the variables of $F$, each with at most $\gamma_k(\varepsilon)\,n$
  clauses. Every satisfying assignment of $F$ satisfies exactly one $F_i$,
  and no other assignment satisfies any~$F_i$.
\end{lemma}

Appendix~A of the OpenAI
ETH preprint~\cite{OpenAI2026ETH} proves a version with explicit constants, for
every clause width, including the disjointness and the uniformity in
$\varepsilon$: in its Lemma~6.3, there are
$2^{\varepsilon n}(n/\varepsilon)^{O_k(1)}$ formulas, the branching tree
that produces them has depth $(n/\varepsilon)^{O_k(1)}$, and
\begin{equation}\label{eq:occurrences}
  \text{every variable occurs in at most }
  O_k\bigl((\varepsilon^{-1}\log(2/\varepsilon))^{k-1}\bigr)
  \text{ clauses of each }F_i .
\end{equation}
We rely on that proof for the disjointness, which the counting results
such as \cref{cor:main} need, and for the bound on the occurrences, which
\cref{thm:weighted-rate} needs. \Cref{sec:sparsify-clauses} shows how to derive both, with
a weaker bound on the occurrences, based on the container lemma of Campos and
Samotij~\cite{CamposSamotij2026}. The uniformity in $\varepsilon$ is not
needed in the proof of \cref{cor:main}, which uses one value
of~$\varepsilon$.

\subsection{Read-twice instances}\label{sec:read-twice}

The \emph{degree} of a variable is the number of scopes that contain it, and
an instance is \emph{read-twice} if every variable has degree two. For
distinct constraints $a,b$ of a read-twice instance let
$w(a,b)=w(S_a\cap S_b)$ be the width of the variables that they share. Then
$w(a)=\sum_{b\neq a}w(a,b)$, and the variable set $X$ of the instance has
width $w(X)=\sum_{\{a,b\}}w(a,b)$, half the total width. The bound $\lambda$ of the normal form
(\cref{sec:normal}) is an integer, rounded up where it is chosen.

\begin{lemma}[read-twice form]\label{lem:readtwice}
  Let $\cI$ be an instance of Ring CSP with constraints $c_1,\dots,c_m$ and total
  width~$L$. There is a read-twice instance $\cI'$ with constraints
  $c'_1,\dots,c'_m$ and variable set $X'$ such that $Z(\cI')=Z(\cI)$,
  $w(X')\le L$ and, for every $i$, $w(c'_i)\le2w(c_i)$ and $f_{c'_i}$ is evaluated at any
  assignment with $2^{w(c_i)}\poly(w(c_i))$ operations.
\end{lemma}

\begin{proof}
  Write $c'$ for the constraint of $\cI'$ that corresponds to a constraint $c$
  of~$\cI$. The variables of $\cI'$ are \emph{copies} of the variables of $\cI$. Let $x$
  be a variable of degree $t$, and let $c^1,\dots,c^t$ be the constraints that
  contain it. %
  Then $x$ has the copies
  $x_1,\dots,x_{t-1}$, with domain $\Dom_x$, and $x_h$ is in the scopes of $(c^h)'$ and $(c^{h+1})'$. A variable of
  degree one has no copy; it is summed out below. So $\cI'$ is read-twice, the scope of $c'$ contains at most two copies of each variable
  of~$c$, and $w(X')=\sum_x(\deg x-1)\,w(x)\le\sum_x\deg x\cdot w(x)=L$. For
  a constraint $c$ of $\cI$ and an assignment $z$ to the scope of $c'$ let
  \[
    f_{c'}(z)=\sum_{y}f_c(y),
  \]
  where $y$ ranges over the assignments to $S_c$ that are \emph{consistent}
  with $z$: for every $x\in S_c$, every copy of $x$ in the scope of $c'$ has
  the value $y_x$ in~$z$. This sum has at most $|\Dom(S_c)|=2^{w(c)}$ terms,
  so $f_{c'}$ is evaluated with $2^{w(c)}\poly(w(c))$ operations. Expanding $Z(\cI')$
  gives the sum of $\prod_cf_c(y_c)$ over all assignments $z\in\Dom(X')$
  and all families $(y_c)_c$ in which every $y_c\in\Dom(S_c)$ is consistent
  with the restriction of $z$ to the scope of~$c'$, that is, every copy $x_h$
  has, in $z$, the value that both $y_{c^h}$ and $y_{c^{h+1}}$ give
  to~$x$. Since the copies of $x$ form a path
  through all constraints that contain $x$, these pairs of $z$ and $(y_c)_c$
  correspond bijectively to the assignments $\varphi$ of $\cI$, with
  $y_c=\varphi|_{S_c}$. Hence $Z(\cI')=Z(\cI)$.
\end{proof}

\subsection{Operations on read-twice instances}\label{sec:operations}

\paragraph{Merging.}
Let $\cI$ be a read-twice instance with constraint set $\cC$, let $K\ge1$
be an integer, the number of constraints after merging, and let
$\pi\colon\cC\to[K]$ be a map, which assigns each constraint to one of $K$
classes. For a class $A\in[K]$, let $\cC_A=\pi^{-1}(A)$ be the set of
constraints that $\pi$ assigns to~$A$, let $X_A$ be
the set of variables that are \emph{internal} to $A$, that is, both of whose
constraints lie in $\cC_A$, and let $S_A$ be the set of variables with
exactly one constraint in $\cC_A$. The \emph{merged instance} $\cI/\pi$ has
the variables that are internal to no class and one constraint for each
$A\in[K]$, with scope $S_A$, which may be empty, and function
\[
  f_A(z)=\sum_{y\in \Dom(X_A)}\ \prod_{c\in\cC_A}f_c\bigl((y,z)|_{S_c}\bigr)\qquad(z\in \Dom(S_A)).
\]
It is read-twice, and by distributivity
\begin{equation}\label{eq:merge}
  Z(\cI/\pi)=Z(\cI).
\end{equation}
In $\cI/\pi$, distinct classes $A,A'\in[K]$ share variables of width
$w(A,A')=\sum_{a\in\cC_A,\,a'\in\cC_{A'}}w(a,a')$. Evaluating $f_A$ at one
assignment takes $2^{w(X_A)}\,|\cC_A|$ evaluations of functions of~$\cI$; we call
$w(X_A)$ the \emph{internal width} of~$A$.

\paragraph{Copying.}
A variable $x$ shared by constraints $a$ and $b$ can be replaced by two copies $x'$
in $a$ and $x''$ in $b$, with domain $\Dom_x$, and a new constraint with
scope $\{x',x''\}$ and function $\one[x'=x'']$. Merging the new constraint
with $b$ returns the old instance, so the partition function does not change.

\paragraph{Splitting.}
Let $c$ be a constraint whose scope is the disjoint union of $U$ and $U'$. A
\emph{decomposition of $f_c$ across the cut $(U\mid U')$} is a
representation
\[
  f_c(y)=\sum_{\ell\in\Lambda}\tau_\ell(y|_U)\,\beta_\ell(y|_{U'})
\]
with a finite set $\Lambda$ of \emph{labels} and functions
$\tau_\ell\colon \Dom(U)\to\Ring$ and $\beta_\ell\colon \Dom(U')\to\Ring$;
its \emph{rank} is $|\Lambda|$, and, for a real number $\rho$, $f_c$ has
\emph{rank at most $\rho$} across the cut if it has a decomposition of rank at most~$\rho$. Given a
decomposition, we replace $c$ by a
new variable with domain $\Lambda$ and two constraints, with scopes $U$ and
$U'$ extended by the new variable and functions $(y,\ell)\mapsto\tau_\ell(y)$
and $(y',\ell)\mapsto\beta_\ell(y')$. Merging the two new constraints returns
$c$, so the partition function does not change. The two new constraints
share only the new variable, of width $\log|\Lambda|$.

\paragraph{Linearity.}
If $f_c=f'+f''$, then $Z(\cI)=Z(\cI')+Z(\cI'')$, where $\cI'$ and $\cI''$ are
obtained from $\cI$ by replacing $f_c$ with $f'$ and $f''$, respectively.

\subsection{Normal form and achievable exponents}\label{sec:normal}

Let $K\ge2$ and $\lambda\ge1$ be integers. A \emph{$(K,\lambda)$-instance} is
a read-twice instance with constraint set $[K]$ in which $w(a,b)\le\lambda$
for all $a\neq b$. It is in \emph{normal form} if any two constraints $a,b$
share exactly one variable $x_{ab}$, with domain $\bits^\lambda$. A
$(K,\lambda)$-instance is brought into normal form, without changing the
partition function, by replacing the variables shared by $a$ and $b$ by one
variable whose domain is the product of their domains, embedding this domain
into $\bits^\lambda$ and extending $f_a$ and $f_b$ by $0$ outside the image.
Evaluating a new function at one assignment takes one evaluation of an old
one, or none, and a number of further operations polynomial in $K\lambda$
and the number of variables.

\begin{definition}[achievable exponent]\label{def:achievable}
  Let $K\ge2$ be an integer, $e>0$ a real and $M$ a function from
  $\{1,2,\dots\}$ to $[1,\infty)$. An algorithm
  \emph{achieves $e$ for $K$ with factor $M$} if it computes the partition
  function of every $(K,\lambda)$-instance in normal form, for every integer
  $\lambda\ge1$, with at most $2^{eK^2\lambda}M(\lambda)$ operations. If
  some algorithm does, $e$ is \emph{achievable for $K$ with factor~$M$};
  for the constant function $M=\kappa$, with a real $\kappa\ge1$, we say
  \emph{with constant~$\kappa$}.
\end{definition}

Brute force runs through all $2^{w(X)}$ assignments and evaluates the $K$
constraint functions at each of them. In normal form $w(X)=\binom K2\lambda$, so
brute force takes $2^{K(K-1)\lambda/2}\poly(K\lambda)$ operations. As
$2^{-K\lambda/2}\poly(K\lambda)$ is bounded by an absolute constant, the
exponent $\frac12$ is achievable for every $K\ge2$ with an absolute
constant~$\kappa_0$.

\section{Refutation of ETH and \#ETH}\label{sec:refutation}

This section proves \cref{thm:rcsp} and %
\cref{cor:main}. With \cref{sec:rcsp}, it contains everything that the
refutation of ETH and \#ETH needs besides \cref{lem:lemmaA}.

\subsection{Overview of the proof of \texorpdfstring{\cref{thm:rcsp}}{the main theorem}}\label{sec:overview}

The algorithm works with read-twice instances, in which every variable
lies in exactly two scopes, so that the constraints are the vertices and
the variables the edges of a multigraph. Every instance can be brought into
this form by replacing each variable with a path of copies
(\cref{lem:readtwice}). Merging a set of constraints into one, by summing
out the variables inside the set, does not change the partition function.
Suppose that the instance is in the normal form of \cref{sec:normal}: it
has $K\ge2$ constraints, any two of them share exactly one variable, and
each variable has width~$\lambda$, a positive integer. Brute force then
takes $2^{K^2\lambda/2}$ operations, up to a polynomial factor,
and the task is to replace the exponent $\frac12$ by smaller and smaller
constants.

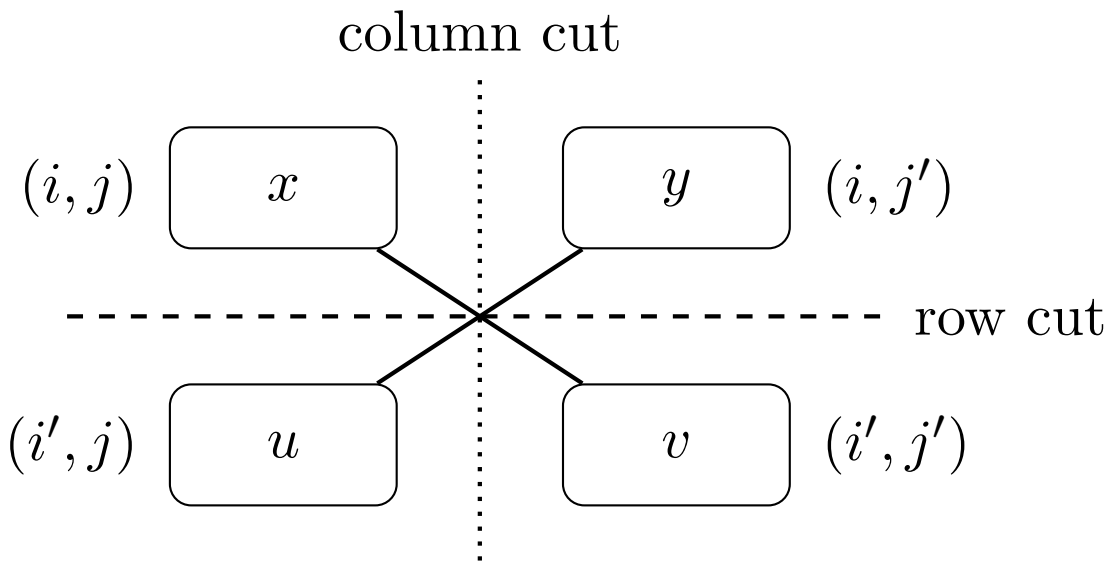
\begin{figure}[t]
  \centering
  \begin{tikzpicture}[x=2.6cm,y=1.7cm,
      con/.style={draw,rounded corners,minimum width=1.5cm,minimum height=0.8cm},
    cut/.style={draw,dashed,thick}]
    \node[con] (a1) at (0,1) {$x$};
    \node[con] (a2) at (1,1) {$y$};
    \node[con] (a3) at (0,0) {$u$};
    \node[con] (a4) at (1,0) {$v$};
    \node[left=2pt] at (a1.west) {$(i,j)$};
    \node[right=2pt] at (a2.east) {$(i,j')$};
    \node[left=2pt] at (a3.west) {$(i',j)$};
    \node[right=2pt] at (a4.east) {$(i',j')$};
    \draw[thick] (a1) -- (a4);
    \draw[thick] (a2) -- (a3);
    \draw[cut] (-0.55,0.5) -- (1.55,0.5) node[right] {row cut};
    \draw[cut,dotted] (0.5,-0.45) -- (0.5,1.45) node[above] {column cut};
  \end{tikzpicture}
  \caption{A rectangle of the grid. Its corners are the constraints $(i,j)$,
    $(i,j')$, $(i',j)$ and $(i',j')$; the solid lines are its two diagonals.
    The copies $x$ and $v$ of the variable of one diagonal, and $y$ and $u$
    of the other, lie in the corners. The crossing test
    $T=\one[x=v]\,\one[y=u]$ has full rank across both the row cut
  $(x,y\mid u,v)$ and the column cut $(x,u\mid y,v)$.}
  \label{fig:rectangle}
\end{figure}

To pass to fewer constraints, let $K=g^2$ for an integer $g\ge2$, the side
length of the grid; we arrange the constraints in a $g\times g$ grid and merge
each row into one constraint, or each column. The difficulty is the variables shared by two
\emph{diagonal} constraints, which differ in both row and column: such a
variable links two merged constraints whether we merge rows or columns. Every
diagonal pair is a diagonal of exactly one rectangle of the grid. If each end
of a diagonal has its own copy of the diagonal's variable of width~$\lambda$, a
new constraint on the four copies at a rectangle (\cref{fig:rectangle}) must
test that the two pairs of copies agree. Viewed as a matrix that is indexed by the values of the two
copies in the upper row of the rectangle and by the values of the two copies
in its lower row, this test is a permutation matrix of order $4^\lambda$, so
it has full rank; the same holds for the left and the right column. Hence a
decomposition across either cut (\cref{sec:operations}) needs a new
variable, its label, of width $2\lambda$: as much as the two variables
that it separates.

The insight of the Anthropic route~\cite{Claude2026ETH} is that the test need
not be separated across a single cut. A one-bit identity (\cref{lem:onebit})
writes this test, which we call the \emph{crossing test}~$T$, as a sum $T=\Trow+\Tcol$, where $\Trow$ has rank at most
$12^{\lambda/2}$ across the cut between the rows and $\Tcol$ has rank at most
$12^{\lambda/2}$ across the cut between the columns (\cref{lem:crossing}). By
linearity, the partition function is a sum of one term for each choice of a
piece at every rectangle. In each term we merge all rows or all columns,
according to the piece that at least half of the rectangles carry. Averaged
over the rectangles, the labels then have width at most $(1+\frac14\log12)\lambda$
instead of $2\lambda$, that is, $\rho$ times as much, where
\begin{equation}\label{eq:rho}
  \rho=\frac12+\frac{\log 12}{8}=0.94812\ldots<1 .
\end{equation}
A second-moment argument (\cref{lem:grouping}) merges the $g$ rows or columns
into fewer constraints, any two of which share variables of about the same width,
and the algorithm for that number of constraints applies
(\cref{lem:amplify}). Iterating gives exponents tending to~$0$
(\cref{lem:iterate}), and the same grouping brings an arbitrary instance into
the form that the iteration needs (\cref{lem:general}).

The ratio $\rho$ determines how fast the exponents decrease from level to
level; \cref{sec:pieces} improves it, which gives the bound of
$2^{O(L/\sqrt{\log(2+L/B)})}$ operations of \cref{thm:rcsp-sqrt}.

\subsection{The crossing lemma}\label{sec:crossing}

Consider one rectangle of a grid, with the variables of
\cref{fig:rectangle}. We write its crossing test as a sum of two
functions, one of small rank across each cut.

For bits $z,z'$ let $\eta(z,z')=\one[z=z']$ and $\eta^-(z,z')=z'-z$, and for bits
$a,b$ let $\chi_{ab}(z,z')=\one[(z,z')=(a,b)]$. Thus
$\eta=\chi_{00}+\chi_{11}$ and $\eta^-=\chi_{01}-\chi_{10}$.

\begin{lemma}[one bit]\label{lem:onebit}
  For all bits $x,y,u,v$,
  \begin{equation}\label{eq:onebit}
    \one[x=v]\,\one[y=u]=\eta(x,u)\,\eta(y,v)-\eta^-(x,y)\,\eta^-(u,v).
  \end{equation}
\end{lemma}

\begin{proof}
  If $x=y$, then $\eta^-(x,y)=0$ and both sides equal $\one[u=v=x]$. If $x\neq y$
  and $u=v$, both sides vanish. If $x\neq y$ and $u\neq v$, then either
  $(u,v)=(x,y)$, where the left side is $0$ and the right side is $1-1$, or
  $(u,v)=(y,x)$, where the left side is $1$ and the right side is $0+1$.
\end{proof}

In matrix form, with rows indexed by $(x,y)$ and columns by $(u,v)$,
\eqref{eq:onebit} says that the swap of two bits is the identity minus
$\mathbf d\mathbf d^{\top}$, where $\mathbf d=(0,1,-1,0)$.

Let $T_0=\eta(x,u)\,\eta(y,v)$ and $T_1=-\eta^-(x,y)\,\eta^-(u,v)$. Across the
row cut, $T_1$ has rank one, and its first factor $\eta^-(x,y)$ occurs again
in the decomposition
\begin{equation}\label{eq:D0row}
  T_0=\eta^-(x,y)\,\chi_{01}(u,v)+\chi_{00}(x,y)\,\chi_{00}(u,v)+\chi_{11}(x,y)\,\chi_{11}(u,v)
  +\chi_{10}(x,y)\,(\chi_{10}+\chi_{01})(u,v),
\end{equation}
which follows from
$T_0=\one[(x,y)=(u,v)]=\sum_{a,b}\chi_{ab}(x,y)\chi_{ab}(u,v)$ and
$\chi_{01}(x,y)=\eta^-(x,y)+\chi_{10}(x,y)$. Across the column cut, $T_0$ has
rank one, and its first factor $\eta(x,u)$ occurs again in
\begin{equation}\label{eq:D1col}
  T_1=-\eta(x,u)\,\chi_{11}(y,v)+\chi_{11}(x,u)\,(\chi_{11}-\chi_{00})(y,v)
  +\chi_{01}(x,u)\,\chi_{10}(y,v)+\chi_{10}(x,u)\,\chi_{01}(y,v):
\end{equation}
for $(x,u)$ equal to $(0,0)$, $(1,1)$, $(0,1)$ and $(1,0)$, both sides are
$-yv$, $-(1-y)(1-v)$, $y(1-v)$ and $(1-y)v$, respectively. The repeated
factors $\eta^-(x,y)$ in \eqref{eq:D0row} and $\eta(x,u)$ in \eqref{eq:D1col}
are what let the products in the proof of \cref{lem:crossing} collect into
few labels.

Now let $\lambda\ge1$ be an integer and $x,y,u,v\in\bits^\lambda$. Write
$T_{0,i}$ and $T_{1,i}$ for $T_0$ and $T_1$ applied to the
$i$-th coordinates of $x,y,u,v$, and let
\begin{gather*}
  T=\one[x=v]\,\one[y=u],\\
  \Trow=\sum_{\substack{S\subseteq[\lambda]\\|S|\ge\lambda/2}}\ \prod_{i\in S}T_{1,i}\prod_{i\notin S}T_{0,i},\qquad
  \Tcol=\sum_{\substack{S\subseteq[\lambda]\\|S|<\lambda/2}}\ \prod_{i\in S}T_{1,i}\prod_{i\notin S}T_{0,i}.
\end{gather*}

\begin{lemma}[crossing]\label{lem:crossing}
  For every integer $\lambda\ge1$:
  \begin{enumerate}[label=(\alph*)]
    \item\label{it:split} $T=\Trow+\Tcol$;
    \item\label{it:R} $\Trow$ has rank at most $12^{\lambda/2}$ across the row cut;
    \item\label{it:C} $\Tcol$ has rank at most $12^{\lambda/2}$ across the column cut.
  \end{enumerate}
  The functions $\Trow$ and $\Tcol$, and those of some decompositions
  that witness \ref{it:R} and~\ref{it:C}, are integer-valued; each is evaluated
  at one assignment, and each label is listed, with $\poly(\lambda)$
  operations.
\end{lemma}

\begin{proof}
  \ref{it:split} Multiplying \eqref{eq:onebit} over $i\in[\lambda]$ and
  expanding gives
  $T=\sum_{S\subseteq[\lambda]}\prod_{i\in S}T_{1,i}\prod_{i\notin S}T_{0,i}$.

  \ref{it:R} Let $\Gamma=\{\eta^-,\chi_{00},\chi_{11},\chi_{10}\}$, and for
  $\psi\in\Gamma$ let $\tilde\psi$ be its partner in \eqref{eq:D0row}:
  $\tilde\eta^-=\chi_{01}$, $\tilde\chi_{00}=\chi_{00}$, $\tilde\chi_{11}=\chi_{11}$
  and $\tilde\chi_{10}=\chi_{10}+\chi_{01}$, so that
  $T_0=\sum_{\psi\in\Gamma}\psi(x,y)\,\tilde\psi(u,v)$. Let $\Lrow$ be the set of
  words $\boldsymbol\psi\in\Gamma^\lambda$ with at most $\lambda/2$ letters other
  than~$\eta^-$. In the term of $\Trow$ indexed by $S$, write
  $T_{1,i}=\eta^-(x_i,y_i)\cdot\bigl(-\eta^-(u_i,v_i)\bigr)$ for $i\in S$ and expand
  $T_{0,i}$ by \eqref{eq:D0row} for $i\notin S$. Each resulting product
  is $\tau_{\boldsymbol\psi}(x,y)=\prod_{i}\psi_i(x_i,y_i)$ times a function of
  $(u,v)$, for a word $\boldsymbol\psi$ with $\psi_i=\eta^-$ for all $i\in S$; as
  $|S|\ge\lambda/2$, this word lies in $\Lrow$. Collecting the products by
  $\boldsymbol\psi$ gives
  $\Trow=\sum_{\boldsymbol\psi\in\Lrow}\tau_{\boldsymbol\psi}(x,y)\,\beta_{\boldsymbol\psi}(u,v)$ with
  \[
    \beta_{\boldsymbol\psi}(u,v)=\sum_{\substack{S\subseteq S(\boldsymbol\psi)\\|S|\ge\lambda/2}}\ \prod_{i\in S}\bigl(-\eta^-(u_i,v_i)\bigr)
    \prod_{i\notin S}\tilde\psi_i(u_i,v_i),\qquad S(\boldsymbol\psi)=\{i:\psi_i=\eta^-\}.
  \]
  A word of $\Lrow$ is given by its $h\le\lambda/2$ positions with letters
  other than $\eta^-$ and by those letters, so
  \[
    |\Lrow|=\sum_{h\le\lambda/2}\binom\lambda h3^h\le3^{\lambda/2}\,2^\lambda=12^{\lambda/2}.
  \]

  \ref{it:C} Symmetrically, let $\Gamma'=\{\eta,\chi_{11},\chi_{01},\chi_{10}\}$
  with the partners of \eqref{eq:D1col}: $\hat\eta=-\chi_{11}$,
  $\hat\chi_{11}=\chi_{11}-\chi_{00}$, $\hat\chi_{01}=\chi_{10}$ and
  $\hat\chi_{10}=\chi_{01}$, and let $\Lcol$ be the set of words
  $\boldsymbol\psi\in\Gamma'^\lambda$ with fewer than $\lambda/2$ letters other than
  $\eta$. In the term of $\Tcol$ indexed by $S$, write
  $T_{0,i}=\eta(x_i,u_i)\,\eta(y_i,v_i)$ for $i\notin S$ and expand
  $T_{1,i}$ by \eqref{eq:D1col} for $i\in S$. This gives
  $\Tcol=\sum_{\boldsymbol\psi\in\Lcol}\tau'_{\boldsymbol\psi}(x,u)\,\beta'_{\boldsymbol\psi}(y,v)$ with
  $\tau'_{\boldsymbol\psi}(x,u)=\prod_i\psi_i(x_i,u_i)$ and
  \[
    \beta'_{\boldsymbol\psi}(y,v)=\sum_{\substack{S\supseteq S'(\boldsymbol\psi)\\|S|<\lambda/2}}\ \prod_{i\in S}\hat\psi_i(y_i,v_i)
    \prod_{i\notin S}\eta(y_i,v_i),\qquad S'(\boldsymbol\psi)=\{i:\psi_i\neq\eta\},
  \]
  and $|\Lcol|\le12^{\lambda/2}$ as before.

  Finally, $\tau_{\boldsymbol\psi}$ and $\tau'_{\boldsymbol\psi}$ are products of $\lambda$ values,
  and each of the other values is a sum of coefficients of a product of
  $\lambda$ polynomials of degree at most one in a formal variable $\xi$. For
  example, $\beta_{\boldsymbol\psi}(u,v)$ is the sum of the coefficients of $\xi^h$ with
  $h\ge\lambda/2$ in
  $\prod_{i}\bigl(\tilde\psi_i(u_i,v_i)-\xi\,\one[\psi_i=\eta^-]\,\eta^-(u_i,v_i)\bigr)$,
  and $\Trow$ is the same sum for $\prod_i(T_{0,i}+\xi T_{1,i})$.
\end{proof}

\begin{remark}[quantum reading]\label{rem:quantum}
  With bits read as qubits, the crossing test $T$, in the matrix form
  above, swaps two registers of $\lambda$ qubits. For $\lambda=1$, \eqref{eq:onebit} writes the swap
  as the identity minus twice the projector
  $\frac12\mathbf d\mathbf d^{\top}$ onto the singlet state, with the
  integer vector~$\mathbf d$ so that it holds over every ring, and
  \cref{lem:crossing} expands its $\lambda$-th tensor power by the number
  of factors $\mathbf d\mathbf d^{\top}$. O'Donnell's
  exposition~\cite{ODonnell2026ETHExposition} writes the OpenAI route in
  similar terms: a matrix polynomial in the flips of single bits deforms
  the flip of all bits of a word, and conjugation by Hadamard matrices
  bounds the rank of a correction.
\end{remark}

\subsection{The grouping lemma}\label{sec:grouping}

Merging the rows of a grid gives an instance in which the shared width may be
concentrated on a few pairs of constraints, while \cref{def:achievable} asks
for a bound on every pair. A further merge balances the pairs.

\begin{lemma}[grouping]\label{lem:grouping}
  Let $g,K\ge1$ be integers, let $P\ge0$ be a real number, and let $\cI$ be a
  read-twice instance with variable set $X$ and at most $g$ constraints, each
  of width at most $P$. There
  is a map $\pi$ from the constraints to $[K]$ such that in $\cI/\pi$ any two
  classes share variables of width at most $\lambda^*=2w(X)/K^2+2P\sqrt g$ and every class
  has internal width at most $\lambda^*/2$.
\end{lemma}

\begin{proof}
  For a map $\pi$ and $A,A'\in[K]$, possibly equal, let $Y_{AA'}$ be the sum of
  $w(a,b)$ over the ordered pairs $(a,b)$ of distinct constraints with
  $\pi(a)=A$ and $\pi(b)=A'$. For $A\neq A'$ this is $w(A,A')$, and $Y_{AA}$ is
  twice the internal width of~$A$. So it suffices to find $\pi$ with
  $Y_{AA'}\le\lambda^*$ for all $A,A'$.

  Choose $\pi$ uniformly at random and fix $A,A'$. For an ordered pair $(a,b)$
  let $J_{ab}=\one[\pi(a)=A,\ \pi(b)=A']$, so that
  $Y_{AA'}=\sum_{(a,b)}w(a,b)J_{ab}$ and $\E Y_{AA'}=2w(X)/K^2$. If $\{a,b\}$ and
  $\{a',b'\}$ are disjoint, then $J_{ab}$ and $J_{a'b'}$ are independent; otherwise
  $\Cov(J_{ab},J_{a'b'})\le\E[J_{ab}J_{a'b'}]\le K^{-2}$. Two ordered pairs that
  intersect share a constraint $h$, and the widths $w(a,b)$ of the pairs that
  contain $h$ sum to $2w(h)\le2P$. Hence
  \[
    \Var Y_{AA'}\le K^{-2}\sum_{h}\Bigl(\sum_{(a,b)\ni h}w(a,b)\Bigr)^2
    \le\frac{4gP^2}{K^2},
    \qquad
    \E\sum_{A,A'\in[K]}\Bigl(Y_{AA'}-\frac{2w(X)}{K^2}\Bigr)^2\le4gP^2 .
  \]
  Some $\pi$ attains at most this expectation, and then
  $Y_{AA'}\le2w(X)/K^2+2P\sqrt g$ for all $A,A'$.
\end{proof}

Such a map is found by trying all maps, of which there are at most $K^g$.

\subsection{Amplification}\label{sec:amplification}

An achievable exponent $e$ for $K$ constraints yields an exponent of about
$\rho e$ for $K^{12}$ constraints, with the constant $\rho$ of
\eqref{eq:rho}.

\begin{lemma}[amplification]\label{lem:amplify}
  Let $K\ge2$ be an integer and $0<e\le1$. If $e$ is achievable for $K$ with
  constant $\kappa$, then $e'=(\rho+3/K)\,e+1/K$ is achievable for
  $K'=K^{12}$ with constant $\kappa\,2^{O(K'^2)}$.
\end{lemma}

\begin{proof}
  Let $g=K^6$, so that $K'=g^2$. Let $\lambda\ge1$ be an integer, and let $\cI$ be a $(K',\lambda)$-instance in
  normal form, with its constraints indexed by $[g]\times[g]$, so that
  constraint $(i,j)$ lies in row $i$ and column $j$ of a grid. Two constraints are \emph{aligned}
  if they lie in the same row or the same column, and \emph{diagonal}
  otherwise. A \emph{rectangle} $q=\{i,i'\}\times\{j,j'\}$, with $i<i'$ and
  $j<j'$, has corners $a_1=(i,j)$, $a_2=(i,j')$, $a_3=(i',j)$, $a_4=(i',j')$
  and diagonals $\{a_1,a_4\}$ and $\{a_2,a_3\}$. Every diagonal pair is a
  diagonal of exactly one rectangle. Let $Q$ be the set of rectangles, so
  $|Q|=\binom g2^2\le g^4/4$.

  \emph{Step 1: expansion.} Copy the variable of every diagonal pair. In a
  rectangle~$q$, let $x_q$, $y_q$, $u_q$ and~$v_q$ be the copies in $a_1$,
  $a_2$, $a_3$ and~$a_4$, as in \cref{sec:crossing}. Merge the two equality constraints of $q$
  into one constraint $t_q$ with scope $\{x_q,y_q,u_q,v_q\}$ and function $T$.
  This does not change the partition function. Since $T=\Trow+\Tcol$, linearity
  in each $t_q$ gives
  \begin{equation}\label{eq:sigma}
    Z(\cI)=\sum_{\sigma\colon Q\to\{\rowo,\colo\}}Z(\cI_\sigma),
  \end{equation}
  where in $\cI_\sigma$ the constraint $t_q$ has the function $\Trow$ if
  $\sigma(q)=\rowo$ and $\Tcol$ if $\sigma(q)=\colo$.

  \emph{Step 2: merging rows or columns.} Fix $\sigma$. We merge the rows if
  $\sigma(q)=\rowo$ for at least half of the rectangles, and the columns
  otherwise. By symmetry, suppose that we merge the rows. Split every $t_q$
  across the row cut $(\{x_q,y_q\}\mid\{u_q,v_q\})$: by
  \cref{lem:crossing}\ref{it:R} if $\sigma(q)=\rowo$, and by the trivial
  decomposition
  $\Tcol(x,y,u,v)=\sum_{\ell\in\bits^{2\lambda}}\one[(x,y)=\ell]\,\Tcol(\ell,u,v)$
  if $\sigma(q)=\colo$. Let $\alpha_q$ be the logarithm of the rank of this
  decomposition, the width of its label variable. Then
  $\alpha_q\le\frac\lambda2\log12$ for at least half of the rectangles and
  $\alpha_q=2\lambda$ for the others, so
  \begin{equation}\label{eq:alpha}
    \sum_{q\in Q}\alpha_q\le\frac{|Q|}2\Bigl(\frac\lambda2\log 12+2\lambda\Bigr)=2\rho\lambda|Q| .
  \end{equation}
  Each rectangle $q=\{i,i'\}\times\{j,j'\}$ now has a label variable $\ell_q$
  of width $\alpha_q$, a constraint with scope $\{x_q,y_q,\ell_q\}$ and a
  constraint with scope $\{u_q,v_q,\ell_q\}$. Merge every constraint of $\cI$
  into its row, the first of these two constraints into row $i$ and the second
  into row~$i'$. Then all copies are internal to a row, as are the variables of
  aligned pairs within a row. In the merged instance $\mathcal M$, which has
  one constraint for each row, rows $i\neq i'$ share the $g$ variables
  $x_{(i,j)(i',j)}$ and the labels of the $\binom g2$ rectangles with rows
  $i,i'$. So they share variables of width at most $g\lambda+\binom g2\cdot2\lambda=g^2\lambda$,
  every row has width at most $g^3\lambda$, and by \eqref{eq:alpha} the
  variable set $X_{\mathcal M}$ of $\mathcal M$ has width
  \begin{equation}\label{eq:W}
    w(X_{\mathcal M})=\binom g2g\lambda+\sum_{q\in Q}\alpha_q
    \le\bar W:=\tfrac12\bigl(\rho g^4+g^3\bigr)\lambda .
  \end{equation}
  By \eqref{eq:merge}, $Z(\mathcal M)=Z(\cI_\sigma)$. A row has
  $\binom g2$ internal variables of aligned pairs and $g(g-1)^2$ internal
  copies, of width at most $g^3\lambda$ in total, and it merges at most
  $g+g^3$ constraints. So by \cref{lem:crossing} the function of a row is evaluated at
  one assignment with $2^{g^3\lambda}\poly(K\lambda)$ operations.

  \emph{Step 3: grouping and recursion.} Let
  $\lambda'=\lceil2\bar W/K^2+2g^{7/2}\lambda\rceil$. By \cref{lem:grouping}
  with $P=g^3\lambda$, there
  is a map $\pi\colon[g]\to[K]$ such that $\mathcal M/\pi$ is a
  $(K,\lambda')$-instance in which every class has internal width at most
  $\lambda'/2$; we find it by trying the at most $K^g\le2^{K^7}$ maps. As
  $\mathcal M$ has at most $g^4$ variables, the normal form of $\mathcal M/\pi$
  adds $\poly(K\lambda)$ operations to each evaluation. Evaluating the
  function of a class at one assignment takes $2^{\lambda'/2}g$ evaluations
  of functions of rows. Compute $Z(\mathcal M/\pi)=Z(\cI_\sigma)$ by the
  algorithm for $K$ and~$e$. The number of operations is at most
  \[
    \bigl(\kappa\,2^{\Psi}+2^{K^7}\bigr)\poly(K\lambda),\qquad
    \Psi=eK^2\lambda'+\frac{\lambda'}2+g^3\lambda .
  \]
  Since $\lambda'\le(\rho g^4+g^3)\lambda/K^2+2g^{7/2}\lambda+1$, and since
  $g=K^6$ gives $g^3=K^{-6}g^4$ and $g^{7/2}=K^{-3}g^4$,
  \[
    \Psi+\lambda\le\Bigl[\Bigl(\rho+\frac1{K^6}+\frac2K\Bigr)e
    +\frac{\rho}{2K^2}+\frac1{2K^8}+\frac1{K^3}+\frac1{K^6}+\frac1{K^{24}}\Bigr]g^4\lambda+eK^2+\frac12
    \le e'K'^2\lambda+K^2+1 ,
  \]
  because the terms without $e$ in the bracket sum to at most $1/K$ for
  $K\ge2$. The summand $\lambda$ on the left absorbs the factor
  $\poly(\lambda)=O(2^\lambda)$. Summing over the $2^{|Q|}\le2^{K'^2/4}$ maps
  $\sigma$, the total number of operations is at most
  \[
    2^{K'^2/4}\bigl(\kappa\,2^{K^2+1}+2^{K^7}\bigr)\poly(K)\cdot2^{e'K'^2\lambda}
    \le\kappa\,2^{O(K'^2)}\,2^{e'K'^2\lambda}.\qedhere
  \]
\end{proof}

\subsection{Proof of \texorpdfstring{\cref{thm:rcsp}}{the main theorem}}\label{sec:iteration}

We start from brute force on $256$ constraints and iterate
\cref{lem:amplify}. Let $K_0=256$, $e_0=\frac12$, and for every integer $j\ge0$
\[
  K_{j+1}=K_j^{12},\qquad e_{j+1}=\Bigl(\rho+\frac3{K_j}\Bigr)e_j+\frac1{K_j},
\]
so that $K_j=2^{8\cdot12^j}$.

\begin{lemma}[iteration]\label{lem:iterate}
  For every integer $j\ge0$,
  \begin{equation}\label{eq:ej}
    e_j\le0.51\cdot0.96^{\,j},
  \end{equation}
  and $e_j$ is achievable for $K_j$ with constant $\kappa_j=2^{O(K_j^2)}$, by
  a single algorithm that takes $j$ as a further input.
\end{lemma}

\begin{proof}
  Since $K_j\ge256^{j+1}$, we have $\rho+3/K_j\le\rho':=\rho+3/256<0.96$ and
  $e_{j+1}\le\rho' e_j+256^{-(j+1)}$. Unrolling this recursion,
  \[
    e_j\le\rho'^j\Bigl(\frac12+\sum_{i\ge1}(256\,\rho')^{-i}\Bigr)
    \le0.51\cdot0.96^{\,j}.
  \]
  In particular $e_j\le1$ for every $j$. By induction on $j$, $e_j$ is
  achievable for $K_j$ with a constant $\kappa_j$ such that
  $\log\kappa_j=O(\sum_{i\le j}K_i^2)=O(K_j^2)$: for $j=0$ by brute force
  (\cref{sec:normal}), and for $j\ge1$ by \cref{lem:amplify} with
  $K=K_{j-1}$ and $e=e_{j-1}$. The algorithm for $j\ge1$ is that of the
  proof of \cref{lem:amplify}, which calls the algorithm for $j-1$.
\end{proof}

An algorithm that achieves an exponent in the sense of
\cref{def:achievable} gives an algorithm for all instances.

\begin{lemma}[general instances]\label{lem:general}
  Let $K\ge256$ be an integer, $e\in(0,1]$ a real and $M$ a nondecreasing
  function from $\{1,2,\dots\}$ to $[1,\infty)$, and let
  $\mathcal B$ be an algorithm that achieves $e$ for $K$ with factor~$M$.
  Then there is an
  algorithm that, given an instance $\cI$ with total width $L$ and largest
  constraint width $B$, computes $Z(\cI)$ with
  $2^{3eL+O(L/K^{2}+BK^{7})}M(L+5K^3B)\poly(L)$ operations; it calls
  $\mathcal B$ on $(K,\lambda)$-instances with $\lambda\le L+5K^3B$.
\end{lemma}

\begin{proof}
  Let $g=K^6$, and let $c_1,\dots,c_m$ be the constraints
  of~$\cI$; recall that $m\le L$ and $B\ge1$. Let $\cI'$ be the read-twice
  instance of \cref{lem:readtwice}.

  \emph{Blocks.} Let $\tau=L/g+B$. Divide $c_1,\dots,c_m$ greedily into
  \emph{blocks} of consecutive constraints whose widths sum to at
  most~$\tau$. There are at most $g$ blocks, because the widths in every
  block but the last sum to more than $\tau-B=L/g$. Let $\pi_0$ map each
  constraint $c'_i$ of $\cI'$ to the block of~$c_i$. The widths of the
  constraints of $\cI'$ in one block sum to at most $2\tau$. Hence in
  $\cI'/\pi_0$ every constraint has width at most $2\tau$ and internal width at
  most $\tau$, since an internal variable lies in two constraints of the block,
  and evaluating its function at one assignment takes $2^\tau m$ evaluations
  of functions of~$\cI'$.

  \emph{Grouping.} By \cref{lem:grouping} with $P=2\tau$, and as
  $\sqrt g=K^3$ and $w(X')\le L$ by \cref{lem:readtwice}, there
  is a map $\pi\colon[g]\to[K]$ such that $(\cI'/\pi_0)/\pi$ is a
  $(K,\lambda')$-instance with internal widths at most $\lambda'/2$, where
  \[
    \lambda'=\Bigl\lceil\frac{2L}{K^2}+4\tau K^3\Bigr\rceil
    \le\Bigl(\frac2{K^2}+\frac4{K^3}\Bigr)L+4K^3B+1 .
  \]
  Compute the partition function of this instance, which is $Z(\cI)$ by
  \eqref{eq:merge}, by~$\mathcal B$. As $L\ge B\ge1$, $\lambda'\le L+5K^3B$.

  \emph{Operations.} The algorithm $\mathcal B$ takes
  $2^{eK^2\lambda'}M(\lambda')$ operations. Each evaluation that it asks for takes
  $2^{\lambda'/2}g$ evaluations of functions of blocks, each of these
  $2^\tau m$ evaluations of functions of $\cI'$, and each of these takes
  $2^B\poly(B)$ operations. As $K\ge256$, the exponents add up to
  \[
    eK^2\lambda'+\frac{\lambda'}2+\tau+B\le3eL+O\bigl(L/K^2+BK^5\bigr).
  \]
  With the at most $2^{K^7}$ maps $\pi$ and bookkeeping
  of $\poly(LK)$ operations for each evaluation, which includes the normal form, the
  bound follows.
\end{proof}

\begin{proof}[Proof of \cref{thm:rcsp}]
  By \eqref{eq:ej}, $e_j\to0$ and $K_j\to\infty$. So there is
  $j=j(\varepsilon)$ such that the term $3e_jL+O(L/K_j^2)$ in the exponent of
  \cref{lem:general} is at most $\varepsilon L/2$. Apply \cref{lem:general}
  with $K=K_j$, $e=e_j$, the algorithm of \cref{lem:iterate} as $\mathcal B$
  and the constant function $M=\kappa_j$; as $\log\kappa_j=O(K_j^2)$, it
  takes at most $2^{\varepsilon L/2+O(BK_j^7)}\poly(L)$ operations. As $\poly(L)=O_\varepsilon(2^{\varepsilon L/2})$
  and $B\ge1$, this is at most $C_\varepsilon^{\,B}2^{\varepsilon L}$
  for a suitable constant $C_\varepsilon$.
\end{proof}

\subsection{Proof of \texorpdfstring{\cref{cor:main}}{the corollary on \#k-SAT}}\label{sec:sat}

Let $k\ge2$ be an integer, let $F$ be a $k$-CNF formula on $n$ variables with
$m$ clauses, and let $\cI_F$ be the instance of \cref{sec:intro}.

\begin{proof}[Proof of \cref{cor:main}]
  Let $\varepsilon$ be the largest power of two with
  $\varepsilon\le\min\{\delta,1\}/2$ and let $\gamma=\gamma_k(\varepsilon)$.
  Apply \cref{lem:lemmaA} to $F$ and $\varepsilon$. Its running time and the
  number $t$ of its output formulas are at most
  $\bar t=O_{\delta,k}(2^{\delta n/2}n^{O_k(1)})$, and $\#F=\sum_i\#F_i$.

  For each $i$, the instance $\cI_{F_i}$ has constraint widths at most $k$ and
  total width at most $k\gamma n$. Compute $Z(\cI_{F_i})$ in the ring
  $\Z/2^{n+1}\Z$, as in the technique overview of the OpenAI ETH preprint~\cite{OpenAI2026ETH}, by the
  algorithm of
  \cref{thm:rcsp} with $\delta/(4k\gamma)$ in place of~$\varepsilon$; no bound
  on intermediate integers is then needed. A ring operation takes time
  $\poly(n)$, so by \cref{rem:cost} this takes time $O_{\delta,k}(2^{\delta n/4}\poly(n))$. Adding
  up the results gives the residue of $\#F$ modulo $2^{n+1}$, which determines
  $\#F$ because $0\le\#F\le2^n$. The total time is
  $\bar t\cdot O_{\delta,k}(2^{\delta n/4}\poly(n))=O_{\delta,k}(2^{\delta n})$.
\end{proof}

The same bound holds for counting the solutions of constraint satisfaction
problems over domains of bounded size. An instance of \emph{CSP} consists
of variables $x_1,\dots,x_n$ with finite domains and a set of constraints,
each a relation $Q\subseteq\Dom_{y_1}\times\dots\times\Dom_{y_a}$ applied
to a tuple $(y_1,\dots,y_a)$ of $a\ge1$ distinct variables; $a$ is the
arity of the constraint. For all integers $r\ge1$ and $d\ge2$ and every
$\delta>0$, the number of satisfying assignments of an instance of CSP with
$n$ variables, domains of size at most $d$ and constraints of arity at most
$r$ can be computed in time $O_{\delta,r,d}(2^{\delta n})$. Indeed, let
$b=\lceil\log d\rceil$ and $k=\max\{2,rb\}$, and encode the values of every
variable injectively by words of $b$ bits. Then a constraint of arity $a$
becomes a relation on $ab$ bits, and a further relation on the $b$ bits of
each variable admits exactly the code words. A relation $Q'$ on $a'\le k$
bits is equivalent to the conjunction of the at most $2^k$ clauses on these
bits that each exclude one tuple of $\bits^{a'}\setminus Q'$. This gives a
$k$-CNF formula on $nb$ variables whose satisfying assignments correspond
bijectively to those of the instance, and \cref{cor:main} applies with
$\delta/b$ in place of~$\delta$.

\section{Optimising the running time}\label{sec:quant}

The level $j$ of the iteration in the proof of \cref{thm:rcsp} can be
chosen from the instance, which gives a single algorithm with an explicit
subexponential running time.

\begin{proposition}[a single algorithm]\label{prop:rcsp-rate}
  There is an algorithm that, given an instance of Ring CSP with total
  width $L$ and largest constraint width $B$, computes its partition
  function with $2^{O(L/(\log(2+L/B))^{1/61})}$ operations.
\end{proposition}

\begin{proof}
  Let $\ell=L/B$. Brute force takes $2^{O(L)}$ operations, so we may
  assume that $\ell\ge2^{128}$. Run the algorithm of \cref{lem:general}
  with $K=K_j$, $e=e_j$, the algorithm of \cref{lem:iterate} as
  $\mathcal B$ and the constant function $M=\kappa_j$, for the largest
  integer $j\ge0$ such that
  $128\cdot12^j\le\log\ell$. Then $K_j^7\le2^{64\cdot12^j}\le\sqrt\ell$, so
  $BK_j^7\le L/\sqrt\ell$. By the choice of $j$,
  $12^{j+1}>(\log\ell)/128$. Hence $K_j^2=2^{16\cdot12^j}>\ell^{1/96}$, and
  by \eqref{eq:ej}
  \[
    e_j\le0.54\cdot0.96^{\,j+1}=0.54\,\bigl(12^{j+1}\bigr)^{\log_{12}0.96}
    \le0.54\,\Bigl(\frac{\log\ell}{128}\Bigr)^{-1/61},
  \]
  as $\log_{12}0.96<-\frac1{61}$. So each of $e_j$, $K_j^{-2}$ and
  $BK_j^7/L$ is $O\bigl((\log(2+\ell))^{-1/61}\bigr)$. Finally, the factor
  $M(L+5K_j^3B)=\kappa_j$ of \cref{lem:general} satisfies
  $\log\kappa_j=O(K_j^2)=O(BK_j^7)$, and its factor $\poly(L)$ is
  $2^{O(\log L)}$ with
  $(\log L)/L=O\bigl((\log(2+L))^{-1/61}\bigr)=O\bigl((\log(2+\ell))^{-1/61}\bigr)$,
  as $\ell\le L$ by $B\ge1$.
\end{proof}

\subsection{A division-free crossing decomposition}\label{sec:pieces}

We write the crossing test
$T(x,y,u,v)=\one[x=v]\,\one[y=u]$ of \cref{sec:crossing}, for
$x,y,u,v\in\bits^\lambda$, as a sum of integer-valued functions, the
\emph{pieces} (\cref{lem:pieces}), by the following mechanism. Let
$V_{\mathsf h}$ be the space of symmetric functions of degree~$\mathsf h$,
whose dimension is the number $\mathsf p(\mathsf h)$ of partitions
of~$\mathsf h$, and let $\mathsf p(\mathsf h)\ge2^\lambda$, so that every
$x\in\bits^\lambda$ names a partition $\mu(x)$ of~$\mathsf h$. For a basis
$(\mathsf e_\beta)$ of $V_{\mathsf h}$ and its dual basis $(f_\beta)$ under
the Hall inner product,
$T(x,y,u,v)=\langle f_{\mu(x)},\mathsf e_{\mu(v)}\rangle\,\langle f_{\mu(u)},\mathsf e_{\mu(y)}\rangle$.
Every symmetric function $a$ has \emph{modes} $a[r]$, for $r\in\Z$, which
are operators that raise the degree by~$r$. The commutation relations of
the modes of two symmetric functions (\cref{lem:locality}) write the
operator $\langle f_{\mu(x)},\mathsf e_{\mu(v)}\rangle\,\mathrm{Id}$ on
$V_{\mathsf h}$ as a sum of $4\mathsf h+1$ operators $\Pi_\theta$, each a
sum of $2\mathsf h+1$ products of a mode of a function determined by $x$
and a mode of a function determined by~$v$, in either order
(\cref{lem:three-identities,lem:pairing}). The piece $A_\theta$ is
$\langle f_{\mu(u)},\Pi_\theta\,\mathsf e_{\mu(y)}\rangle$. In one order of
the two modes the vector between them has degree at most
$2\mathsf h+\theta$, and in the other at most $2\mathsf h-\theta$;
expanding this vector in a basis decomposes $A_\theta$ across the row cut
and across the column cut, respectively (\cref{lem:pieces-explicit}). As
$\log\mathsf p(E)$ grows like $\sqrt E$ (\cref{lem:part-lower}), the two
ranks multiply to about $\mathsf p(2\mathsf h)^2$, which is about
$2^{2\sqrt2\,\lambda}$.

This is the construction of Theorem~B of the Anthropic ETH
preprint~\cite{Claude2026ETH}, which counts the satisfying assignments of a
$k$-CNF formula with $m$ clauses in time $2^{O(km/\sqrt{\log m})}$ (its
Theorem~1); its Lean development proves this bound. Its proof does not
apply to Ring CSPs as it stands: its decompositions of the crossing test
sum to $aT$ for an integer $a>1$, which is $2^{\lceil\lambda/3\rceil}$ for
those of its main text and $\mathsf h!$ for those of its Appendix~B, where
$\mathsf h=O(\lambda^2)$, and it divides the final sum by powers of~$a$.
This is not possible in a ring in which $a$ is not invertible, such
as~$\mathbb F_2$. The divisions come only from the decomposition of the
crossing test: its Appendix~B expands the vectors in the products $p_\mu$ of
power sums, which are orthogonal with
$\langle p_\mu,p_\mu\rangle=\mathsf z_\mu$ in place of~$1$, and scales them by
$\mathsf h!/\mathsf z_\mu$ to keep all numbers integers. We expand instead in a
basis $(\mathsf e_\beta)$ of the lattice $V_\Z$ of symmetric functions with
integer coefficients whose dual basis also lies in~$V_\Z$
(\cref{lem:dual-basis}), and we show that the modes of the elements of
$V_\Z$ map $V_\Z$ into itself (\cref{lem:modes-integral}), by writing their
generating function in normally ordered form (\cref{lem:normal-ordering}).
Then every number that occurs is an integer and the pieces sum to $T$, so
no division is needed, and the proof of the Anthropic ETH preprint gives
the same running time for Ring CSPs. As in our Lean development
(\cref{app:lean}), we use elementary symmetric functions and no
Schur functions, and we derive the identities that we need from the
commutation relations of the modes; for the background on the free boson,
its vertex operators and normal ordering, see the books of
Kac~\cite{Kac1998} and of Frenkel and Ben-Zvi~\cite{FrenkelBenZvi2004}.

\begin{lemma}[integral pieces]\label{lem:pieces}
  There is an integer $c_0\ge1$ such that for every integer $\lambda\ge1$
  there are a set $I_\lambda$ of at most $(2\lambda)^{c_0}$ integers and,
  for every $\theta\in I_\lambda$, a function
  $A_\theta\colon(\bits^\lambda)^4\to\Z$ and integers
  $c^\rowo_\theta,c^\colo_\theta\ge0$ with the following properties.
  \begin{enumerate}[label=(\alph*)]
    \item\label{it:pieces-sum} $\sum_{\theta\in I_\lambda}A_\theta=T$.
    \item\label{it:pieces-rank} Every $A_\theta$ has integer-valued
      decompositions of rank at most $2^{c^\rowo_\theta}$ across the row
      cut and at most $2^{c^\colo_\theta}$ across the column cut, and
      $c^\rowo_\theta+c^\colo_\theta\le2\sqrt2\,\lambda+c_0\log(2\lambda)$.
    \item\label{it:pieces-time} The set $I_\lambda$, the numbers
      $c^\rowo_\theta,c^\colo_\theta$ and the values of the $A_\theta$ and
      of the functions of these decompositions are integers of at most
      $(2\lambda)^{c_0}$ bits, each computed from $\lambda$, $\theta$ and
      the arguments in time $2^{c_0\lambda}$.
  \end{enumerate}
\end{lemma}

The proof follows \cref{lem:part-lower}. \Cref{tab:pieces-notation}
lists its notation, which is used in this subsection only.

\begin{table}[tb]
  \centering\small
  \caption{Notation of \cref{sec:pieces}. There, $n$, $k$, $l$, $m$, $r$,
    $i$, $j$ and $\theta$ are integer indices, $E$ and $H$ are degrees,
    $\alpha$, $\beta$, $\mu$ and $\varsigma$ are partitions, and $z$, $\xi$,
  $\varpi$ and $\zeta$ are formal variables.}\label{tab:pieces-notation}
  \begin{tabularx}{\textwidth}{@{}l>{\raggedright\arraybackslash}X@{}}
    \toprule
    Symbol & Meaning\\
    \midrule
    $V$, $V_E$, $V_\Z$ & the ring $\mathbb Q[p_1,p_2,\dots]$, its part of
    degree~$E$, and its subring $\Z[\mathsf e_1,\mathsf e_2,\dots]$\\
    $p_n$, $h_n$, $\mathsf e_n$ & the power sum, the complete homogeneous
    and the elementary symmetric function of degree~$n$; $p_\beta$,
    $h_\beta$ and $\mathsf e_\beta$ are their products over the parts of
    a partition~$\beta$\\
    $\mathsf p(E)$, $c_{\mathsf p}$, $c_{\mathrm{HR}}$ & the number of
    partitions of the integer~$E$, and the constants $\pi\sqrt{2/3}$ and
    $c_{\mathsf p}/\ln2$ of its growth (\cref{lem:part-lower})\\
    $f^\perp$, $\langle f,q\rangle$ & the differential operator of
    $f\in V$, and the Hall inner product\\
    $\mathsf z_\mu$ & the integer $\langle p_\mu,p_\mu\rangle$\\
    $(f_\beta)$ & the basis of $V_E$ dual to $(\mathsf e_\beta)$\\
    $\mathcal H(z)$, $\mathcal E(z)$ & the generating functions of the
    $h_n$ and of the $\mathsf e_n$\\
    $\mathcal H^\perp(\xi)$, $\mathcal E^\perp(\xi)$ & the generating
    functions of the operators $h_n^\perp$ and $\mathsf e_n^\perp$\\
    $\nabla_k$ & for $k<0$ the multiplication by $p_{-k}$, and for $k>0$
    the operator $k\,\partial/\partial p_k$\\
    $\mathcal A_n(\varpi)$, $\mathcal A_n^-(\varpi)$,
    $\mathcal A_n^+(\varpi)$ & the series
    $\sum_{k\ne0}\binom{-k-1}{n-1}\nabla_k\varpi^{-k-n}$ and its parts
    with $k<0$ and with $k>0$\\
    $Y(a,\varpi)$, $a[r]$ & the vertex operator of $a\in V$ and its mode
    of degree $r\in\Z$\\
    $\mathsf h$, $\mathsf h'$ & the degrees of the two functions $b$ and
    $a$ whose modes are multiplied\\
    $\iota_{\varpi,\zeta}$, $\delta(\varpi,\zeta)$ & the expansion in
    powers of $\zeta/\varpi$, and the formal delta function\\
    $\mathsf m$, $\mathsf A_i$, $\mathsf B_j$, $\mathsf c_{ij}$ & partial
    matchings, operators and their scalar commutators in the proof of
    \cref{lem:locality}\\
    $\mathcal R_{n,n'}$, $\mathsf r_{n,n'}$, $\mathsf r_{\mathsf m}$,
    $H_{\mathsf m}$, $\mathcal N_{\mathsf m}$ & in the same proof, the
    commutator of $\mathcal A^+_n(\varpi)$ and $\mathcal A^-_{n'}(\zeta)$
    as a rational function, its integer coefficient, and the coefficient,
    the exponent and the normally ordered product of a matching\\
    $\bar a_{\mathsf h'}$, $a\langle i\rangle$ & the part of $a$ of degree
    $\mathsf h'$, and the sum
    $\sum_{\mathsf h'}\binom{\mathsf h'+\mathsf h}i\bar a_{\mathsf h'}$\\
    $\Pi_\theta(a,b)$, $\Pi'_\theta(a,b)$ & the operators
    of~\eqref{eq:pi-theta}, sums of products of a mode of $a$ and
    a mode of $b$ in the two orders\\
    $U_\theta$, $U'_\theta$ & the operators in the proof of
    \cref{lem:three-identities} with $\Pi_\theta(a,b)=U_\theta-U_{\theta+1}$\\
    $\Upsilon(\varpi)$ & the series $-\sum_{k\ne0}\nabla_k\varpi^{-k}/k$ in
    the proof of \cref{lem:normal-ordering}\\
    $\Xi$, $\Xi'$ & the ring endomorphism of \cref{lem:pairing}, and its
    second factor in the proof\\
    $\mu(x)$, $a_x$, $b_v$ & the partition of $\mathsf h$ named by
    $x\in\bits^\lambda$, and the functions $\Xi(f_{\mu(x)})$ and
    $\mathsf e_{\mu(v)}$ of~\eqref{eq:pieces-explicit}\\
    $A_\theta$, $I_\lambda$, $c^\rowo_\theta$, $c^\colo_\theta$ & the
    pieces, their index set, and the bounds on the logarithms of their
    ranks across the row cut and the column cut (\cref{lem:pieces})\\
    $\|q\|$, $\|q\|_{\mathsf e}$ & the sums of the absolute values of the
    coordinates of $q\in V_E$ in the bases $(p_\alpha)$ and
    $(\mathsf e_\alpha)$\\
    \bottomrule
  \end{tabularx}
\end{table}

\paragraph{Symmetric functions.}
Let $V=\mathbb Q[p_1,p_2,\dots]$ be the polynomial ring in indeterminates
$p_k$ of degree~$k$, and $V_E$ its subspace of degree~$E$, for an integer
$E\ge0$. For a partition $\beta$ let $p_\beta$ be the product of the
$p_{\beta_i}$ over its parts~$\beta_i$; the $p_\beta$ with $\beta$ a
partition of $E$ form a basis of $V_E$, so $V_0=\mathbb Q$ and
$\dim V_E=\mathsf p(E)$, the number of partitions of~$E$. For $f\in V$ let
$f^\perp$ be the differential operator obtained by substituting
$k\,\partial/\partial p_k$ for every $p_k$ in $f$; so $f\mapsto f^\perp$ is
a ring homomorphism, and $f^\perp$ maps $V_E$ into $V_{E-E'}$ for
$f\in V_{E'}$. The \emph{Hall inner product} $\langle f,q\rangle$ is the
constant term of $f^\perp q$. For partitions $\mu,\beta$ of $E$ we have
$\langle p_\mu,p_\beta\rangle=\mathsf z_\mu\one[\mu=\beta]$, where
$\mathsf z_\mu=\prod_kk^{m_k}m_k!$ and $m_k$ is the number of parts $k$ of~$\mu$; so
$\langle\cdot,\cdot\rangle$ is symmetric and nondegenerate on every $V_E$,
and $\langle fq,b\rangle=\langle q,f^\perp b\rangle$. Let
\[
  \mathcal H(z)=\exp\Bigl(\sum_{k\ge1}\frac{p_kz^k}k\Bigr)=\sum_{n\ge0}h_nz^n,
  \qquad
  \mathcal E(z)=\exp\Bigl(\sum_{k\ge1}\frac{(-1)^{k-1}p_kz^k}k\Bigr)=\sum_{n\ge0}\mathsf e_nz^n
\]
for a formal variable~$z$, so $h_n,\mathsf e_n\in V_n$ are the complete
homogeneous and the elementary symmetric functions, written in power sums.
Then $\mathcal H(z)\mathcal E(-z)=1$, and taking logarithmic derivatives
gives Newton's identities $nh_n=\sum_{k=1}^np_kh_{n-k}$ and
$n\mathsf e_n=\sum_{k=1}^n(-1)^{k-1}p_k\mathsf e_{n-k}$. Let
$V_\Z=\Z[\mathsf e_1,\mathsf e_2,\dots]$, and let
$\mathsf e_\beta=\prod_i\mathsf e_{\beta_i}$ and $h_\beta=\prod_ih_{\beta_i}$
for a partition~$\beta$. By $\mathcal H(z)\mathcal E(-z)=1$ also
$V_\Z=\Z[h_1,h_2,\dots]$, and by Newton's identities $p_n\in V_\Z$. For a
formal variable $\xi$ let
$\mathcal H^\perp(\xi)=\sum_nh_n^\perp\xi^n$ and
$\mathcal E^\perp(\xi)=\sum_n\mathsf e_n^\perp\xi^n$. As $f\mapsto f^\perp$
is a ring homomorphism,
$\mathcal H^\perp(\xi)=\exp(\sum_k\xi^k\partial/\partial p_k)$ is the
substitution of $p_k+\xi^k$ for every $p_k$, a ring homomorphism of $V$
into $V[\xi]$, and
$\mathcal E^\perp(\xi)=\exp(\sum_k(-1)^{k-1}\xi^k\partial/\partial p_k)$ is
the substitution of $p_k-(-\xi)^k$ for every~$p_k$; so
$\mathcal E^\perp(-\xi)$ is the inverse of $\mathcal H^\perp(\xi)$.

\begin{lemma}[integral dual bases]\label{lem:dual-basis}
  Let $E\ge0$ be an integer.
  \begin{enumerate}[label=(\alph*)]
    \item\label{it:dual-basis} The $\mathsf e_\beta$ with $\beta$ a
      partition of $E$ form a basis of $V_E$, and every element of
      $V_\Z\cap V_E$ has integer coordinates in it.
    \item\label{it:dual-perp} $q^\perp V_\Z\subseteq V_\Z$ for every
      $q\in V_\Z$.
    \item\label{it:dual-dual} The basis $(f_\beta)$ of $V_E$ with
      $\langle f_\beta,\mathsf e_{\beta'}\rangle=\one[\beta=\beta']$ for all
      partitions $\beta,\beta'$ of $E$ lies in $V_\Z$, and the
      $\mathsf e_\beta$-coordinate of $q\in V_E$ is
      $\langle f_\beta,q\rangle$.
  \end{enumerate}
\end{lemma}

\begin{proof}
  \ref{it:dual-basis} By Newton's identities,
  $\mathsf e_n-(-1)^{n-1}p_n/n$ is a combination of products of at least
  two of the $p_k$, so $\mathsf e_\beta$ is $p_\beta$ times a nonzero
  rational plus a combination of the $p_\alpha$ with more parts
  than~$\beta$. Hence the $\mathsf e_\beta$ with $\beta$ a partition of $E$
  form a basis of $V_E$, and, as they span $V_\Z\cap V_E$ over~$\Z$, an
  element of $V_\Z\cap V_E$ has integer coordinates in this basis.

  \ref{it:dual-perp} As $\mathcal H^\perp(\xi)$ substitutes $p_k+\xi^k$
  for $p_k$, we have
  $\mathcal H^\perp(\xi)\mathcal E(z)=(1+\xi z)\,\mathcal E(z)$. So
  $\mathcal H^\perp(\xi)$ maps $\mathsf e_n$ to
  $\mathsf e_n+\xi\mathsf e_{n-1}$, and, being a ring homomorphism, maps
  $V_\Z$ into $V_\Z[\xi]$; so every $h_m^\perp$ maps $V_\Z$ into itself,
  and, as $V_\Z=\Z[h_1,h_2,\dots]$ and $f\mapsto f^\perp$ is a ring
  homomorphism, $q^\perp V_\Z\subseteq V_\Z$ for every $q\in V_\Z$.

  \ref{it:dual-dual} For partitions $\mu,\beta$ of $E$ with $l$ and $l'$
  parts and formal variables $\xi_1,\dots,\xi_l$ and $z_1,\dots,z_{l'}$,
  the number $\langle h_\mu,\mathsf e_\beta\rangle$ is the coefficient of
  $\xi_1^{\mu_1}\cdots\xi_l^{\mu_l}z_1^{\beta_1}\cdots z_{l'}^{\beta_{l'}}$
  in $\prod_i\mathcal H^\perp(\xi_i)\prod_j\mathcal E(z_j)$ at $p=0$, that
  is, in $\prod_{i,j}(1+\xi_iz_j)$, as $\mathcal E(z)$ is $1$ at $p=0$. So
  it is the number of $0$--$1$ matrices with row sums $\mu$ and column
  sums~$\beta$. Such a matrix exists only if $\beta$ is dominated by the
  conjugate partition $\mu'$ of $\mu$, and for $\beta=\mu'$ there is
  exactly one~\cite{Macdonald1995}. So the matrix
  $(\langle h_\mu,\mathsf e_{\alpha'}\rangle)_{\mu,\alpha}$ is unitriangular
  for an order of the partitions of $E$ that extends dominance, and has
  determinant~$1$. Hence the basis $(f_\beta)$ consists of integer
  combinations of the $h_\mu$, so $f_\beta\in V_\Z$; and the
  $\mathsf e_\beta$-coordinate of $q\in V_E$ is $\langle f_\beta,q\rangle$
  by the definition of $(f_\beta)$.
\end{proof}

\paragraph{Modes.}
For $k\ge1$ let $\nabla_{-k}$ be the multiplication by $p_k$ and
$\nabla_k=p_k^\perp=k\,\partial/\partial p_k$; so
$[\nabla_k,\nabla_{-l}]=k\one[k=l]$ for $k,l\ge1$, and all other pairs
commute. For an integer $n\ge1$ and a formal variable $\varpi$ let
$\mathcal A_n(\varpi)=\sum_{k\neq0}\binom{-k-1}{n-1}\nabla_k\,\varpi^{-k-n}$,
and let $\mathcal A_n^-(\varpi)$ and $\mathcal A_n^+(\varpi)$ be its parts
with $k<0$ and with $k>0$, so that
$\mathcal A_n^-(\varpi)=\sum_{l\ge n}\binom{l-1}{n-1}p_l\varpi^{l-n}$. For a
partition $\beta$ with parts $\beta_1,\dots,\beta_l$, let $Y(p_\beta,\varpi)$
be the \emph{normally ordered product} of
$\mathcal A_{\beta_1}(\varpi),\dots,\mathcal A_{\beta_l}(\varpi)$: the sum,
over the choices of $\mathcal A_{\beta_i}^-$ or $\mathcal A_{\beta_i}^+$ for
every $i$, of the product with the chosen parts $\mathcal A^-$ to the left
of the chosen parts $\mathcal A^+$. Extend $Y$ linearly to~$V$, and for
$a\in V_{\mathsf h'}$ write
$Y(a,\varpi)=\sum_{r\in\Z}a[r]\,\varpi^{r-\mathsf h'}$. Then the \emph{mode}
$a[r]$ maps $V_E$ to $V_{E+r}$, and only finitely many terms of the
expansion act on~$V_E$. For $a=\sum_{\mathsf h'}\bar a_{\mathsf h'}$ with
$\bar a_{\mathsf h'}\in V_{\mathsf h'}$, let
$a[r]=\sum_{\mathsf h'}\bar a_{\mathsf h'}[r]$. Writing the first factor of
$Y(p_na',\varpi)$ separately gives, for every homogeneous $a'\in V$,
\begin{equation}\label{eq:modes}
  (p_na')[r]=\sum_{l\ge n}\binom{l-1}{n-1}\nabla_{-l}\,a'[r-l]
  +\sum_{k\ge1}\binom{-k-1}{n-1}a'[r+k]\,\nabla_k,
\end{equation}
and $1[r]=\one[r=0]\,\mathrm{Id}$. The parts $\mathcal A^+$ annihilate
$1\in V_0$, so
$Y(b,\varpi)1=\prod_i\mathcal A^-_{\beta_i}(\varpi)1=p_\beta+O(\varpi)$ for
$b=p_\beta\in V_{\mathsf h}$; hence, for every $b\in V_{\mathsf h}$,
\begin{equation}\label{eq:vacuum}
  b[\mathsf h]1=b\qquad\text{and}\qquad b[r]1=0\ \text{ for }r<\mathsf h .
\end{equation}

For a rational function $\mathcal R$ whose denominator is a power of
$\varpi-\zeta$, for formal variables $\varpi,\zeta$, let
$\iota_{\varpi,\zeta}\mathcal R$ and $\iota_{\zeta,\varpi}\mathcal R$ be its
expansions in nonnegative powers of $\zeta/\varpi$ and of $\varpi/\zeta$;
both expansions are ring homomorphisms, commute with $\partial_\varpi$ and
$\partial_\zeta$, and agree on polynomials, and
$(\iota_{\varpi,\zeta}-\iota_{\zeta,\varpi})(\varpi-\zeta)^{-1}=\delta(\varpi,\zeta)$
with $\delta(\varpi,\zeta)=\sum_{n\in\Z}\varpi^{-n-1}\zeta^n$.

\begin{lemma}[locality]\label{lem:locality}
  Let $\mathsf h,\mathsf h'\ge0$ be integers with
  $H=\mathsf h'+\mathsf h\ge1$, and let $a\in V_{\mathsf h'}$ and
  $b\in V_{\mathsf h}$. Then, with $C=a[-\mathsf h]\,b\in V_0=\mathbb Q$,
  \begin{equation}\label{eq:locality}
    (\varpi-\zeta)^H\,[Y(a,\varpi),Y(b,\zeta)]=0,\qquad
    (\varpi-\zeta)^{H-1}\,[Y(a,\varpi),Y(b,\zeta)]=C\,\delta(\varpi,\zeta)\,\mathrm{Id}.
  \end{equation}
\end{lemma}

\begin{proof}
  Since
  $\mathcal A_n(\varpi)=\frac1{(n-1)!}\partial_\varpi^{n-1}\mathcal A_1(\varpi)$
  and
  $[\mathcal A^+_1(\varpi),\mathcal A^-_1(\zeta)]=\sum_{k\ge1}k\varpi^{-k-1}\zeta^{k-1}=\iota_{\varpi,\zeta}(\varpi-\zeta)^{-2}$,
  we have, for $n,n'\ge1$,
  \[
    [\mathcal A^+_n(\varpi),\mathcal A^-_{n'}(\zeta)]=\iota_{\varpi,\zeta}\mathcal R_{n,n'},\qquad
    [\mathcal A^+_{n'}(\zeta),\mathcal A^-_n(\varpi)]=\iota_{\zeta,\varpi}\mathcal R_{n,n'},
  \]
  with
  $\mathcal R_{n,n'}=\frac{\partial_\varpi^{n-1}\partial_\zeta^{n'-1}}{(n-1)!\,(n'-1)!}(\varpi-\zeta)^{-2}=\mathsf r_{n,n'}(\varpi-\zeta)^{-n-n'}$
  for an integer $\mathsf r_{n,n'}$; these commutators are scalars, and the
  parts $\mathcal A^-$ commute with each other, as do the
  parts~$\mathcal A^+$. If operators $\mathsf A_1,\dots,\mathsf A_{t'}$
  commute with each other, $\mathsf B_1,\dots,\mathsf B_t$ commute with each
  other, and every $[\mathsf A_i,\mathsf B_j]=\mathsf c_{ij}$ is a scalar,
  then $\mathsf A_1\cdots\mathsf A_{t'}\mathsf B_1\cdots\mathsf B_t$ is the
  sum, over the partial matchings $\mathsf m$ between $[t']$ and $[t]$, of
  $\prod_{(i,j)\in\mathsf m}\mathsf c_{ij}$ times the product of the
  unmatched $\mathsf B_j$ followed by the unmatched $\mathsf A_i$, by
  induction on~$t'$.

  By linearity we may assume that $a=p_\mu$ and $b=p_\beta$, with parts
  $\mu_1,\dots,\mu_l$ and $\beta_1,\dots,\beta_{l'}$. Expanding both normally
  ordered products in $Y(a,\varpi)Y(b,\zeta)$ and applying this rule to the
  parts $\mathcal A^+$ of the first and the parts $\mathcal A^-$ of the
  second gives
  \[
    Y(a,\varpi)Y(b,\zeta)=\sum_{\mathsf m}\Bigl(\iota_{\varpi,\zeta}\prod_{(i,j)\in\mathsf m}\mathcal R_{\mu_i,\beta_j}\Bigr)\,\mathcal N_{\mathsf m}(\varpi,\zeta),
  \]
  over the partial matchings $\mathsf m$ between the parts of $\mu$ and
  those of $\beta$, where $\mathcal N_{\mathsf m}$ is the normally ordered
  product of the $\mathcal A_{\mu_i}(\varpi)$ and the
  $\mathcal A_{\beta_j}(\zeta)$ of the unmatched parts;
  $Y(b,\zeta)Y(a,\varpi)$ is the same sum with $\iota_{\zeta,\varpi}$. On
  every $V_E$, the coefficient of each power of $\varpi$ and $\zeta$ is a
  finite sum. The product over $\mathsf m$ is
  $\mathsf r_{\mathsf m}(\varpi-\zeta)^{-H_{\mathsf m}}$ with an integer
  $\mathsf r_{\mathsf m}$ and
  $H_{\mathsf m}=\sum_{(i,j)\in\mathsf m}(\mu_i+\beta_j)\le H$, with equality
  only if $\mathsf m$ matches all parts of both, and then
  $\mathcal N_{\mathsf m}=\mathrm{Id}$. Multiplying the commutator by
  $(\varpi-\zeta)^H$, respectively $(\varpi-\zeta)^{H-1}$, turns every
  $(\iota_{\varpi,\zeta}-\iota_{\zeta,\varpi})(\varpi-\zeta)^{-H_{\mathsf m}}$
  into $0$ or into $\delta(\varpi,\zeta)$, which gives \eqref{eq:locality}
  with $C$ the sum of $\mathsf r_{\mathsf m}$ over the matchings of all
  parts. Applied to $1$, every $\mathcal N_{\mathsf m}$ with an unmatched
  part gives an element of positive degree, so the component of
  $Y(a,\varpi)Y(b,\zeta)1$ in $V_0$ is
  $C\,\iota_{\varpi,\zeta}(\varpi-\zeta)^{-H}=C\varpi^{-H}+\dots$; its
  coefficient of $\varpi^{-H}\zeta^0$ is also
  $a[-\mathsf h]\,b[\mathsf h]1=a[-\mathsf h]\,b$ by \eqref{eq:vacuum}, so
  $C=a[-\mathsf h]\,b$.
\end{proof}

Let $\mathsf h\ge1$ be an integer, $b\in V_{\mathsf h}$ and
$a=\sum_{\mathsf h'\le\mathsf h}\bar a_{\mathsf h'}$ with
$\bar a_{\mathsf h'}\in V_{\mathsf h'}$. Let
$a\langle i\rangle=\sum_{\mathsf h'}\binom{\mathsf h'+\mathsf h}{i}\bar a_{\mathsf h'}$
and, for $\theta\in\Z$,
\begin{equation}\label{eq:pi-theta}
  \Pi_\theta(a,b)=\sum_{i=0}^{2\mathsf h}(-1)^i\,a\langle i\rangle[\theta-\mathsf h+i]\;b[\mathsf h-\theta-i],
\end{equation}
and let $\Pi'_\theta(a,b)$ be the same sum with the two factors of every
product exchanged.

\begin{lemma}[three identities]\label{lem:three-identities}
  For $a$, $b$ and $\mathsf h$ as above, the operators
  of~\eqref{eq:pi-theta} satisfy the following.
  \begin{enumerate}[label=(\roman*)]
    \item\label{it:pi-exchange} $\Pi_\theta(a,b)=\Pi'_\theta(a,b)$ for
      every $\theta\in\Z$;
    \item\label{it:pi-vanish} on $V_{\mathsf h}$, $\Pi_\theta(a,b)=0$ for
      $|\theta|>2\mathsf h$;
    \item\label{it:pi-sum} on $V_{\mathsf h}$,
      $\sum_{|\theta|\le2\mathsf h}\Pi_\theta(a,b)=(a[-\mathsf h]\,b)\cdot\mathrm{Id}$.
  \end{enumerate}
\end{lemma}

\begin{proof}
  By linearity we may assume that $a\in V_{\mathsf h'}$ for some
  $\mathsf h'\le\mathsf h$; let $H=\mathsf h'+\mathsf h$, so
  $1\le H\le2\mathsf h$. The coefficient of $\varpi^\theta\zeta^{-\theta}$ in
  $(\varpi-\zeta)^HY(a,\varpi)Y(b,\zeta)$ is $\Pi_\theta(a,b)$, and in
  $(\varpi-\zeta)^HY(b,\zeta)Y(a,\varpi)$ it is $\Pi'_\theta(a,b)$, so
  \eqref{eq:locality} gives~\ref{it:pi-exchange}. Let
  $U_\theta=\sum_{i=0}^{H-1}(-1)^i\binom{H-1}{i}a[\theta-\mathsf h+i]\,b[\mathsf h-\theta-i]$,
  the coefficient of $\varpi^{\theta-1}\zeta^{-\theta}$ in
  $(\varpi-\zeta)^{H-1}Y(a,\varpi)Y(b,\zeta)$, and let $U'_\theta$ be the
  same with the factors exchanged. By \eqref{eq:locality},
  $U_\theta-U'_\theta=(a[-\mathsf h]\,b)\cdot\mathrm{Id}$, the coefficient of
  $\varpi^{\theta-1}\zeta^{-\theta}$ in $\delta(\varpi,\zeta)$ being~$1$. By
  Pascal's rule $\Pi_\theta(a,b)=U_\theta-U_{\theta+1}$, so the sum
  in~\ref{it:pi-sum} is $U_{-2\mathsf h}-U_{2\mathsf h+1}$. On
  $V_{\mathsf h}$, $b[\mathsf h-\theta-i]$ vanishes for $\theta>2\mathsf h$
  and $i\ge0$, as it lowers the degree below $0$, so $U_{2\mathsf h+1}=0$ and
  $\Pi_\theta(a,b)=0$ for $\theta>2\mathsf h$; and $a[\theta-\mathsf h+i]$
  vanishes for $\theta+i<0$, so $U'_{-2\mathsf h}=0$, as
  $i\le H-1<2\mathsf h$, and $\Pi'_\theta(a,b)=0$ for $\theta<-2\mathsf h$,
  as $i\le H\le2\mathsf h$. Together with~\ref{it:pi-exchange} this
  gives~\ref{it:pi-vanish} and~\ref{it:pi-sum}.
\end{proof}

The next two lemmas are the step that removes the division: the modes of
symmetric functions with integer coefficients preserve~$V_\Z$. The
definition of the modes involves the binomial coefficients
$\binom{-k-1}{n-1}$ and the operators $\nabla_k=k\,\partial/\partial p_k$,
which do not preserve $V_\Z$ one by one; the normally ordered form of the
generating function shows that their combinations do.

\begin{lemma}[normal ordering]\label{lem:normal-ordering}
  Let $Y(\mathcal H(z),\varpi)=\sum_{n\ge0}Y(h_n,\varpi)z^n$. For every
  integer $E\ge0$ and every $q\in V_E$,
  \[
    Y(\mathcal H(z),\varpi)\,q=\mathcal H(\varpi+z)\,\mathcal E(-\varpi)\cdot
    \mathcal H^\perp(\varpi^{-1})\,\mathcal E^\perp\bigl(-(\varpi+z)^{-1}\bigr)\,q,
  \]
  where $(\varpi+z)^{-1}$ is expanded in nonnegative powers of~$z$: the
  right side applies the two differential operators to $q$ and multiplies
  the result by the two series.
\end{lemma}

\begin{proof}
  On $V_E$, and for a fixed power of $\varpi$ and of $z$, only the
  $\nabla_k$ with $|k|$ bounded in terms of $E$ and these powers
  contribute, so we may compute with commuting symbols in place of the
  $\nabla_k$ and order them at the end. Hence $Y(\cdot,\varpi)$ is the
  composition of the ring homomorphism $p_n\mapsto\mathcal A_n(\varpi)$ into
  the ring of these symbols with normal ordering, which places the symbols
  $\nabla_k$ with $k<0$ to the left of those with $k>0$. Let
  $\Upsilon(\varpi)=-\sum_{k\neq0}\nabla_k\,\varpi^{-k}/k$. As
  $\binom{-k-1}{n-1}/n=-\binom{-k}{n}/k$, we have
  $\sum_{n\ge1}\mathcal A_n(\varpi)\,z^n/n=\Upsilon(\varpi+z)-\Upsilon(\varpi)$,
  with $(\varpi+z)^{-k}$ expanded in powers of~$z$. So the homomorphism
  maps $\mathcal H(z)=\exp(\sum_np_nz^n/n)$ to
  $\exp(\Upsilon(\varpi+z)-\Upsilon(\varpi))$. The terms of $\Upsilon(\varpi)$
  with $k<0$ sum to $\sum_{l\ge1}p_l\varpi^l/l$, the logarithm of
  $\mathcal H(\varpi)$, and those with $k>0$ to
  $-\sum_{k\ge1}\varpi^{-k}\,\partial/\partial p_k$, the logarithm of
  $\mathcal E^\perp(-\varpi^{-1})$, whose inverse is
  $\mathcal H^\perp(\varpi^{-1})$. So
  $\exp(\Upsilon(\varpi+z)-\Upsilon(\varpi))$ is the product of
  $\mathcal H(\varpi+z)\mathcal H(\varpi)^{-1}=\mathcal H(\varpi+z)\mathcal E(-\varpi)$,
  which consists of symbols $\nabla_k$ with $k<0$, and of
  $\mathcal H^\perp(\varpi^{-1})\,\mathcal E^\perp(-(\varpi+z)^{-1})$, which
  consists of symbols with $k>0$ and is therefore applied first.
\end{proof}

\begin{lemma}[modes preserve the lattice]\label{lem:modes-integral}
  If $a\in V_\Z$ and $r\in\Z$, then $a[r]$ maps $V_\Z$ into itself.
\end{lemma}

\begin{proof}
  The homogeneous parts of $a$ lie in $V_\Z$, and the products
  $h_{\alpha_1}\cdots h_{\alpha_l}$ span $V_\Z$ over~$\Z$, so we may assume
  that $a$ is such a product. We compute with symbols as in the proof of
  \cref{lem:normal-ordering}. After the binomial expansions of
  $(\varpi+z)^n$ and $(\varpi+z)^{-n}$, each coefficient of a power of
  $\varpi$ and of $z$ in the formula of \cref{lem:normal-ordering} is, on
  each $V_E$, a finite sum of integer multiples of products
  $\hat f\,\hat q^\perp$, where $\hat f$ stands for the multiplication by
  some $f\in V_\Z$ and $\hat q^\perp$ for $q^\perp$ with $q\in V_\Z$. Such
  sums form a ring, so the same holds for the coefficients of
  $Y(h_{\alpha_1}\cdots h_{\alpha_l},\varpi)$, which is, before normal
  ordering, the product of the coefficients of
  $z^{\alpha_1},\dots,z^{\alpha_l}$. After normal ordering,
  $\hat f\,\hat q^\perp$ is the operator $b\mapsto f\cdot q^\perp b$, which
  maps $V_\Z$ into itself by
  \cref{lem:dual-basis}\ref{it:dual-perp}.
\end{proof}

\begin{lemma}[pairing]\label{lem:pairing}
  Let $\Xi$ be the ring endomorphism of $V$ with
  $\Xi(p_n)=(-1)^{n-1}\sum_{j=1}^n\binom njp_j$ for every $n\ge1$. Then
  $\Xi(V_\Z)\subseteq V_\Z$, and
  $\Xi(f)[-\mathsf h]\,b=\langle f,b\rangle$ for every integer
  $\mathsf h\ge0$ and all $f,b\in V_{\mathsf h}$.
\end{lemma}

\begin{proof}
  For the first part, $\Xi$ is the ring endomorphism with
  $p_n\mapsto(-1)^{n-1}p_n$, which maps $\mathcal H(z)$ to $\mathcal E(z)$
  and hence $h_n$ to $\mathsf e_n$, followed by the ring endomorphism
  $\Xi'$ with $\Xi'(p_n)=\sum_{j=1}^n\binom njp_j$. As
  $\sum_{n\ge j}\binom nj\frac{z^n}n=\frac1j\bigl(\frac z{1-z}\bigr)^j$, we
  have $\Xi'(\mathcal H(z))=\mathcal H(z/(1-z))$, so
  $\Xi'(h_n)=\sum_{m=1}^n\binom{n-1}{m-1}h_m$ for $n\ge1$. So both maps
  send $V_\Z=\Z[h_1,h_2,\dots]$ into $V_\Z$.

  For the second part let $b\in V_{\mathsf h}$. For a partition $\beta$
  with parts $\beta_1,\dots,\beta_l$, the vector $p_\beta[-\mathsf h]\,b$
  lies in $V_0$, so the terms of the normal ordering that contain some
  $\nabla_k$ with $k<0$, whose images lie in $p_{-k}V$, contribute nothing,
  and
  \[
    p_\beta[-\mathsf h]\,b=\sum_{\substack{k_1,\dots,k_l\ge1\\k_1+\dots+k_l=\mathsf h}}\
    \prod_{i=1}^l\binom{-k_i-1}{\beta_i-1}\;p_{k_1}^\perp\cdots p_{k_l}^\perp\,b .
  \]
  Let $\mu$ be a partition of $\mathsf h$ with parts $\mu_1,\dots,\mu_l$.
  Expanding $\Xi(p_\mu)=\prod_i\Xi(p_{\mu_i})$ and applying this formula
  to every product of power sums gives $\Xi(p_\mu)[-\mathsf h]\,b$ as the
  same sum over $k_1,\dots,k_l$ with the factor
  $(-1)^{\mu_i-1}\sum_{j=1}^{\mu_i}\binom{\mu_i}j\binom{-k_i-1}{j-1}=(-1)^{\mu_i-1}\binom{\mu_i-k_i-1}{\mu_i-1}$
  in place of $\binom{-k_i-1}{\beta_i-1}$, by Vandermonde's identity. For
  $1\le k_i<\mu_i$ this factor is $0$, and for $k_i=\mu_i$ it is $1$. As the
  $k_i$ and the $\mu_i$ both sum to $\mathsf h$, only $k_i=\mu_i$ for all $i$
  contributes, and
  $\Xi(p_\mu)[-\mathsf h]\,b=p_\mu^\perp b=\langle p_\mu,b\rangle$; the
  claim follows by linearity.
\end{proof}

Let $\lambda,\mathsf h\ge1$ be integers with
$\mathsf p(\mathsf h)\ge2^\lambda$, and let $x\mapsto\mu(x)$ be an
injective map from $\bits^\lambda$ to the partitions of~$\mathsf h$. For
$x,y,u,v\in\bits^\lambda$ and an integer $\theta$ with
$|\theta|\le2\mathsf h$ let $a_x=\Xi(f_{\mu(x)})$,
$b_v=\mathsf e_{\mu(v)}$ and
\begin{equation}\label{eq:pieces-explicit}
  A_\theta(x,y,u,v)=\bigl\langle f_{\mu(u)},\,\Pi_\theta(a_x,b_v)\,\mathsf e_{\mu(y)}\bigr\rangle ,
\end{equation}
with $(f_\beta)$, $\Pi_\theta$ and $\Xi$ as in
\cref{lem:dual-basis}, \eqref{eq:pi-theta} and \cref{lem:pairing}.

\begin{lemma}[pieces from symmetric functions]\label{lem:pieces-explicit}
  The functions $A_\theta$ of~\eqref{eq:pieces-explicit} satisfy
  $\sum_{|\theta|\le2\mathsf h}A_\theta=T$, and every $A_\theta$ has
  integer-valued decompositions with at most
  $(2\mathsf h+1)\,\mathsf p(2\mathsf h+\theta)$ labels across the row cut
  and at most $(2\mathsf h+1)\,\mathsf p(2\mathsf h-\theta)$ labels across
  the column cut.
\end{lemma}

\begin{proof}
  The homogeneous parts of $a_x$ have degree at most $\mathsf h$ and lie in
  $V_\Z$, by \cref{lem:dual-basis}\ref{it:dual-dual} and \cref{lem:pairing},
  and $b_v\in V_\Z\cap V_{\mathsf h}$. By
  \cref{lem:three-identities}\ref{it:pi-sum} and \cref{lem:pairing},
  \[
    \sum_{|\theta|\le2\mathsf h}A_\theta=\langle f_{\mu(x)},\mathsf e_{\mu(v)}\rangle\,\langle f_{\mu(u)},\mathsf e_{\mu(y)}\rangle=\one[\mu(x)=\mu(v)]\,\one[\mu(u)=\mu(y)]=T .
  \]
  Inserting the identity
  $\sum_\varsigma\mathsf e_\varsigma\langle f_\varsigma,\cdot\rangle$ of
  the relevant $V_E$ between the two factors of every product, in
  $\Pi'_\theta(a_x,b_v)$ for the first sum, which is allowed by
  \cref{lem:three-identities}\ref{it:pi-exchange}, and in
  $\Pi_\theta(a_x,b_v)$ for the second, gives
  \[
    A_\theta=\sum_{i=0}^{2\mathsf h}\sum_{|\varsigma|=\theta+i}(-1)^i
    \bigl\langle f_\varsigma,a_x\langle i\rangle[\theta-\mathsf h+i]\,\mathsf e_{\mu(y)}\bigr\rangle
    \bigl\langle f_{\mu(u)},b_v[\mathsf h-\theta-i]\,\mathsf e_\varsigma\bigr\rangle
  \]
  and the same with
  $\bigl\langle f_{\mu(u)},a_x\langle i\rangle[\theta-\mathsf h+i]\,\mathsf e_\varsigma\bigr\rangle\bigl\langle f_\varsigma,b_v[\mathsf h-\theta-i]\,\mathsf e_{\mu(y)}\bigr\rangle$
  summed over $|\varsigma|=2\mathsf h-\theta-i$. The first sum is a
  decomposition across the row cut and the second across the column cut,
  with the pairs $(i,\varsigma)$ as labels. Every factor is an
  $\mathsf e_\beta$-coordinate of an element of $V_\Z$, by
  \cref{lem:modes-integral}, and hence an integer
  (\cref{lem:dual-basis}). As $\mathsf p$ is nondecreasing and
  $\theta+i\le2\mathsf h+\theta$, the first sum has at most
  $(2\mathsf h+1)\,\mathsf p(2\mathsf h+\theta)$ labels, and the second at
  most $(2\mathsf h+1)\,\mathsf p(2\mathsf h-\theta)$.
\end{proof}

One of the two cuts alone can need about $\mathsf p(4\mathsf h)$ labels,
namely for $\theta$ near $\pm2\mathsf h$, but then the other needs few. To
bound the product we use explicit bounds on the number of partitions, whose
growth is given by the asymptotic formula of Hardy and
Ramanujan~\cite{HardyRamanujan1918}. For every integer $E\ge1$, Lehmer's
estimate of the remainder of the series for
$\mathsf p(E)$~\cite{Lehmer1939} gives, as Bessenrodt and Ono
observe~\cite{BessenrodtOno2016},
\begin{equation}\label{eq:lehmer}
  \frac{\sqrt3}{12E}\Bigl(1-\frac1{\sqrt E}\Bigr)\mathrm e^{\frac\pi6\sqrt{24E-1}}<\mathsf p(E)
  <\frac{\sqrt3}{12E}\Bigl(1+\frac1{\sqrt E}\Bigr)\mathrm e^{\frac\pi6\sqrt{24E-1}}.
\end{equation}
Let $c_{\mathsf p}=\pi\sqrt{2/3}$.

\begin{lemma}[number of partitions]\label{lem:part-lower}
  For every integer $E\ge0$,
  \[
    c_{\mathsf p}\sqrt E-\ln(E+2)-5\ \le\ \ln\mathsf p(E)\ \le\ c_{\mathsf p}\sqrt E .
  \]
\end{lemma}

\begin{proof}
  As $\mathsf p(0)=\mathsf p(1)=1$ and $c_{\mathsf p}<5$, both bounds hold for $E\le1$.
  Let $E\ge2$. Then $\frac\pi6\sqrt{24E-1}<\frac\pi6\sqrt{24E}=c_{\mathsf p}\sqrt E$ and
  $\frac{\sqrt3}{12E}(1+\frac1{\sqrt E})<1$, so the upper bound follows
  from~\eqref{eq:lehmer}. For the lower bound,
  $c_{\mathsf p}\sqrt E-\frac\pi6\sqrt{24E-1}=\frac\pi6\bigl(\sqrt{24E}-\sqrt{24E-1}\bigr)<1$, and
  $\ln\bigl(\frac{\sqrt3}{12E}(1-\frac1{\sqrt E})\bigr)\ge-\ln E-\ln\frac{12}{\sqrt3}+\ln\bigl(1-\frac1{\sqrt2}\bigr)>-\ln E-4$,
  as $\ln(12/\sqrt3)<1.94$ and $\ln(1-1/\sqrt2)>-1.23$.
\end{proof}

\begin{proof}[Proof of \cref{lem:pieces}]
  Let $\mathsf h\ge2$ be the least integer with
  $\mathsf p(\mathsf h)\ge2^\lambda$, let $\mu(x)$ be the partition of
  $\mathsf h$ with number $x\in\bits^\lambda$, read as an integer, in the
  lexicographic order, let $I_\lambda=\{-2\mathsf h,\dots,2\mathsf h\}$, and
  let the $A_\theta$ and their decompositions be those of
  \cref{lem:pieces-explicit}, which gives~\ref{it:pieces-sum}. Let
  $c^\rowo_\theta$ and $c^\colo_\theta$ be the binary logarithms of the
  numbers of labels of the two decompositions, rounded up, and let
  $c_{\mathrm{HR}}=c_{\mathsf p}/\ln2$. By \cref{lem:part-lower},
  $\log\mathsf p(E)\le c_{\mathrm{HR}}\sqrt E$ for $E\ge0$; with
  $\sqrt{2\mathsf h+\theta}+\sqrt{2\mathsf h-\theta}\le2\sqrt{2\mathsf h}$,
  which is the concavity of the square root,
  \[
    c^\rowo_\theta+c^\colo_\theta\le2\sqrt2\,c_{\mathrm{HR}}\sqrt{\mathsf h}
    +2\log(2\mathsf h+1)+2 .
  \]
  As $\mathsf p(\mathsf h-1)<2^\lambda$ (for $\mathsf h=2$ because
  $\mathsf p(1)=1$), the lower bound of \cref{lem:part-lower} gives
  $c_{\mathrm{HR}}\sqrt{\mathsf h-1}<\lambda+\log(\mathsf h+1)+8$, so
  $\mathsf h=O(\lambda^2)$ and
  $c_{\mathrm{HR}}\sqrt{\mathsf h}\le c_{\mathrm{HR}}\sqrt{\mathsf h-1}+c_{\mathrm{HR}}\le\lambda+O(\log2\lambda)$,
  which gives~\ref{it:pieces-rank} and $|I_\lambda|=4\mathsf h+1\le(2\lambda)^{c_0}$ for a suitable~$c_0$.

  For~\ref{it:pieces-time}, all spaces involved are $V_E$ with
  $E\le4\mathsf h$, of dimension at most
  $\mathsf p(4\mathsf h)=2^{O(\lambda)}$. For $q\in V_E$ let $\|q\|$ and
  $\|q\|_{\mathsf e}$ be the sums of the absolute values of its coordinates in the
  bases $(p_\alpha)$ and $(\mathsf e_\alpha)$; both are submultiplicative. By Newton's
  identities, $\|\mathsf e_n\|\le\frac1n\sum_{k=1}^n\|\mathsf e_{n-k}\|\le1$ by induction,
  and $p_n=(-1)^{n-1}\bigl(n\mathsf e_n-\sum_{k=1}^{n-1}(-1)^{k-1}p_k\mathsf e_{n-k}\bigr)$
  gives $\|p_n\|_{\mathsf e}\le n2^n$; so $\|\mathsf e_\varsigma\|\le1$ and
  $\|p_\alpha\|_{\mathsf e}\le4^E$ for partitions $\varsigma,\alpha$ of~$E$. As
  $f_\varsigma=\sum_\alpha\langle f_\varsigma,p_\alpha\rangle\,p_\alpha/\mathsf z_\alpha$ and
  $\langle f_\varsigma,p_\alpha\rangle$ is the $\mathsf e_\varsigma$-coordinate of
  $p_\alpha$, we get $\|f_\varsigma\|\le\mathsf p(E)\,4^E$, and
  $\|a_x\|\le2^{\mathsf h}\|f_{\mu(x)}\|$, as $\|\Xi(p_n)\|\le2^n$, and
  $\|a_x\langle i\rangle\|\le4^{\mathsf h}\|a_x\|$. On $V_E$
  the operators $\nabla_{-k}$ and $\nabla_k$ increase $\|\cdot\|$ by
  factors of at most $1$ and $E$, and \eqref{eq:modes}, applied once for
  each of the at most $\mathsf h$ parts of $\beta$, with binomial coefficients
  of at most $2^{O(\mathsf h)}$ for $l,k\le8\mathsf h$, shows that $p_\beta[r]$
  increases it by a factor of at most $2^{O(\mathsf h^2)}$. As
  $\langle q,q'\rangle\le\max_\alpha \mathsf z_\alpha\,\|q\|\,\|q'\|$ and
  $\mathsf z_\alpha\le E^E$, every value in~\ref{it:pieces-time} has absolute value at
  most $2^{O(\mathsf h^2)}=2^{O(\lambda^4)}$, so it has $O(\lambda^4)$ bits.
  The same recursions compute the coordinates of the $\mathsf e_\varsigma$, the
  $p_\alpha$, the $f_\varsigma$ and the $a_x$, and the matrices of the
  operators $p_\beta[r]$ on the spaces $V_E$, in time $2^{O(\lambda)}$, so every
  value is computed in time $2^{O(\lambda)}$ as a sum of $2^{O(\lambda)}$
  products of $O(1)$ such numbers.
\end{proof}

\subsection{The running time of the preprints}\label{sec:sqrt-proof}

The proof of \cref{thm:rcsp-sqrt} groups the rows into classes of equal size
by the following lemma, whose deviation term is smaller than that of
\cref{lem:grouping} when the rows are many.

\begin{lemma}[balanced grouping]\label{lem:grouping-balanced}
  Let $g\ge2$ and $K\ge1$ be integers such that $K$ divides $g$, and let
  $\zeta\in(0,1]$ and $P>0$ be reals with $2\zeta^2g\ge K\ln(2gK)$. Let $\cI$
  be a read-twice instance with variable set $X$ and $g$ constraints, each of
  width at most $P$, any two of which share variables of width at most
  $P/g$. There is a map $\pi$ from the constraints onto $[K]$ whose classes
  have $g/K$ constraints each, such that in $\cI/\pi$ any two classes share
  variables of width at most $\lambda^*=(2w(X)+2\zeta gP)/K^2$ and every
  class has internal width at most $\lambda^*/2$.
\end{lemma}

\begin{proof}
  For constraints $a\neq b$ let $w(a,b)$ be the width of the variables that
  they share, let $w(a,a)=0$, let $c_a=\sum_bw(a,b)\le P$ and
  $U=\sum_ac_a\le2w(X)$, and let $g_K=g/K$. Choose $\pi$ uniformly at random
  among the maps whose classes have $g_K$ constraints each, so that every class
  is a uniformly random set of $g_K$ constraints. For a class $\gamma$, the sum
  $\sum_{a\in\gamma}c_a$ is a sum of $g_K$ values in $[0,P]$ drawn without
  replacement, with mean $U/K$; for a constraint $a$ and a class $\gamma'$,
  the sum $\sum_{b\in\gamma'}w(a,b)$ is a sum of $g_K$ values in $[0,P/g]$
  drawn without replacement, with mean $c_a/K$. By Hoeffding's inequality,
  which also holds for sampling without replacement~\cite{Hoeffding1963},
  the first sum exceeds $(U+\zeta gP)/K$ with probability at most
  $\exp(-2(\zeta gP/K)^2/(g_KP^2))=\exp(-2\zeta^2g/K)$, and the second exceeds
  $(c_a+\zeta P)/K$ with probability at most
  $\exp(-2(\zeta P/K)^2/(g_K(P/g)^2))=\exp(-2\zeta^2g/K)$. Each of these
  probabilities is at most $1/(2gK)$, and there are $K+gK<2gK$ such events,
  so some $\pi$ avoids all of them. Then for all classes $\gamma,\gamma'$,
  equal or not,
  \[
    \sum_{a\in\gamma}\sum_{b\in\gamma'}w(a,b)\le\sum_{a\in\gamma}\frac{c_a+\zeta P}K
    \le\frac{U+\zeta gP}{K^2}+\frac{g_K\zeta P}K\le\frac{2w(X)+2\zeta gP}{K^2}.
  \]
  For $\gamma\neq\gamma'$ the left side is the width shared by $\gamma$ and
  $\gamma'$, and for $\gamma=\gamma'$ it is twice the internal width
  of~$\gamma$, the width of the variables shared by two constraints
  of~$\gamma$.
\end{proof}

The recursion uses the following numbers. Let $c_0$ be the constant of
\cref{lem:pieces}, and let $x_0\ge18$ be an integer with
$2^{x_0}\ge c_0+5$. For every integer $j\ge0$ let
\begin{equation}\label{eq:sqrt-params}
  \begin{gathered}
    \hat K_0=2^{x_0},\quad\hat g_j=2^{3j+x_0}\hat K_j,\quad
    \hat K_{j+1}=\hat g_j^{\,2},\quad\zeta_j=2^{-j-5},\quad
    \lambda_{0,j}=2^{2x_0+j},\quad
    \mathsf q_j=\frac{c_0\log(2\lambda_{0,j})}{4\lambda_{0,j}},\\
    \hat e_0=\tfrac12,\quad
    \hat e_{j+1}=(1/\sqrt2+3\zeta_j+\mathsf q_j)\,\hat e_j+\mathsf q_j+3/\hat K_j.
  \end{gathered}
\end{equation}

\begin{lemma}[parameters]\label{lem:sqrt-params}
  The numbers of~\eqref{eq:sqrt-params} satisfy the following for every
  integer $j\ge0$, with $\hat k_j=\log\hat K_j$.
  \begin{enumerate}[label=(\alph*)]
    \item\label{it:par-K} $x_02^j\le \hat k_j\le(3x_0+6)2^j$ and
      $\hat K_j<\hat K_{j+1}\le\hat K_j^{10}$.
    \item\label{it:par-e} $\hat e_j\le\frac12$ and $\hat e_j\le2^{4-j/2}$,
      hence $\hat e_j=O(1/\sqrt{\log\hat K_j})$.
    \item\label{it:par-g} $\hat K_j$ divides $\hat g_j$, $1/\hat g_j\le\zeta_j$,
      $2\zeta_j^2\hat g_j\ge\hat K_j\ln(2\hat g_j\hat K_j)$,
      $\log(2\lambda_{0,j})\le2\log\hat K_{j+1}$ and $c_0\lambda_{0,j}\le\hat K_{j+1}^2$.
  \end{enumerate}
\end{lemma}

\begin{proof}
  \ref{it:par-K} We have $\hat k_0=x_0$ and $\hat k_{j+1}=2\hat k_j+6j+2x_0$, so
  $\hat k_j\ge x_02^j$, and dividing by $2^{j+1}$ and summing gives
  $\hat k_j/2^j=x_0+\sum_{i<j}(6i+2x_0)/2^{i+1}\le3x_0+6$. Since
  $6j+2x_0\le8x_02^j\le8\hat k_j$, we get $\hat k_j<\hat k_{j+1}\le10\hat k_j$.

  \ref{it:par-e} Let $\hat r_l=1/\sqrt2+3\zeta_l+\mathsf q_l$. As
  $c_0<2^{x_0}$, we have $\mathsf q_l\le(2x_0+l+1)\,2^{-x_0-l-2}$, so
  $\sum_l\mathsf q_l<10^{-4}$ and $\mathsf q_l<10^{-4}$ for $x_0\ge18$.
  As $\log(1+y)\le y/\ln2$ for every real $y\ge0$ and $\sum_l\sqrt2(3\zeta_l+\mathsf q_l)/\ln2<\frac12$,
  every product of consecutive factors satisfies
  $\prod_{l=i}^{j-1}\hat r_l\le2^{1/2-(j-i)/2}$. Unrolling the recursion,
  \[
    \hat e_j=\hat e_0\prod_{l<j}\hat r_l+\sum_{i<j}\Bigl(\mathsf q_i+\frac3{\hat K_i}\Bigr)\prod_{l=i+1}^{j-1}\hat r_l
    \le2^{1-j/2}\Bigl(\frac12+\sum_{i\ge0}\Bigl(\mathsf q_i+\frac3{\hat K_i}\Bigr)2^{(i+1)/2}\Bigr)
    \le2^{4-j/2},
  \]
  because $\hat K_i\ge2^{x_02^i}$ and $x_0\ge18$. With
  $2^{-j/2}\le\sqrt{(3x_0+6)/\hat k_j}$ by~\ref{it:par-K}, this gives
  $\hat e_j=O(1/\sqrt{\log\hat K_j})$. Moreover $\hat r_l<0.81$, so
  $\hat e_j\le\frac12$ gives
  $\hat e_{j+1}\le0.41+\mathsf q_j+3\cdot2^{-18}\le\frac12$.

  \ref{it:par-g} The first claim holds as $\hat g_j/\hat K_j=2^{3j+x_0}$,
  and $\hat g_j\ge2^{3j+x_0}\ge2^{j+5}$ gives the second. For the third,
  $2\zeta_j^2\hat g_j=2^{j+x_0-9}\hat K_j$, while
  $\ln(2\hat g_j\hat K_j)\le1+3j+x_0+2\hat k_j\le1+3j+x_0+2(3x_0+6)2^j$, which is
  less than $2^{j+x_0-9}$ for $x_0\ge18$. Finally,
  $\log\hat K_{j+1}=2\hat k_j+6j+2x_0\ge4x_0+6j$, so
  $\log(2\lambda_{0,j})=2x_0+j+1\le\log\hat K_{j+1}$ and
  $c_0\lambda_{0,j}<2^{3x_0+j}\le\hat K_{j+1}^2$.
\end{proof}

The next lemma is the analogue of \cref{lem:amplify}, with the pieces of
\cref{lem:pieces} in place of the two pieces of \cref{lem:crossing}: its
algorithm sums over the choices of one piece for every rectangle and, in
each term, merges the rows or the columns, whichever gives the smaller
total width of the labels. It cuts
the four arguments of every crossing test into segments of length at most
$\lambda_{0,j}$ and applies \cref{lem:pieces} to each segment, so that
the values of the pieces are computed with a number of operations that does
not grow with~$\lambda$; this keeps the space polynomial
(\cref{prop:space}).

For a real $\hat C\ge1$ and integers $J\ge2$ and $\lambda\ge1$ let
$M_J(\lambda)=(J(\lambda+1))^{\hat CJ^2}$, which depends on~$\hat C$; it
serves as a factor $M$ in the sense of \cref{def:achievable}.

\begin{lemma}[amplification with integral pieces]\label{lem:amplify-pieces}
  There is a real $\hat C_0\ge1$, depending only on $c_0$ and $x_0$, such
  that the following holds for every real $\hat C\ge\hat C_0$, every integer
  $j\ge0$ and every $e\in(0,1]$, with the numbers
  of~\eqref{eq:sqrt-params}, $K=\hat K_j$ and $K'=\hat K_{j+1}$. If $e$ is
  achievable for $K$ with factor $M_K$, then
  $e'=(1/\sqrt2+3\zeta_j+\mathsf q_j)\,e+\mathsf q_j+3/K$ is achievable for
  $K'$ with factor~$M_{K'}$.
\end{lemma}

\begin{proof}
  Let $g=\hat g_j$, $\zeta=\zeta_j$, $\lambda_0=\lambda_{0,j}$ and
  $\mathsf q=\mathsf q_j$, so that $K'=g^2$, and let an algorithm that
  achieves $e$ for $K$ with factor $M_K$ be given. Let $\lambda\ge1$ be an
  integer and let $\cI$ be a $(K',\lambda)$-instance in normal form, with
  its constraints indexed by $[g]\times[g]$, and with the rectangles $Q$,
  $|Q|\le g^4/4$, of the proof of \cref{lem:amplify}.

  \emph{Step 1: expansion.} As in that proof, copy the variable of every
  diagonal pair, and let $t_q$ be the constraint with scope
  $\{x_q,y_q,u_q,v_q\}$ and function $T$ for every $q\in Q$. Let
  $n_{\mathrm{seg}}=\lceil\lambda/\lambda_0\rceil$, and cut $[\lambda]$ into $n_{\mathrm{seg}}$ segments of
  consecutive positions, of lengths $\mu_1,\dots,\mu_{n_{\mathrm{seg}}}\le\lambda_0$. The
  crossing test is the product of the crossing tests $T_{\mu_\varsigma}$ of
  the segments, applied to the restrictions of $x,y,u,v$ to the segments.
  By \cref{lem:pieces}\ref{it:pieces-sum} for each segment,
  $T=\sum_{\boldsymbol\theta}A_{\boldsymbol\theta}$, where
  $\boldsymbol\theta=(\theta_1,\dots,\theta_{n_{\mathrm{seg}}})$ ranges over
  $\Theta=I_{\mu_1}\times\dots\times I_{\mu_{n_{\mathrm{seg}}}}$ and
  $A_{\boldsymbol\theta}$ is the product over $\varsigma\in[n_{\mathrm{seg}}]$ of
  $A_{\theta_\varsigma}$ for $\mu_\varsigma$ applied to the restrictions to
  segment~$\varsigma$. The products of the decompositions of
  \cref{lem:pieces}\ref{it:pieces-rank} of the factors, with tuples of
  labels as labels, are decompositions of $A_{\boldsymbol\theta}$ of rank at
  most $2^{c^\rowo(\boldsymbol\theta)}$ across the row cut and at most
  $2^{c^\colo(\boldsymbol\theta)}$ across the column cut, with
  $c^\rowo(\boldsymbol\theta)=\sum_\varsigma c^\rowo_{\theta_\varsigma}$ and
  $c^\colo(\boldsymbol\theta)=\sum_\varsigma c^\colo_{\theta_\varsigma}$. As
  $n_{\mathrm{seg}}\le\lambda/\lambda_0+1$,
  \begin{equation}\label{eq:seg-sum}
    c^\rowo(\boldsymbol\theta)+c^\colo(\boldsymbol\theta)
    \le\sum_{\varsigma}\bigl(2\sqrt2\,\mu_\varsigma+c_0\log(2\lambda_0)\bigr)
    \le2\sqrt2\,\lambda+4\mathsf q\lambda+c_0\log(2\lambda_0),
  \end{equation}
  and $|\Theta|\le(2\lambda_0)^{c_0n_{\mathrm{seg}}}\le2^{4\mathsf q\lambda}(2\lambda_0)^{c_0}$.
  By \cref{lem:pieces}\ref{it:pieces-time}, a value of a function of these
  decompositions is a product of $n_{\mathrm{seg}}\le\lambda$ integers of at most
  $(2\lambda_0)^{c_0}$ bits, each computed with $2^{c_0\lambda_0}$
  operations; so it is computed, and mapped into $\Ring$ through
  $\Z\to\Ring$, with $2^{c_0\lambda_0}\poly(\lambda)$ operations. Linearity
  in each $t_q$ gives
  \[
    Z(\cI)=\sum_{\sigma\colon Q\to\Theta}Z(\cI_\sigma),
  \]
  where $t_q$ has the function $A_{\sigma(q)}$ in $\cI_\sigma$. There are at
  most $|\Theta|^{|Q|}\le2^{\mathsf qg^4\lambda}(2\lambda_0)^{c_0g^4/4}$ maps~$\sigma$.

  \emph{Step 2: merging rows or columns.} Fix $\sigma$. We merge the rows if
  $\sum_qc^\rowo(\sigma(q))\le\sum_qc^\colo(\sigma(q))$, and the columns
  otherwise; by symmetry, suppose that we merge the rows. Split every $t_q$
  across the row cut by the decomposition of Step~1 if
  $c^\rowo(\sigma(q))\le2\lambda$, and by the trivial decomposition with the
  label $(x_q,y_q)$, as in the proof of \cref{lem:amplify}, otherwise. The
  label of $q$ then has width $\alpha_q\le\min\{c^\rowo(\sigma(q)),2\lambda\}$,
  and by \eqref{eq:seg-sum}
  \[
    \sum_{q\in Q}\alpha_q\le\frac12\sum_{q\in Q}\bigl(c^\rowo(\sigma(q))+c^\colo(\sigma(q))\bigr)
    \le|Q|\Bigl(\bigl(\sqrt2+2\mathsf q\bigr)\lambda+\frac{c_0}2\log(2\lambda_0)\Bigr).
  \]
  Merge the constraints into rows as in Step~2 of the proof of
  \cref{lem:amplify}, and let $\mathcal M$ be the merged instance, with
  $Z(\mathcal M)=Z(\cI_\sigma)$. As there, two rows share variables of width
  at most $g^2\lambda$, every row has width at most $P=g^3\lambda$, and,
  with $|Q|\le g^4/4$, the variable set $X_{\mathcal M}$ of $\mathcal M$ has width
  \[
    w(X_{\mathcal M})\le\binom g2g\lambda+\sum_{q\in Q}\alpha_q
    \le\hat W:=\frac12\Bigl(\Bigl(\frac1{\sqrt2}+\mathsf q\Bigr)g^4+g^3\Bigr)\lambda+\frac{c_0}8g^4\log(2\lambda_0).
  \]
  A row has internal variables of width at most $g^3\lambda$ and merges at
  most $g+g^3$ constraints, so the function of a row is evaluated at one
  assignment with $2^{g^3\lambda+c_0\lambda_0}\poly(g\lambda)$ operations.

  \emph{Step 3: grouping and recursion.} By
  \cref{lem:sqrt-params}\ref{it:par-g}, \cref{lem:grouping-balanced} applies
  to $\mathcal M$ with $g$, $K$, $\zeta$ and $P=g^3\lambda$, as two rows share
  width at most $g^2\lambda=P/g$. It gives a map $\pi$ from the rows onto
  $[K]$, with classes of $g/K$ rows, which we find by trying the at most
  $K^g$ maps, such that $\mathcal M/\pi$ is a $(K,\lambda')$-instance with
  \[
    \lambda'=\Bigl\lceil\frac{2\hat W+2\zeta g^4\lambda}{K^2}\Bigr\rceil,
  \]
  in which every class has internal width at most $\lambda'/2$. As
  $g^3\le\zeta g^4$ by \cref{lem:sqrt-params}\ref{it:par-g},
  \begin{equation}\label{eq:lambda-pieces}
    K^2\lambda'\le\Bigl(\frac1{\sqrt2}+3\zeta+\mathsf q\Bigr)g^4\lambda+\frac{c_0}4g^4\log(2\lambda_0)+K^2 .
  \end{equation}
  Compute $Z(\mathcal M/\pi)=Z(\cI_\sigma)$ by the given algorithm, after the
  normal form of \cref{sec:normal}, which adds $\poly(K'\lambda)$
  operations to each evaluation. Each evaluation of the function of a class
  takes $2^{\lambda'/2}g$ evaluations of functions of rows.

  \emph{Operations.} Write $\Lambda_1=K'(\lambda+1)$. By
  \eqref{eq:lambda-pieces} and \cref{lem:sqrt-params}\ref{it:par-g}, with
  $\log(2\lambda_0)\le2\log K'$ and $c_0<2^{x_0}\le K$, we have
  $\lambda'\le2K'^2\lambda+2K'^3+1$, so $K(\lambda'+1)\le K'^5(\lambda+1)$
  and the given algorithm takes at most
  $2^{eK^2\lambda'}(K'^5(\lambda+1))^{\hat CK^2}\le2^{eK^2\lambda'}\Lambda_1^{5\hat CK^2}$
  operations, and each of its evaluations takes
  $2^{\lambda'/2+g^3\lambda+c_0\lambda_0}\poly(K'\lambda)$ operations. By
  \eqref{eq:lambda-pieces},
  \[
    eK^2\lambda'\le e\Bigl(\frac1{\sqrt2}+3\zeta+\mathsf q\Bigr)K'^2\lambda+c_0K'^2\log K'+K^2,
  \]
  and, as $g\ge2^{18}K$ and $K\ge2^{18}$,
  $\lambda'/2+g^3\lambda\le\frac2{K}K'^2\lambda+c_0K'^2\log K'+1$. With the at
  most $2^{\mathsf qK'^2\lambda}(2\lambda_0)^{c_0K'^2/4}\le2^{\mathsf qK'^2\lambda}\Lambda_1^{c_0K'^2/2}$
  maps $\sigma$, the at most $K^g\le2^{K'}$ maps $\pi$, the factor
  $2^{c_0\lambda_0}\le2^{K'^2}$ and the factor
  $\poly(K'\lambda)\le\Lambda_1^{O(1)}$ of the bookkeeping, the total number of operations is at most
  \[
    2^{e'K'^2\lambda}\,\Lambda_1^{5\hat CK^2+(3c_0+3)K'^2+O(1)}\le2^{e'K'^2\lambda}M_{K'}(\lambda),
  \]
  because, as $K^2\le K'^2/2^{36}$, the exponent of $\Lambda_1$ is at most $\hat CK'^2$
  once $\hat C\ge\hat C_0$ for a $\hat C_0$ large
  enough in terms of $c_0$ and of the constant in~$O(1)$.
\end{proof}

\begin{theorem}[the running time of the preprints]\label{thm:rcsp-sqrt}
  The partition function of an instance of Ring CSP with total width $L$ and
  largest constraint width $B$ can be computed with
  $2^{O(L/\sqrt{\log(2+L/B)})}$ operations.
\end{theorem}

\begin{proof}
  Let $\hat C\ge\hat C_0$, for the real $\hat C_0$ of \cref{lem:amplify-pieces}, be so large
  that brute force (\cref{sec:normal}) achieves $\hat e_0$ for $\hat K_0$
  with factor $M_{\hat K_0}$. By induction on $j$ with
  \cref{lem:amplify-pieces}, for every integer $j\ge0$ an algorithm
  $\mathcal B_j$ achieves $\hat e_j$ for $\hat K_j$ with factor
  $M_{\hat K_j}$; it is a
  single algorithm that takes $j$ as a further input, and $\mathcal B_j$
  calls $\mathcal B_{j-1}$ for $j\ge1$.

  \Cref{lem:general} with $K=\hat K_j\ge256$, $e=\hat e_j\le\frac12$
  (\cref{lem:sqrt-params}\ref{it:par-e}), $\mathcal B=\mathcal B_j$ and
  $M=M_{\hat K_j}$ gives at most
  \[
    2^{3\hat e_jL+O(L/\hat K_j^2+B\hat K_j^7)}\bigl(\hat K_j(L+1)\bigr)^{O(\hat K_j^2)}
  \]
  operations, since $L+5\hat K_j^3B+1\le6\hat K_j^3(L+1)$. Brute force
  handles the instances with $L/B<\hat K_0^9$. Otherwise choose the largest
  $j$ with $\hat K_j^9\le L/B$. Then $\hat K_{j+1}^9>L/B$, so
  $\hat K_j\ge(L/B)^{1/90}$ by \cref{lem:sqrt-params}\ref{it:par-K}, and
  $\hat e_j=O(1/\sqrt{\log(2+L/B)})$ by
  \cref{lem:sqrt-params}\ref{it:par-e}. The other terms of the exponent are
  $O(L/\hat K_j^2+L^{7/9}B^{2/9}+(L/B)^{2/9}\log L)$, which is
  $O(L/\sqrt{\log(2+L/B)})$.
\end{proof}

The numbers $\hat K_j$, $\hat e_j$ and $\zeta_j$ are those of Appendix~A of
the Anthropic ETH preprint~\cite{Claude2026ETH}, with its parameter $\rho$
equal to $1/\sqrt2$, and with the term $\mathsf q_j$ added for the
segments; that preprint proves the same bounds for its own parameters. As
there, the algorithm depends on $x_0$ and hence on the constant $c_0$ of
\cref{lem:pieces}, which we do not make explicit. The OpenAI ETH preprint
reaches the same running time for Boolean tensor networks, in the
form~\eqref{eq:openai-bound}, by a different route; as it stands, that
proof does not extend to every commutative ring (\cref{sec:related}).

\begin{remark}[the constant $C_\varepsilon$]\label{rem:necessary}
  For $\varepsilon\le1$, \cref{thm:rcsp} holds with
  $\log C_\varepsilon=2^{O(\varepsilon^{-2})}$, by the algorithm of
  \cref{thm:rcsp-sqrt}. Indeed, let $c\ge1$ be such that this algorithm uses
  at most $2^{cL/\sqrt{\log(2+L/B)}}$ operations. If
  $\log(2+L/B)\ge(c/\varepsilon)^{2}$, this is at most $2^{\varepsilon L}$.
  Otherwise $L<B\,2^{(c/\varepsilon)^{2}}$, and it is at most
  $2^{cL}\le C_\varepsilon^{\,B}$ for
  $\log C_\varepsilon=c\,2^{(c/\varepsilon)^{2}}$.

  In the other direction, over a ring with $1\ne0$, every deterministic
  algorithm needs at least $2^B$ evaluations in the worst case on the
  instances with one variable $x$ of width $B$ and one constraint with scope
  $\{x\}$, for which $L=B$; hence $C_\varepsilon\ge2^{1-\varepsilon}$. Indeed,
  an algorithm that evaluates the function $f=0$ at fewer than $2^B$ points
  gives the same output when $f$ is changed to $1$ at a point that it does not
  evaluate, although $Z=\sum_xf(x)$ changes from $0$ to~$1$.
\end{remark}

\begin{corollary}[\kSAT{} in the number of clauses]\label{cor:rates}
  Let $k\ge2$ be an integer. The number of satisfying assignments of a $k$-CNF
  formula on $n$ variables with $m$ clauses can be computed in time
  $2^{O(km/\sqrt{\log(2+m)})}$.
\end{corollary}

\begin{proof}
  After the reduction of \cref{sec:model}, the formula has $n'\le km$
  variables. Apply the
  algorithm of \cref{thm:rcsp-sqrt} to it over
  $\Z/2^{n'+1}\Z$, whose operations take time $\poly(n')=\poly(km)$, and
  convert by \cref{rem:cost}; the factor $\poly(km)$ is absorbed, since
  $\log(km)=O(km/\sqrt{\log(2+m)})$.
\end{proof}

\subsection{Weighted counting in the number of variables}\label{sec:weighted-rate}

In the proof of \cref{cor:main}, compute each $Z(\cI_{F_i})$ by
\cref{prop:rcsp-rate}, and let $\varepsilon=\varepsilon(n)=2^{-j}$ for
the largest integer $j\le\log\log n$ such that, for every $j'\in[j]$, the
computation of $\gamma_k(2^{-j'})$ ends within $n$ steps with a value of
at most $(\log n)^{1/122}$ (brute force if there is none). As $\gamma_k$ is
computable, $\varepsilon(n)\to0$. Each formula then has
total width $O(\gamma_k(\varepsilon)n)$, so that \cref{prop:rcsp-rate}
takes $2^{O(n(\log n)^{1/122-1/61})}=2^{o(n)}$ operations on it. This
gives a single algorithm that counts the satisfying assignments of
$k$-CNF formulas in time $2^{\varepsilon(n)n+o(n)}=2^{o(n)}$.
An explicit running time in $n$ needs an explicit bound on $\gamma_k$,
and it is weaker than $2^{O(n/\sqrt{\log n})}$, because the bound
$\gamma_k(\varepsilon)$ of \cref{lem:lemmaA} enters the total width.
Appendix~D of the Anthropic ETH preprint~\cite{Claude2026ETH} avoids this for
counting: in a network whose nodes hold variables, not clauses, the clauses
enter the total width only through the logarithm of the number of
occurrences of a variable, which~\eqref{eq:occurrences} bounds. We carry
weights through this construction.

A \emph{CNF formula} is a set of clauses of any width, each a disjunction
of literals on distinct variables.

\begin{definition}[weighted sums over a formula]\label{def:weighted-sum}
  Let $F$ be a CNF formula with variable set $V$, each variable with domain
  $\bits$, and let $\cC$ be a finite set of constraints with scopes in $V$
  and constraint functions with values in a commutative ring $\Ring$. We
  write
  \[
    Z_\cC(F)=\sum_{\varphi}\ \prod_{c\in\cC}f_c(\varphi|_{S_c}),
  \]
  where $\varphi$ ranges over the satisfying assignments of~$F$. If $\cC$
  consists of one constraint with scope $\{v\}$ and
  function $u_v\colon\bits\to\Ring$ for every $v\in V$, then $Z_\cC(F)$ is
  the \emph{weighted model count}
  $Z_u(F)=\sum_{\varphi}\prod_{v\in V}u_v(\varphi(v))$ of~$F$.
\end{definition}

The clauses of $F$ are hard constraints, and the constraints of $\cC$ carry
the weights. The weights may take values in any
commutative ring in which $2^\nu=0$ for some integer $\nu\ge1$, such as
$\Z/2^\nu\Z$, a ring of truncated polynomials over it,
or a finite field of characteristic~$2$.

The following notation is the setting of \cref{def:profile-network}, to
which \cref{lem:profile-sum,prop:checks} and the proof of
\cref{thm:weighted-rate} refer. Let $\Phi$ be a
$k$-CNF formula with $m\ge1$ clauses, none of them
empty, on a set $V$ of $n$ variables, in which every variable occurs in at
most $\Delta$ clauses, for an integer $\Delta\ge2$ with
$n\ge40\log(2\Delta)$; so $m\le\Delta n$. Let $u_v\colon\bits\to\Ring$ for
every $v\in V$. For an assignment $\varphi$ of $V$ let
$\mathcal V(\varphi)$ be the set of clauses of $\Phi$ that $\varphi$
violates, and let $\bar n$ be the power of two with
$n/(2\log(2\Delta))<\bar n\le n/\log(2\Delta)$. A \emph{check} is a set of
clauses of~$\Phi$. Let $\alpha_0=1$ and $\alpha_i=(-1)^i2^{i-1}$ for
$i\ge1$, so that $\one[q\text{ even}]=\sum_{i\ge0}\alpha_i\binom qi$ for
every integer $q\ge0$. For a list
$\mathcal D=(\mathcal D_1,\dots,\mathcal D_\ell)$ of checks, a function $f$
of the assignments with values in a commutative ring, and
$\varrho\in\{0,1,2,\dots\}\cup\{\infty\}$ let
\[
  S^\varrho_f(\mathcal D)=\sum_\varphi f(\varphi)\sum_{(\Pi_1,\dots,\Pi_\ell)}\ \prod_{j=1}^\ell\alpha_{|\Pi_j|},
\]
where the inner sum is over the tuples of sets
$\Pi_j\subseteq\mathcal D_j\cap\mathcal V(\varphi)$ with
$\sum_j|\Pi_j|\le \varrho$. As $\binom qi$ counts the subsets of size $i$ of a
set of size~$q$, the sum without truncation is
\[
  S_f(\mathcal D)=S^\infty_f(\mathcal D)=\sum_\varphi f(\varphi)\prod_{j=1}^\ell\one\bigl[|\mathcal D_j\cap\mathcal V(\varphi)|\text{ even}\bigr].
\]
The term of a tuple is $\pm2^yf(\varphi)$ with
$y=\sum_j\max\{|\Pi_j|-1,0\}\ge\sum_j|\Pi_j|-\ell$, so
\begin{equation}\label{eq:cutoff}
  S_f(\mathcal D)-S^\varrho_f(\mathcal D)\ \text{ is a sum of terms $\pm2^yf(\varphi)$ with $y\ge \varrho-\ell+1$.}
\end{equation}
Let $\psi_0(\varphi)=\sum_\Pi(-1)^{|\Pi|}$ over the sets
$\Pi\subseteq\mathcal V(\varphi)$ with $|\Pi|\le\bar n$, let
$\psi_1(\varphi)=\binom{|\mathcal V(\varphi)|}{\bar n+1}$, the number of
sets $\Pi\subseteq\mathcal V(\varphi)$ with $|\Pi|=\bar n+1$, and let
\[
  f_0(\varphi)=\psi_0(\varphi)\prod_{v\in V}u_v(\varphi(v)),\qquad f_1=\psi_1 .
\]
For integers $t\ge0$ and $0\le x\le y$ with $y\ge1$,
\begin{equation}\label{eq:binomial-width}
  \log\binom tx\le y\max\{1,\log(3t/y)\},
\end{equation}
since $\binom tx\le(\mathrm et/y)^y$ if $y\le t$, and
$\binom tx\le2^t\le2^y$ otherwise. Let
$\bar N=n+\lceil\log\binom m{\bar n+1}\rceil+1$ if $m>\bar n$ and
$\bar N=1$ otherwise; then $0\le S_{f_1}(\mathcal D)<2^{\bar N}$ for
every list, and $\bar N\le4n+3\log(2\Delta)+3$ by
\eqref{eq:binomial-width} with $x=y=\bar n+1$, as
$3m/(\bar n+1)<6\Delta\log(2\Delta)\le(2\Delta)^3$ and
$(\bar n+1)\log(2\Delta)\le n+\log(2\Delta)$.

Fix a list $\mathcal D=(\mathcal D_1,\dots,\mathcal D_\ell)$ of checks and
integers $g\ge2$ and $\varrho\ge0$. The instances of
\cref{def:profile-network} are built from groups, objects, settings and
profiles.

\emph{Groups.} The variables are partitioned
into groups $V_1,\dots,V_g$ of at most $\lceil n/g\rceil$ variables
each, and check $j$ has the \emph{home} $\mathrm{home}(j)\in[g]$ with
$\mathrm{home}(j)\equiv j\pmod g$.

\emph{Objects.} The objects of kind~$0$ are
the clauses of $\Phi$, and the objects of kind~$1$ are the pairs
$(E,j)$ with $j\in[\ell]$ and $E\in\mathcal D_j$. A clause
\emph{touches} the groups that contain one of its variables, and a
pair $(E,j)$ touches the groups that $E$ touches and
$\mathrm{home}(j)$. If an object touches the groups
$a_1<\dots<a_t$, then $a_1$ is its \emph{owner} and the pairs
$\{a_i,a_{i+1}\}$ with $1\le i<t$ are its \emph{tests}. Let
$\mathcal M_a$ be the set of objects that touch group~$a$, and
$t_{a,b,\kappa}$ the number of objects of kind $\kappa$ with the
test~$\{a,b\}$.

\emph{Settings.} A setting of group $a$ is a
pair $(\varphi_a,M)$ of an assignment $\varphi_a$ of $V_a$ and a set
$M\subseteq\mathcal M_a$ of \emph{marked} objects. Its values
$\mathcal W^0_a(\varphi_a,M)\in\Ring$ and
$\mathcal W^1_a(\varphi_a,M)\in\Z$ are $0$ if $\varphi_a$ satisfies a
literal of a marked clause $E$ or of the clause $E$ of a marked pair
$(E,j)$; otherwise
\[
  \mathcal W^1_a(\varphi_a,M)=\prod_{j\colon\mathrm{home}(j)=a}\alpha_{q_j},\qquad
  \mathcal W^0_a(\varphi_a,M)=(-1)^{q}\,\mathcal W^1_a(\varphi_a,M)\prod_{v\in V_a}u_v(\varphi_a(v)),
\]
where $q_j$ is the number of marked pairs $(E,j)$ and $q$ the number
of marked clauses with owner~$a$.

\emph{Profiles.} A profile $\mu$ consists
of integers $\mu_{a,\kappa}$ and $\mu_{a,b,\kappa}=\mu_{b,a,\kappa}$
in $\{0,\dots,m+\sum_j|\mathcal D_j|\}$, for distinct groups $a,b$ and
$\kappa\in\{0,1\}$. A setting of group $a$ \emph{belongs} to $\mu$ if
it marks exactly $\mu_{a,\kappa}$ objects of kind $\kappa$ with
owner~$a$ and, for every $b\ne a$, exactly $\mu_{a,b,\kappa}$ objects
of kind $\kappa$ with the test~$\{a,b\}$. The profile is
\emph{admissible} for $f_0$ if
\[
  \mu_{a,b,\kappa}\le t_{a,b,\kappa},\qquad
  \sum_{\{a,b\}}\mu_{a,b,\kappa}\le(k-1+\kappa)\sum_a\mu_{a,\kappa},\qquad
  \sum_a\mu_{a,1}\le \varrho
\]
and $\sum_a\mu_{a,0}\le\bar n$; it is admissible for $f_1$ if these
hold with $\sum_a\mu_{a,0}=\bar n+1$ in place of the last condition.

\begin{definition}[profile networks]\label{def:profile-network}
  Let $i\in\{0,1\}$, and let $\mu$ be a profile admissible for~$f_i$. The
  instance $\cI^i_\mu$ of Ring CSP, over $\Ring$ for $i=0$ and over $\Z$ for $i=1$, has a variable
  $z_{a,b}$ for every pair $\{a,b\}$ of groups, whose domain consists of
  the pairs $(M_0,M_1)$ of sets $M_\kappa$ of $\mu_{a,b,\kappa}$
  objects of kind $\kappa$ with the test~$\{a,b\}$. For every group $a$
  it has a constraint with scope $\{z_{a,b}:b\ne a\}$, whose value is
  the sum of $\mathcal W^i_a$ over the settings of $a$ that belong to
  $\mu$ and in which, for every $b\ne a$, the marked objects with the
  test $\{a,b\}$ are those of~$z_{a,b}$.
\end{definition}

This is the network of Step~3 of Appendix~D of the Anthropic ETH preprint
with two changes: the factors $u_v$ in $\mathcal W^0_a$ give the weighted
sum in place of the count, and a profile is an instance of Ring CSP whose
variable $z_{a,b}$ has width
$\sum_\kappa\log\binom{t_{a,b,\kappa}}{\mu_{a,b,\kappa}}$, where the
preprint encodes the same sets by bit strings.

\begin{lemma}[profile networks]\label{lem:profile-sum}
  In the setting of \cref{def:profile-network}, for $i\in\{0,1\}$,
  \[
    S^\varrho_{f_i}(\mathcal D)=\sum_\mu Z(\cI^i_\mu)
  \]
  over the profiles $\mu$ admissible for $f_i$, in $\Ring$ for $i=0$ and in
  $\Z$ for $i=1$. There are at most
  $(m+1+\sum_j|\mathcal D_j|)^{g^2+g}$ profiles.
\end{lemma}

\begin{proof}
  A profile consists of $2g+2\binom g2=g^2+g$ integers, which gives the
  count. Fix $i$ and a profile $\mu$ admissible for~$f_i$. An assignment of
  the variables $z_{a,b}$ and a choice, for every group~$a$, of a setting
  in the sum that defines the value of its constraint amount to one
  setting $(\varphi_a,M_a)$ for every group, all belonging to $\mu$, such
  that $M_a$ and $M_b$ contain the same objects with the test $\{a,b\}$
  for every pair $\{a,b\}$; call this a \emph{consistent} choice. So
  $Z(\cI^i_\mu)$ is the sum of $\prod_a\mathcal W^i_a(\varphi_a,M_a)$ over
  the consistent choices that belong to~$\mu$. The tests of an object form
  a path through the groups that it touches, so in a consistent choice
  every object is marked in all of these groups or in none. Hence a
  consistent choice is given by the assignment $\varphi$ of $V$ that
  extends every $\varphi_a$, the set $\Pi_0$ of marked clauses and the
  sets $\Pi_j$ of the clauses $E$ with $(E,j)$ marked, for $j\in[\ell]$;
  every tuple $(\varphi,\Pi_0,\dots,\Pi_\ell)$ with
  $\Pi_j\subseteq\mathcal D_j$ arises from one consistent choice, which
  belongs to exactly one profile, with $\sum_a\mu_{a,0}=|\Pi_0|$,
  $\sum_a\mu_{a,1}=\sum_{j\ge1}|\Pi_j|$ and
  $\mu_{a,b,\kappa}\le t_{a,b,\kappa}$. As an object of kind $\kappa$
  touches at most $k+\kappa$ groups, it has at most $k-1+\kappa$ tests, so
  this profile also satisfies
  $\sum_{\{a,b\}}\mu_{a,b,\kappa}\le(k-1+\kappa)\sum_a\mu_{a,\kappa}$.

  An object touches every group that contains a variable of its clause. So
  the product $\prod_a\mathcal W^i_a(\varphi_a,M_a)$ is $0$ unless
  $\varphi$ violates every clause of $\Pi_0$ and of the sets $\Pi_j$, that
  is, unless $\Pi_0\subseteq\mathcal V(\varphi)$ and
  $\Pi_j\subseteq\mathcal D_j\cap\mathcal V(\varphi)$ for $j\in[\ell]$.
  In that case, every pair $(E,j)$ touches $\mathrm{home}(j)$, which
  therefore sees $q_j=|\Pi_j|$, and every clause has one owner, so the
  product is $\prod_{j=1}^\ell\alpha_{|\Pi_j|}$ for $i=1$, and
  $(-1)^{|\Pi_0|}\prod_vu_v(\varphi(v))\prod_{j=1}^\ell\alpha_{|\Pi_j|}$
  for $i=0$. Summing over the tuples with $|\Pi_0|\le\bar n$ for $i=0$,
  with $|\Pi_0|=\bar n+1$ for $i=1$, and with
  $\sum_{j\ge1}|\Pi_j|\le \varrho$, which are the tuples of the admissible
  profiles, gives $S^\varrho_{f_i}(\mathcal D)$ by the definitions of $\psi_0$
  and~$\psi_1$.
\end{proof}

For an integer $g\ge2$ let
\begin{equation}\label{eq:setting-bound}
  P_0=\lceil n/g\rceil\bigl(1+\Delta(\log m+33\log(2\Delta)+4)\bigr)+\lceil10n/g\rceil\,32\Delta\log(2\Delta),
\end{equation}
a number that depends on $g$ and on the numbers $n$, $m$ and $\Delta$
of~$\Phi$. A list of checks is \emph{light} if it has at most $10n$
checks, each of fewer than $32\Delta\log(2\Delta)$ clauses, and every
clause lies in at most $\log m+33\log(2\Delta)+3$ of them.

\begin{proposition}[checks, after Appendix~D of the Anthropic ETH preprint~\cite{Claude2026ETH}]\label{prop:checks}
  In the setting of \cref{def:profile-network}, the following hold.
  \begin{enumerate}[label=(\alph*)]
    \item\label{it:checks-list} If $m>\bar n$, a light list $\mathcal D$
      with $S_{f_1}(\mathcal D)=0$ can be found deterministically, in time
      polynomial in $n+m$, from the values $S_{f_1}(\mathcal D')$ of at
      most $10n(32m)^4+2$ light lists~$\mathcal D'$.
    \item\label{it:checks-width} Let $\mathcal D$ be light, let $g\le n$
      and $\varrho\ge\max\{1,|\mathcal D|\}$, and let $\mu$ be a profile
      admissible for~$f_i$, where $i\in\{0,1\}$. Then $\cI^i_\mu$ has total
      width at most
      $6(k-1)(n+\log(2\Delta))+2k\varrho\log(96\Delta\log(2\Delta))$ and
      constraint widths at most $2P_0$, and every group has at most
      $2^{P_0}$ settings, with $P_0$ as in~\eqref{eq:setting-bound}.
  \end{enumerate}
\end{proposition}

Part~\ref{it:checks-list} is Step~2 of Appendix~D of the Anthropic ETH
preprint, with the bounds (61) and (67) there, and we do not prove it again.
The assumptions of the preprint on $k$, $\Delta$ and $n$ enter
its Steps~1 and~2 only through $n\ge2\log(2\Delta)$ and the bound
$\bar r\le10n$ of (61) on its number $\bar r$ of checks; and
$\bar r\le10n$ follows from $n\ge40\log(2\Delta)$, as the parameters
$\bar r$ and $\beta$ of its (60) satisfy
$\bar r\le2.41\beta+1$ and $\beta\le4n+3\log(2\Delta)+2$, and
$\log(2\Delta)\ge2$. Part~\ref{it:checks-width} is the analogue, for the
instances of \cref{def:profile-network}, of the bounds (68) and (69)
there, with the preprint's number of marked pairs replaced by~$\varrho$; we
prove it, following the count of the preprint.

\begin{proof}[Proof of \cref{prop:checks}\ref{it:checks-width}]
  Every variable $z_{a,b}$ lies in the scopes of the constraints of $a$
  and of~$b$, so the total width is
  \[
    2\sum_{\{a,b\}}\sum_\kappa\log\binom{t_{a,b,\kappa}}{\mu_{a,b,\kappa}}
    \le2\sum_\kappa\log\binom{T_\kappa}{\mu_\kappa},
  \]
  where $\mu_\kappa=\sum_{\{a,b\}}\mu_{a,b,\kappa}$ and
  $T_\kappa=\sum_{\{a,b\}}t_{a,b,\kappa}$ is the number of tests of the
  objects of kind~$\kappa$; here we use that a product of binomial
  coefficients is at most the binomial coefficient of the sums. An object
  of kind $\kappa$ has at most $k-1+\kappa$ tests, so $T_0\le(k-1)m$ and
  $T_1\le k|\mathcal D|\cdot32\Delta\log(2\Delta)$; and
  $\mu_0\le(k-1)(\bar n+1)$ and $\mu_1\le k\varrho$, as $\mu$ is admissible. By
  \eqref{eq:binomial-width} with $y=(k-1)(\bar n+1)$, and by
  $3m/(\bar n+1)<(2\Delta)^3$, kind~$0$ contributes at most
  $(k-1)(\bar n+1)\cdot3\log(2\Delta)\le3(k-1)(n+\log(2\Delta))$ to the
  sum on the right. With $y=k\varrho$, and
  $3T_1/(k\varrho)\le96\Delta\log(2\Delta)$ as $\varrho\ge|\mathcal D|$, kind~$1$
  contributes at most $k\varrho\log(96\Delta\log(2\Delta))$. This gives the
  bound on the total width.

  At most $\Delta\lceil n/g\rceil$ clauses have a variable in~$V_a$. Each
  of them is one object of $\mathcal M_a$ and lies in at most
  $\log m+33\log(2\Delta)+3$ pairs $(E,j)$. The other objects of
  $\mathcal M_a$ are pairs $(E,j)$ with $\mathrm{home}(j)=a$; at most
  $\lceil10n/g\rceil$ checks have home~$a$, so there are fewer than
  $\lceil10n/g\rceil\,32\Delta\log(2\Delta)$ of them. Hence
  $|V_a|+|\mathcal M_a|\le P_0$, and group $a$ has at most $2^{P_0}$
  settings. An object has at most two tests that contain~$a$, and
  $\log\binom tx\le t$, so the constraint of group $a$ has width at most
  $\sum_{b\ne a}\sum_\kappa t_{a,b,\kappa}\le2|\mathcal M_a|\le2P_0$.
\end{proof}

The
input of the next theorem consists of $F$, $\cC$ and an integer $\nu$ with
$2^\nu=0$ in~$\Ring$.

\begin{theorem}[weighted counting in the number of variables]\label{thm:weighted-rate}
  Let $k\ge2$ and $\nu\ge1$ be integers, and let $\Ring$ be a commutative ring
  with $2^\nu=0$ in $\Ring$. For a $k$-CNF formula $F$ on $n$ variables and a
  set $\cC$ of constraints with values in $\Ring$, of width at most $k$ and
  total width $L$, the sum $Z_\cC(F)$ can be computed with
  $2^{O_k((n+L+\nu)\log\log(n+L)/\sqrt{\log(n+L)})}$ operations.
\end{theorem}

\begin{proof}
  Let $N=n+L$. \emph{Unary constraints.} Constraints with empty scope are constant
  factors. For each other $c\in\cC$ and each $a\in\bits^{S_c}$ add a
  variable $y_{c,a}$, the clauses saying that $y_{c,a}$ is true exactly when
  the variables of $S_c$ take the values $a$ (at most $|S_c|$ clauses of two
  literals and one of at most $|S_c|+1$ literals), and the constraint on
  $\{y_{c,a}\}$ with value $f_c(a)$ at $1$ and $1$ at~$0$; then remove~$c$.
  Every satisfying assignment of $F$ has exactly one satisfying extension,
  and the product of the new constraints on it is $f_c$ at its restriction
  to $S_c$. As $|\cC|\le L$, this gives a $(k+1)$-CNF formula on at most
  $n+2^kL$ variables whose constraints all have one variable. So we may
  assume that every variable $v$ of $F$ carries one constraint
  $u_v\colon\bits\to\Ring$ and no other, with $n\le2^kN$ and $k$ replaced
  by $k+1$, and write $Z_u(F)=Z_\cC(F)$; we assume that $n$ is large in terms
  of $k$, since brute force is within the bound otherwise.

  \emph{Sparsification.} Let $\varepsilon$ be the largest power of two with
  $\varepsilon\le(\log n)^{-1/2}$. Then $\varepsilon^{-1}\le2\sqrt{\log n}$, and
  \cref{lem:lemmaA} with the occurrence bound~\eqref{eq:occurrences} gives,
  in time
  $2^{\varepsilon n}n^{O_k(1)}$, at most $2^{\varepsilon n}n^{O_k(1)}$ $k$-CNF
  formulas $\Phi$ on the variables of $F$ whose sets of satisfying
  assignments partition those of $F$, so that $Z_u(F)=\sum_\Phi Z_u(\Phi)$,
  and in which every variable occurs in at most
  $\Delta=O_k\bigl((\varepsilon^{-1}\log(2/\varepsilon))^{k-1}\bigr)
  =O_k\bigl((\sqrt{\log n}\,\log\log n)^{k-1}\bigr)$ clauses. So
  $\log\Delta=O(k\log\log n)$, which also holds with the weaker occurrence
  bound of the derivation of \cref{lem:lemmaA} in
  \cref{sec:sparsify-clauses}, and we may take $\Delta\ge2$; as $n$ is
  large, $n\ge40\log(2\Delta)$.

  \emph{Checks and profile networks.} For each $\Phi$ we compute
  $Z_u(\Phi)$ as follows. If $\Phi$ has no clause, then
  $Z_u(\Phi)=\prod_v(u_v(0)+u_v(1))$, and if it has an empty clause, then
  $Z_u(\Phi)=0$. Otherwise $\Phi$, $\Delta$ and the functions $u_v$ are as
  in \cref{def:profile-network,prop:checks}. Let $\mathcal D$ be the list of
  \cref{prop:checks}\ref{it:checks-list}, or the empty list if
  $m\le\bar n$; it has at most $10n$ checks, and $S_{f_1}(\mathcal D)=0$.
  The terms of $S_{f_1}(\mathcal D)$ are nonnegative, so every assignment
  $\varphi$ with $|\mathcal V(\varphi)|>\bar n$ has an odd
  $|\mathcal D_j\cap\mathcal V(\varphi)|$ for some~$j$; moreover
  $\psi_0(\varphi)=0$ if $1\le|\mathcal V(\varphi)|\le\bar n$, and
  $\psi_0(\varphi)=1$ if $\varphi$ satisfies $\Phi$. So
  $S_{f_0}(\mathcal D)=Z_u(\Phi)$, term by term. Let
  $\bar\varrho=10n+\max\{\bar N,\nu\}-1$. By \eqref{eq:cutoff}, for every list
  $\mathcal D'$ of at most $10n$ checks,
  $S_{f_0}(\mathcal D')=S^{\bar\varrho}_{f_0}(\mathcal D')$ in $\Ring$, where
  $2^\nu=0$, and $S_{f_1}(\mathcal D')$ is congruent to
  $S^{\bar\varrho}_{f_1}(\mathcal D')$ modulo $2^{\bar N}$, which determines it
  as $0\le S_{f_1}(\mathcal D')<2^{\bar N}$. By \cref{lem:profile-sum} with
  $g=\bar g=\lceil n^{1/3}\rceil$ and $\varrho=\bar\varrho$, each of these truncated
  sums is the sum of the partition functions of the instances
  $\cI^i_\mu$ of \cref{def:profile-network} over the admissible profiles
  $\mu$, computed over $\Ring$ for $i=0$ and over $\Z/2^{\bar N}\Z$ for
  $i=1$.

  \emph{The bounds.} By \cref{prop:checks}\ref{it:checks-width} with
  $\varrho=\bar\varrho=O(n+\nu)$ and $g=\bar g$, every instance $\cI^i_\mu$ has total
  width $\bar L=O(k(n+\bar\varrho)\log\Delta)=O(k^2(n+\nu)\log\log n)$ and
  constraint widths at most $2P_0$, where
  $P_0=O(n^{2/3}\Delta(\log n+\log\Delta))$ as $m\le\Delta n$, so
  $P_0\le n^{3/4}$ for large~$n$; and a constraint function is evaluated
  with $2^{P_0}\poly(n)$ operations, by summing over the settings of its
  group.
  If $\bar L\le n^{9/10}$, \cref{thm:rcsp-sqrt} takes $2^{O(n^{9/10})}$ operations;
  otherwise $\bar L/(2P_0)\ge n^{1/10}$ and it takes
  $2^{O(\bar L/\sqrt{\log n})}$ operations. By \cref{lem:profile-sum} there are
  at most $2^{O(\bar g^2\log n)}=2^{O(n^{2/3}\log n)}$ profiles, and
  \cref{prop:checks}\ref{it:checks-list} uses polynomially many lists of
  checks. Altogether the number of operations is
  \[
    2^{\varepsilon n+n^{3/4}+O(n^{2/3}\log n)+O(n^{9/10})+O(k^2(n+\nu)\log\log n/\sqrt{\log n})}n^{O_k(1)},
  \]
  which is $2^{O_k((N+\nu)\log\log N/\sqrt{\log N})}$ as $\varepsilon n\le n/\sqrt{\log n}$,
  $N/(k+1)\le n\le2^kN$ (every constraint of width at most $k$ adds at least one
  variable) and $\log\log x/\sqrt{\log x}$ decreases for large~$x$.
\end{proof}

For $\cC=\emptyset$ and $\Ring=\Z/2^{n+1}\Z$, so that $\nu=n+1$, this is
the bound in $n$ of Theorem~D(b) of the Anthropic ETH preprint for fixed~$k$. Integer
weights of absolute value below $2^W$ need $\nu$ of order $n+LW$, so the
term $LW$ enters the running time through $\nu$.

\section{Algebraic consequences}\label{sec:sum-squares}

The pieces of \cref{lem:pieces-explicit} have integer values, and the
algorithm of \cref{thm:rcsp-sqrt} uses no division. As in
\cref{sec:pieces}, $\mathsf p(E)$ is the number of partitions of an
integer~$E\ge0$. For an integer $\lambda\ge1$ let $N=2^\lambda$, let $\mathsf h\ge2$ be
the least integer with $\mathsf p(\mathsf h)\ge N$, and let $X_x$ and $Y_y$
be indeterminates over~$\Z$, for $x,y\in\bits^\lambda$. The
\emph{sum-of-squares composition number} $\sigma_{\mathbb C}(N)$ is the
least number of squares of bilinear forms in $(X,Y)$ over~$\mathbb C$ whose
sum is $(\sum_xX_x^2)(\sum_yY_y^2)$.

\begin{theorem}[sums of squares]\label{thm:sum-squares}
  For every integer $\lambda\ge1$ there are an integer $M$ and bilinear
  forms $f_1,\dots,f_M$ and $f'_1,\dots,f'_M$ in $(X,Y)$ with integer
  coefficients such that
  \[
    \Bigl(\sum_xX_x^2\Bigr)\Bigl(\sum_yY_y^2\Bigr)=\sum_{i=1}^Mf_if'_i
  \]
  in $\Z[X,Y]$, and hence in $\Ring[X,Y]$ for every commutative
  ring~$\Ring$, and
  \begin{enumerate}[label=(\roman*)]
    \item\label{it:sos-exact}
      $M\le(4\mathsf h+1)(2\mathsf h+1)\,\mathrm e^{2\pi\sqrt{\mathsf h/3}}$;
    \item\label{it:sos-poly}
      $M=O\bigl(N^{\sqrt2}(\log N+2)^{1+2\sqrt2}\bigr)$.
  \end{enumerate}
  Consequently $\sigma_{\mathbb C}(N)\le2M$.
\end{theorem}

\begin{proof}
  Let $c_{\mathsf p}=\pi\sqrt{2/3}$ be as in \cref{lem:part-lower}, and let
  the $A_\theta$ be the pieces of \cref{lem:pieces-explicit} for
  $\mathsf h$ and the lexicographic numbering of the partitions
  of~$\mathsf h$. Decomposing every $A_\theta$
  across the cut with fewer labels writes $T$ as a sum of
  integer-valued functions of rank one across the row cut or the column cut.
  By \cref{lem:pieces-explicit}, for each of the $4\mathsf h+1$ values
  of~$\theta$ this cut has at most
  $(2\mathsf h+1)\min\{\mathsf p(2\mathsf h+\theta),\mathsf p(2\mathsf h-\theta)\}$
  labels. As $\mathsf p(E)\le \mathrm e^{c_{\mathsf p}\sqrt E}$ for $E\ge0$ (\cref{lem:part-lower}) and
  $\sqrt{2\mathsf h+\theta}+\sqrt{2\mathsf h-\theta}\le2\sqrt{2\mathsf h}$,
  the minimum, which is at most the geometric mean, is at most $\mathrm e^{c_{\mathsf p}\sqrt{2\mathsf h}}=\mathrm e^{2\pi\sqrt{\mathsf h/3}}$.
  Multiplying the decomposition by $X_xY_yY_uX_v$ and summing over
  $(x,y,u,v)$ writes $(\sum_xX_x^2)(\sum_yY_y^2)$ as a sum of as many
  products $ff'$ of two bilinear forms with integer coefficients, which
  gives~\ref{it:sos-exact}. The identity has integer coefficients and no
  scalar factor, so it holds over every commutative ring. Over~$\mathbb C$,
  $ff'=((f+f')/2)^2+(\sqrt{-1}(f-f')/2)^2$, so $\sigma_{\mathbb C}(N)\le2M$.

  For~\ref{it:sos-poly}, we bound the sum of the minima over all~$\theta$
  from above. As $\mathsf p$ is nondecreasing, the minimum for~$\theta$ is
  $\mathsf p(2\mathsf h-|\theta|)$, so
  \[
    M\le(2\mathsf h+1)\sum_{|\theta|\le2\mathsf h}\mathsf p(2\mathsf h-|\theta|)
    \le2(2\mathsf h+1)\sum_{j=0}^{2\mathsf h}\mathsf p(j).
  \]
  Let $E=2\mathsf h\ge4$. There are at most $E/4+1$ integers $j$ with
  $0\le j<E/4$, and for each of them
  $\mathsf p(j)\le\mathrm e^{c_{\mathsf p}\sqrt j}\le\mathrm e^{c_{\mathsf p}\sqrt E/2}$
  by \cref{lem:part-lower}. For every integer $j$ with $E/4\le j\le E$, so
  that $j\ge1$, the upper bound of~\eqref{eq:lehmer} gives
  $\mathsf p(j)<\mathrm e^{c_{\mathsf p}\sqrt j}/j\le(4/E)\,\mathrm e^{c_{\mathsf p}\sqrt j}$,
  as $\frac\pi6\sqrt{24j-1}<c_{\mathsf p}\sqrt j$ and
  $\frac{\sqrt3}{12}(1+\frac1{\sqrt j})<1$. Moreover,
  $\sqrt E-\sqrt j=(E-j)/(\sqrt E+\sqrt j)\ge(E-j)/(2\sqrt E)$, so
  $\mathrm e^{c_{\mathsf p}\sqrt j}\le\mathrm e^{c_{\mathsf p}\sqrt E}\,\mathrm e^{-c_{\mathsf p}(E-j)/(2\sqrt E)}$,
  and
  \[
    \sum_{E/4\le j\le E}\mathrm e^{-c_{\mathsf p}(E-j)/(2\sqrt E)}
    <\frac1{1-\mathrm e^{-c_{\mathsf p}/(2\sqrt E)}}\le1+\frac{2\sqrt E}{c_{\mathsf p}},
  \]
  because $\mathrm e^{c_{\mathsf p}/(2\sqrt E)}\ge1+c_{\mathsf p}/(2\sqrt E)$. Hence
  \[
    \sum_{j=0}^{E}\mathsf p(j)
    \le\Bigl(\frac E4+1\Bigr)\mathrm e^{c_{\mathsf p}\sqrt E/2}
    +\frac4E\Bigl(1+\frac{2\sqrt E}{c_{\mathsf p}}\Bigr)\mathrm e^{c_{\mathsf p}\sqrt E}
    =O\bigl(\mathrm e^{c_{\mathsf p}\sqrt E}/\sqrt E\bigr),
  \]
  as $(E/4+1)\sqrt E\,\mathrm e^{-c_{\mathsf p}\sqrt E/2}$ is bounded over all
  $E\ge0$ and $(4/E)(1+2\sqrt E/c_{\mathsf p})\sqrt E\le2+8/c_{\mathsf p}$. With $c_{\mathsf p}\sqrt{2\mathsf h}=2\pi\sqrt{\mathsf h/3}$, this
  gives $M=O\bigl(\sqrt{\mathsf h}\,\mathrm e^{2\pi\sqrt{\mathsf h/3}}\bigr)$.
  Next, $\mathsf p(\mathsf h-1)<2^\lambda$ by the choice of~$\mathsf h$
  (for $\mathsf h=2$ because $\mathsf p(1)=1$), and \cref{lem:part-lower}
  gives $c_{\mathsf p}\sqrt{\mathsf h-1}<\lambda\ln2+\ln(\mathsf h+1)+5$. So
  $\mathsf h=O((\lambda+2)^2)$, and
  $\sqrt2\,c_{\mathsf p}\sqrt{\mathsf h}\le c_{\mathsf p}/\sqrt2+\sqrt2\,c_{\mathsf p}\sqrt{\mathsf h-1}
  <c_{\mathsf p}/\sqrt2+\sqrt2\,\lambda\ln2+\sqrt2\ln(\mathsf h+1)+5\sqrt2$ gives
  $\mathrm e^{2\pi\sqrt{\mathsf h/3}}=O\bigl(N^{\sqrt2}(\mathsf h+1)^{\sqrt2}\bigr)$.
  So $M=O\bigl(N^{\sqrt2}(\mathsf h+1)^{1/2+\sqrt2}\bigr)
  =O\bigl(N^{\sqrt2}(\lambda+2)^{1+2\sqrt2}\bigr)$, with $\lambda=\log N$.
\end{proof}

The bound of \cref{thm:sum-squares}\ref{it:sos-poly} extends to every
integer $N'\ge1$. Let $\lambda=\max\{1,\lceil\log N'\rceil\}$, so that
$N'\le N=2^\lambda\le2N'$. Setting all but $N'$ of the indeterminates $X_x$
and all but $N'$ of the indeterminates $Y_y$ to $0$ in the identity of the
theorem for this $\lambda$ writes the product of two sums of $N'$ squares
as a sum of
$O\bigl((2N')^{\sqrt2}(\log N'+3)^{1+2\sqrt2}\bigr)=O\bigl(N'^{\sqrt2}(\log N'+2)^{1+2\sqrt2}\bigr)$
products of two bilinear forms with integer coefficients.

\begin{remark}\label{rem:sum-squares}
  \Cref{thm:sum-squares} gives $\sigma_{\mathbb C}(N)\le N^{\sqrt2+o(1)}$
  with an explicit $o(1)$: if $C\ge1$ is a constant such that its
  part~\ref{it:sos-poly} reads $M\le C\,N^{\sqrt2}(\log N+2)^{1+2\sqrt2}$
  for every $\lambda\ge1$, then, as $\sigma_{\mathbb C}(N)\le2M$, for every
  $N=2^\lambda$ with $\lambda\ge1$ we have
  $\sigma_{\mathbb C}(N)\le N^{\sqrt2+\varepsilon(N)}$ with
  \[
    \varepsilon(N)=\frac{(1+2\sqrt2)\log(\log N+2)+\log(2C)}{\log N}
    =(1+2\sqrt2)\,\frac{\log\log N}{\log N}+O\Bigl(\frac1{\log N}\Bigr).
  \]
  Over~$\mathbb C$, the exponent $\sqrt2$ is due to
  Siemaszko~\cite{Zenodo24024689}, who shows
  $\sigma_{\mathbb C}(N)\le N^{\sqrt2+o(1)}$ from Theorem~B of the Anthropic
  ETH preprint. The functions of that theorem sum to the
  integer multiple $\mathsf h!\,T$ of~$T$, so his $o(1)$ is not explicit and
  his identity is lost over fields of positive characteristic at
  most~$\mathsf h$, where $\mathsf h!=0$. What \cref{thm:sum-squares} adds is
  an identity with no scalar factor, valid over every commutative ring, and
  an explicit $o(1)$. Before, the best bound over every commutative ring
  known to us was $O(N^2/\log N)$. Hrube\v{s}~\cite{Hrubes2024} recalls
  this bound, which follows from the Hurwitz--Radon theorem, and the
  anticommuting integer matrices that the theorem rests on; with them the
  bound holds for squares of bilinear forms with integer coefficients. Over a field~$F$, let $\beta_F(N)$ be the least number of
  products $ff'$ of two bilinear forms over~$F$ whose sum is
  $(\sum_xX_x^2)(\sum_yY_y^2)$. Hrube\v{s}~\cite{Hrubes2024} shows $\beta_F(N)=O(N^{1.62})$
  over every field, and \cref{thm:sum-squares} gives $\beta_F(N)\le M$, so it
  lowers his exponent to $\sqrt2$ also in positive characteristic, where
  Siemaszko's identity is lost. As Hrube\v{s} remarks,
  $\sigma_F(N)\le p\,\beta_F(N)\le pM$ over every field~$F$ of odd
  characteristic~$p$, for the analogue $\sigma_F(N)$ of
  $\sigma_{\mathbb C}(N)$ over~$F$. Further, as in the proof of \cref{thm:sum-squares},
  $\sigma_F(N)\le2M$ over every field $F$ of characteristic other
  than two that contains a square root of $-1$; in characteristic two,
  $(\sum_xX_x^2)(\sum_yY_y^2)=\bigl((\sum_xX_x)(\sum_yY_y)\bigr)^2$ is a
  single square.
\end{remark}

The \emph{shape} of an instance of Ring CSP consists of its variables,
their domains and the scopes of its constraints; reduced instances are
those of \cref{sec:model}. An \emph{arithmetic
circuit} over $\Z$ on a set of indeterminates is a sequence of
\emph{gates}, each the sum or the product of two operands, where an operand
is an indeterminate, one of the constants $0$, $1$ and $-1$, or an earlier
gate. Its \emph{size} is the number of its gates, and it \emph{computes} the
polynomial of its last gate.

\begin{corollary}[arithmetic circuits]\label{cor:arith-circuits}
  There is an algorithm that, given the shape of a reduced instance $\cI$
  with total width $L$ and largest constraint width $B$, writes in time
  $2^{O(L/\sqrt{\log(2+L/B)})}$ an arithmetic circuit over $\Z$ that
  computes $Z(\cI)$ as a polynomial in the values $f_c(y)$, taken as
  distinct indeterminates.
\end{corollary}

\begin{proof}
  Let $\mathcal A$ be the algorithm of \cref{thm:rcsp-sqrt}. It obtains
  elements of the ring in three ways (\cref{sec:model}): as values of
  constraint functions of the input, as images of integers under
  $\Z\to\Ring$, built from $0$ and $\pm1$ by additions, and as sums and
  products of two elements that it holds.

  \emph{The steps depend only on the shape.} No step of $\mathcal A$ tests
  an element of the ring, and every other choice is made from the shape, as
  we check along the proof of \cref{thm:rcsp-sqrt}. The constraint
  functions of the read-twice instance of \cref{lem:readtwice}, of merged
  instances and of the normal form (\cref{sec:operations,sec:normal}) are
  sums of products of values of given functions, over assignments that the
  domains and the scopes determine. In the proof of \cref{lem:general},
  the blocks depend on the widths of the constraints, and the map $\pi$ is
  found by comparing widths (\cref{lem:grouping}); these comparisons are
  exact (\cref{sec:model}). In the proof of
  \cref{thm:rcsp-sqrt}, brute force or the level $j$ is chosen from $L/B$.
  In the proof of \cref{lem:amplify-pieces}, the rectangles, the segments
  and the set $\Theta$ depend on the numbers of~\eqref{eq:sqrt-params} and
  on~$\lambda$; the sum is over all maps $\sigma\colon Q\to\Theta$; rows or
  columns are merged according to the integers $c^\rowo_\theta$ and
  $c^\colo_\theta$ of \cref{lem:pieces}; the values of the functions of
  the decompositions are integers computed from the length of the segment,
  $\theta$ and their arguments
  (\cref{lem:pieces}\ref{it:pieces-time}); and the map $\pi$ is again
  found by comparing widths (\cref{lem:grouping-balanced}). Brute force
  (\cref{sec:normal}) sums over all assignments. Hence, on all instances of
  one shape and over all commutative rings, $\mathcal A$ performs the same
  sequence of steps: the same evaluations, at the same assignments, and
  the same ring operations, on the results of the same earlier steps.

  \emph{The circuit.} Run $\mathcal A$, over the polynomial ring
  $\Z[f_c(y):c\in\cC,\ y\in\Dom(S_c)]$, on the instance of the shape of
  $\cI$ whose values $f_c(y)$ are these indeterminates. Each of its ring operations adds or
  multiplies two operands, each of which is $0$, $1$, $-1$, a value
  $f_c(y)$ or the result of an earlier ring operation. So the ring
  operations, in their order, form an arithmetic circuit over $\Z$ on the
  indeterminates $f_c(y)$, to which we add a last gate, the sum of the
  output of $\mathcal A$ and~$0$. By \cref{thm:rcsp-sqrt} for this ring,
  the output is $Z(\cI)$, so the circuit computes $Z(\cI)$, and its size is
  at most one more than the number of
  operations of $\mathcal A$, which is $2^{O(L/\sqrt{\log(2+L/B)})}$.

  \emph{Writing the circuit.} Run $\mathcal A$ with every element of the
  ring replaced by a name: a constant, a pair $(c,y)$ for $f_c(y)$, or the
  number of a gate. An evaluation of $f_c$ at $y$ returns the name $(c,y)$;
  a ring operation writes a new gate, with the names of its two operands,
  and returns its number; the other steps do not involve elements of the
  ring and are unchanged. A name has $O(L)$ bits, so each step takes time
  $\poly(L)$, and by \cref{rem:cost} the time is $\poly(L)$ times the
  number of operations of $\mathcal A$, which is
  $2^{O(L/\sqrt{\log(2+L/B)})}$ as $\log L=O(L/\sqrt{\log(2+L/B)})$.
\end{proof}

In particular, the circuit has $2^{O(L/\sqrt{\log(2+L/B)})}$ gates.
\Cref{cor:arith-circuits} has the following advantages compared to \cref{thm:rcsp-sqrt}. A circuit is a
standard object, so the bound does not depend on the cost model of
\cref{sec:model}. One circuit over~$\Z$ serves every commutative ring,
which is the strongest form of the statement that the algorithm does not
divide: substituting elements of a commutative ring for the indeterminates
gives, for every instance of this shape over that ring, a circuit of the
same size whose inputs are the entries of its tables. And a circuit can be
transformed: by the theorem of Baur and Strassen~\cite{BaurStrassen1983},
a circuit larger by a constant factor, again without division, computes
all partial derivatives of $Z(\cI)$, and the derivative with respect to
$f_c(y)$ is the sum of $\prod_{c'\in\cC\setminus\{c\}}f_{c'}(\varphi|_{S_{c'}})$
over the assignments $\varphi\in\Dom(X)$ with $\varphi|_{S_c}=y$.

\Cref{cor:arith-circuits} gives subexponential circuits for exponential
sums of local factors. Let
$f=\sum_{e\in\bits^\ell}\prod_{c=1}^{m}g_c(e|_{S_c})$, where every
$S_c\subseteq\{1,\dots,\ell\}$ has at most $k$ elements and every $g_c(y)$
is a polynomial computed by an arithmetic circuit over $\Z$ of size at
most~$s$. Substituting these circuits into the circuit of
\cref{cor:arith-circuits} for the instance with Boolean variables
$e_1,\dots,e_\ell$ and functions $g_c$ gives an arithmetic circuit over $\Z$
for $f$ of size $2^{O(km/\sqrt{\log(2+m)})}+O(m2^ks+\ell)$. Examples with
$k=O(1)$ and $m=O(\ell)$, with circuits of size $2^{O(n/\sqrt{\log n})}$,
are the sum of $\prod_iy_i^{x_i}$ over the satisfying assignments $x$ of a
$k$-CNF formula with $n$ variables and $O(n)$ clauses, and the multivariate
independence, matching and Potts polynomials of graphs with $n$ vertices and
bounded degree, and the permanent of the matrix of edge weights of such a
graph when it is bipartite.
Bhattacharjee, Bl\"aser, Dutta and Mukherjee~\cite{BBDM2024} ask whether
every exponential sum $\sum_{e\in\bits^\ell}g(e)$ with $g$ computed by a
small circuit has circuits of size $2^{o(\ell)}$. The bound above answers
their question positively for local sums, those with $k=O(1)$ and
$m=O(\ell)$. Their
question whether the permanent of an $n\times n$ matrix has circuits of size
$2^{o(n)}$ stays open.

\section{Algorithmic toolkit}\label{sec:toolkit}

\Cref{tab:toolkit} lists the bounds of
\cref{thm:rcsp-sqrt,thm:weighted-rate} and of the corollaries of this
section. Bounds in operations hold over every commutative ring; bounds in running
time are for the rings named and include the arithmetic
(\cref{rem:cost}).

\begin{table}[tb]
  \centering\small
  \caption{The toolkit. $L$: total width; $B$: largest constraint width;
    $m$: number of constraints; $n$: number of variables; $W$:
    largest cost or bit length of a coefficient; $\delta>0$ arbitrary.
  }\label{tab:toolkit}
  \begin{tabularx}{\textwidth}{@{}l>{\raggedright\arraybackslash}Xlll@{}}
    \toprule
    Statement & Input & Ring & Measure & Bound\\
    \midrule
    Thm~\ref{thm:rcsp-sqrt} & Ring CSP & any & operations & $2^{O(L/\sqrt{\log(2+L/B)})}$\\
    Thm~\ref{thm:weighted-rate} & $Z_\cC(F)$, $k$-CNF & $2^\nu=0$ & operations & $2^{O_k((n+L+\nu)\log\log(n+L)/\sqrt{\log(n+L)})}$\\
    Cor~\ref{cor:small-width}\ref{it:sw-bounded} & arity $\le r$, domains $\le d$ & any & operations & $2^{O(m\,r\log d/\sqrt{\log(2+m)})}$\\
    Cor~\ref{cor:small-width}\ref{it:sw-tensor} & read-twice, variables $X$ & any & operations & $2^{O(w(X)/\sqrt{\log(2+w(X)/B)})}$\\
    Cor~\ref{cor:small-width}\ref{it:sw-structured} & matrix-product form, bond $\le\chi$ & any & operations & $2^{O(L\log\chi/\sqrt{\log(2+L\log\chi/\log(d\chi^2))})}$\\
    Cor~\ref{cor:large-constraints} & Boolean, $\sum|S_j|\le An$, $|S_j|\le n^{1-\alpha}$ & any & operations & $2^{O(An/\sqrt{\alpha\log n})}$\\
    Cor~\ref{cor:genfun}\ref{it:genfun-poly} & Polynomial CSP & $\Z[t_1,\dots,t_s]$ & time & $2^{O(L/\sqrt{\log(2+L/B)})}(L+W)^{O(s)}$\\
    Cor~\ref{cor:genfun}\ref{it:genfun-costs} & costs in $\{0,\dots,W,\infty\}$ & $\Z$ & time & $2^{O(L/\sqrt{\log(2+L/B)})}\poly(W)$\\
    Cor~\ref{cor:value} & costs, value $\ge h$? & $\Z$ & time & $2^{O(d^r r\log d\cdot h/\sqrt{\log(2+h)})}$\\
    Cor~\ref{cor:weighted} & $Z_\cC(F)$, $k$-CNF & any & operations & $O_{\delta,k}(2^{\delta(n+L)})$\\
    Cor~\ref{cor:wide} & $Z_\cC(F)$, few long clauses & any & operations & $O_{\delta,k,A}(2^{\delta(n+L)})$\\
    Cor~\ref{cor:costs} & as Cor~\ref{cor:wide}, polynomial values & $\Z[t_1,\dots,t_s]$ & time & $O_{\delta,k,A}(2^{\delta(n+L)})(n+L+W)^{O(s)}$\\
    Cor~\ref{cor:linear-constraints}\ref{it:linear-rate} & counts by $s$ linear forms, $k$-CNF & $\Z$ & time & $2^{O_k(n\log\log n/\sqrt{\log n})}(nW)^{O(s)}$\\
    Cor~\ref{cor:linear-constraints}\ref{it:linear-sparse} & the same, $\le An$ literal occurrences & $\Z$ & time & $2^{O_A(n/\sqrt{\log(2+n)})}(nW)^{O(s)}$\\
    Cor~\ref{cor:parity-isolation} & least weight, parity encoding & $\Z$ & time (rand.) & $2^{O_{k,b}(n\log\log n/\sqrt{\log n})}\poly(W)$\\
    \bottomrule
  \end{tabularx}
\end{table}

\subsection{Instances of small total width}\label{sec:small-width}

With constraints of bounded arity over domains of bounded size, the total
width is linear in the number of constraints. A read-twice instance is a
tensor network~\cite{MarkovShi2008}, or a Holant
instance~\cite{CaiLuXia2009}, over a ring and with arbitrary finite
domains; its total width is twice the width of its variable set, in which
we state the bound. A factor exponential in the largest constraint width
$B$ is necessary for arbitrary constraint functions
(\cref{rem:necessary}), but not for wide constraints with structure. For an
integer $\chi\ge1$, a constraint function $f$ on variables $y_1,\dots,y_r$, in
some order, is in \emph{matrix-product form of bond dimension $\chi$}, also
called a matrix product state or tensor train, if
\[
  f(y_1,\dots,y_r)=\sum_{\ell_1,\dots,\ell_{r-1}\in[\chi]}
  H_1(y_1,\ell_1)\,H_2(\ell_1,y_2,\ell_2)\cdots
  H_{r-1}(\ell_{r-2},y_{r-1},\ell_{r-1})\,H_r(\ell_{r-1},y_r)
\]
for given functions $H_1,\dots,H_r$ with values in $\Ring$; for $r=1$ this
means $f=H_1$.

\begin{corollary}[small total width]\label{cor:small-width}
  Let $r\ge1$ and $d,\chi\ge2$ be integers. The partition function of an
  instance $\cI$ of Ring CSP can be computed with
  \begin{enumerate}[label=(\alph*)]
    \item\label{it:sw-bounded} $2^{O(m\,r\log d/\sqrt{\log(2+m)})}$
      operations if $\cI$ has $m$ constraints of arity at most $r$ over
      domains of size at most~$d$;
    \item\label{it:sw-tensor} $2^{O(w(X)/\sqrt{\log(2+w(X)/B)})}$
      operations if $\cI$ is read-twice with variable set $X$ and
      constraint widths at most~$B$;
    \item\label{it:sw-structured}
      $2^{O(L\log\chi/\sqrt{\log(2+L\log\chi/\log(d\chi^2))})}$ operations
      if $\cI$ has total width $L$ and domains of size at most $d$, and its
      constraint functions are given in matrix-product form of bond
      dimension at most~$\chi$.
  \end{enumerate}
\end{corollary}

\begin{proof}
  \ref{it:sw-bounded} Every constraint has width at most $B=r\log d$, and
  the total width is at most $mB$. Apply \cref{thm:rcsp-sqrt}, whose bound
  increases with the total width.

  \ref{it:sw-tensor} The total width is $2w(X)$ (\cref{sec:read-twice}).
  Apply \cref{thm:rcsp-sqrt}.

  \ref{it:sw-structured} Replace every constraint $c$, with $f_c$ as in the display, by new variables
  $\ell_1,\dots,\ell_{r-1}$ with domain $[\chi]$ and constraints with the scopes
  $\{y_1,\ell_1\}$, $\{\ell_{i-1},y_i,\ell_i\}$ for $1<i<r$ and
  $\{\ell_{r-1},y_r\}$ and the functions $H_1,\dots,H_r$. By distributivity,
  this does not change the partition function. The new constraints have width
  at most $\log d+2\log\chi$, and their widths sum to $w(c)+2(r-1)\log\chi$. After the reduction of \cref{sec:model}, every
  variable has width at least~$1$, so the arities sum to at most~$L$, and the new total width is at most
  $L+2L\log\chi\le3L\log\chi$. Apply
  \cref{thm:rcsp-sqrt}; its bound increases with the total width and with the largest constraint
  width.
\end{proof}

In part~\ref{it:sw-structured}, for bounded $d$ and $\chi$ the number of operations is $2^{O_{d,\chi}(L/\sqrt{\log(2+L)})}$,
whatever the arities.

\begin{remark}[bond dimension $2$]\label{rem:bond-two}
  A parity, a clause and the functions ``exactly one'' and ``at most one''
  of Boolean variables have bond dimension~$2$: $\ell_i$ records the parity
  of $y_1,\dots,y_i$, whether one of them satisfies its literal, and
  whether one of them is~$1$, where a second $1$ gives the value~$0$. So
  does the function with value $t^a$ on the satisfying assignments of a
  clause and $1$ on the others, for an element $t$ of $\Ring$ and an
  integer $a\ge0$. More generally, a function that depends only on the
  smaller of an integer $h\ge1$ and the number of ones has bond dimension
  at most $h+1$.
\end{remark}

The next corollary bounds instances of Boolean variables whose scopes are
polynomially smaller than the number of variables, without reference to
widths.

\begin{corollary}[large constraints]\label{cor:large-constraints}
  Let $A\ge1$ and $\alpha\in(0,1]$ be reals and let $n\ge2$ be an integer. Let
  $\cI$ be an instance of Ring CSP with $n$ Boolean variables whose scopes
  $S_1,\dots,S_m$ satisfy $\sum_j|S_j|\le An$ and $|S_j|\le n^{1-\alpha}$ for
  every~$j$. Then $Z(\cI)$ can be computed with
  $2^{O(An/\sqrt{\alpha\log n})}$ operations.
\end{corollary}

\begin{proof}
  After the reduction of \cref{sec:model}, the total width is
  $L\le An$ and at least the number of remaining variables, and the largest
  constraint width is $B\le n^{1-\alpha}$. If $L\le n^{1-\alpha/2}$,
  \cref{thm:rcsp-sqrt} takes $2^{O(L)}=2^{O(n^{1-\alpha/2})}$ operations, which is
  within the bound. Otherwise $L/B\ge n^{\alpha/2}$, so $\log(2+L/B)\ge(\alpha/2)\log n$,
  and \cref{thm:rcsp-sqrt} takes $2^{O(An/\sqrt{\alpha\log n})}$ operations.
\end{proof}

\subsection{Costs and weights}\label{sec:costs}

For integers $s,D\ge0$ and $\nu\ge1$ let
$\mathbb T_{\nu,D}^{s}=(\Z/2^\nu\Z)[t_1,\dots,t_s]/(t_1^{D+1},\dots,t_s^{D+1})$, the
ring of polynomials with coefficients in $\Z/2^\nu\Z$ truncated at degree $D$
in each indeterminate; for $s=0$ it is $\Z/2^\nu\Z$.

\begin{lemma}[exact recovery]\label{lem:recovery}
  Let $P\in\Z[t_1,\dots,t_s]$ be the value of an expression of additions
  and multiplications of elements of $\Z[t_1,\dots,t_s]$. Evaluated in
  $\mathbb T_{\nu,D}^{s}$, with every element reduced into this ring, the
  expression gives the image of $P$: its coefficients modulo~$2^\nu$ at
  the monomials of degree at most $D$ in each indeterminate. The image
  determines these coefficients if they all lie in
  $(-2^{\nu-1},2^{\nu-1})$ or all in $\{0,\dots,2^\nu-1\}$. A ring
  operation in $\mathbb T_{\nu,D}^{s}$ takes time
  $\poly(\nu)\,(D+1)^{O(s)}$.
\end{lemma}

\begin{proof}
  An element is a table of $(D+1)^s$ residues of $\nu$ bits, and a product
  needs $(D+1)^{2s}$ products of residues. Reduction is a ring homomorphism
  from $\Z[t_1,\dots,t_s]$ onto $\mathbb T_{\nu,D}^{s}$, so the value over
  $\mathbb T_{\nu,D}^{s}$ is the image of $P$, which keeps the coefficients of
  the monomials of degree at most $D$ in each indeterminate modulo $2^\nu$. A
  residue has at most one representative in each of the two ranges.
\end{proof}

The partition function of an instance over $\Z[t_1,\dots,t_s]$ is such
an expression, and \cref{rem:cost} turns the operations over
$\mathbb T_{\nu,D}^{s}$ into running times. A polynomial in
$\Z[t_1,\dots,t_s]$ is \emph{$W$-bounded}, for an integer $W\ge1$, if it has
degree at most $W$ in each indeterminate and coefficients of absolute
value at most~$2^W$. A
\emph{Polynomial CSP}~\cite{ScottSorkin2009} is a Ring
CSP over a ring of polynomials; the next corollary bounds its running time, including the time of the arithmetic on
the coefficients. Integer costs are a special case. If every constraint
$c$ of an instance carries a cost function
$\mathrm{cost}_c\colon\Dom(S_c)\to\{0,1,2,\dots\}\cup\{\infty\}$, an
assignment is \emph{feasible} if all its costs are finite, and its cost is
their sum; the least and the largest cost of a feasible assignment, and
the number of feasible assignments of each cost, are read off a generating
function.

\begin{corollary}[Polynomial CSPs and costs]\label{cor:genfun}
  Let $s,W\ge1$ be integers, and let $\cI$ be an instance of Ring CSP with
  total width $L$ and constraint widths at most $B$.
  \begin{enumerate}[label=(\alph*)]
    \item\label{it:genfun-poly} If $\cI$ is over $\Z[t_1,\dots,t_s]$ and
      every value of a constraint function is $W$-bounded, then $Z(\cI)$
      can be computed in time $2^{O(L/\sqrt{\log(2+L/B)})}(L+W)^{O(s)}$.
    \item\label{it:genfun-costs} If every constraint of $\cI$ carries a cost
      function with values in $\{0,\dots,W\}\cup\{\infty\}$, then the least
      and the largest cost of a feasible assignment, and for every integer
      $a$ the number of feasible assignments of cost~$a$, can be computed in
      time $2^{O(L/\sqrt{\log(2+L/B)})}\poly(W)$.
  \end{enumerate}
\end{corollary}

\begin{proof}
  \ref{it:genfun-poly} Let $m\le L$ be the number of constraints. A value of a constraint function
  has at most $(W+1)^s$ monomials, so the absolute values of the coefficients
  of $Z(\cI)$ sum to at most
  $2^{w(X)}\bigl((W+1)^s2^W\bigr)^m<2^{N-1}$, where
  $N=\lfloor L\rfloor+m(W+s\lceil\log(W+1)\rceil)+2$, and $Z(\cI)$ has degree at
  most $mW$ in each indeterminate. By \cref{lem:recovery}, the partition
  function read over $\Ring=\mathbb T_{N,mW}^{s}$ determines $Z(\cI)$, and a ring
  operation in $\Ring$, and the reduction of a value of a constraint function
  to $\Ring$, take time $\poly(N(mW+1)^s)=(L+W)^{O(s)}$. Apply
  \cref{thm:rcsp-sqrt} and convert by \cref{rem:cost}.

  \ref{it:genfun-costs} Let $t$ be an indeterminate, and give constraint $c$ the value
  $t^{\mathrm{cost}_c(y)}$ at $y$ if $\mathrm{cost}_c(y)<\infty$ and $0$
  otherwise. The partition function is $\sum_aN_at^a$, where $N_a$ is the
  number of feasible assignments of cost $a$. Part~\ref{it:genfun-poly} with $s=1$
  computes it in the stated time; the least and the largest $a$ with
  $N_a\ne0$ are the least and the largest cost.
\end{proof}

\begin{remark}[negative costs]\label{rem:negative-costs}
  Negative exponents of absolute value at most $W$ are removed by
  multiplying every constraint function by $(t_1\cdots t_s)^W$, which
  multiplies the partition function of an instance with $m$ constraints by
  $(t_1\cdots t_s)^{mW}$.
\end{remark}

With this shift, \cref{cor:genfun} covers the polynomially bounded
instances of Scott and Sorkin~\cite{ScottSorkin2009} that
have integer coefficients, with constraints of any bounded width in place
of two variables; if instead the coefficients lie in an arbitrary ring,
\cref{thm:rcsp-sqrt} applies over the truncated polynomial ring directly and
counts operations. It does not cover their pruned instances, in which one
indeterminate has real exponents and only the leading terms in it are kept:
pruning requires an algorithm that does not subtract, and those of
\cref{thm:rcsp,thm:rcsp-sqrt} subtract.

Optimisation problems are solved through generating
functions~\cite{ScottSorkin2009}, as in \cref{cor:genfun}\ref{it:genfun-costs}. When the
parameter is the value $h$ of the solution, a random assignment bounds the
number of relevant constraints in terms of~$h$, which gives the next
corollary.

\begin{corollary}[parameterised by the value]\label{cor:value}
  Let $r\ge1$ and $d\ge2$ be integers. Given an integer
  $h\ge1$ and an instance with constraints of arity at most $r$ over domains
  of size at most $d$ in which every constraint $c$ carries a cost function
  $\mathrm{cost}_c\colon\Dom(S_c)\to\{0,1,2,\dots\}$, one can decide whether
  some assignment has cost at least $h$ in time
  $2^{O(d^r\,r\log d\cdot h/\sqrt{\log(2+h)})}$.
\end{corollary}

\begin{proof}
  Remove the constraints whose cost function is identically zero and replace
  every $\mathrm{cost}_c$ by $\min\{\mathrm{cost}_c,h\}$; this does not change
  the answer. Let $m$ be the number of constraints. Under a uniformly random
  assignment, every constraint has expected cost at least $d^{-r}$, so some
  assignment has cost at least $m/d^r$. If $m\ge d^rh$, the answer is yes.
  Otherwise the total width is at most $m\,r\log d<d^r\,r\log d\cdot h$ and
  the constraint widths are at most $r\log d$; compute the largest cost by
  \cref{cor:genfun}\ref{it:genfun-costs} with $W=h$; the bound increases with the total
  width, and the factor $\poly(h)$ is absorbed by the exponential factor.
\end{proof}

For \textsc{Max-Cut} and for \textsc{Max-$k$-SAT} with fixed~$k$, with the
number of cut edges or of satisfied clauses as the cost,
Sukruth~\cite{Sukruth2026Parameterized} derives the same bound from the
counting bounds of the preprints, by an encoding into a CNF formula with
$O(h)$ variables and clauses. \Cref{cor:value} is more general: it holds
for every constraint satisfaction problem of bounded arity and domain size
with nonnegative integer costs, which includes these two problems.

Weights enter a Ring CSP in two ways. A \emph{multiplicative} weight is a
value of a constraint function. An \emph{additive} cost is an exponent of
an indeterminate, as in \cref{cor:genfun}\ref{it:genfun-costs}, and the
partition function is computed over $\mathbb T_{\nu,D}^{1}$ with $D$ an
upper bound on the cost and $\nu$ an upper bound on the bit length of the
coefficients. A ring operation of $\mathbb T_{\nu,D}^{1}$
takes time $\poly(\nu,D)$ (\cref{lem:recovery}), so in every bound of this paper whose parameter
is not the value of the solution (unlike \cref{cor:value}) costs of value
at most $W$ multiply the running time by a factor polynomial in $W$ and in
the size of the instance, and do not enter the exponent
(\cref{rem:cost}). Hence, for a parameter $p$ in which a bound is
subexponential, such as the number of variables or of constraints, integer
costs of value $2^{o(p)}$ keep the running time $2^{o(p)}$, and where
\cref{thm:rcsp-sqrt} applies, costs of value $2^{O(p/\sqrt{\log p})}$
keep the running time $2^{O(p/\sqrt{\log p})}$. For example, in the
setting of \cref{cor:large-constraints}, constraints with values $0$ and
powers of $t$ over $\mathbb T_{n+1,D}^{1}$ give the number of satisfying
assignments of each cost up to~$D$ in time
$2^{O(An/\sqrt{\alpha\log n})}\poly(n,D)$.

An element of $\mathbb T_{\nu,D}^{1}$ has $\nu(D+1)$ bits. To keep the
space polynomial in $\nu$ and $\log D$, we compute one coefficient at a time, from
values of the partition function in a ring with short elements. For a
prime $q$ and integers $\nu,\beta\ge1$, let
$\mathbb G_{q,\nu,\beta}=(\Z/q^\nu\Z)[z]/(\mathsf f)$ for a monic
polynomial $\mathsf f\in\Z[z]$ of degree $\beta$ that is irreducible
modulo~$q$, found by exhaustive search in time $q^{O(\beta)}$. This is a
Galois ring; for $\beta=1$ it is $\Z/q^\nu\Z$. Its elements are the
polynomials in $z$ of degree less than $\beta$ with coefficients in
$\Z/q^\nu\Z$, of $\beta\nu\lceil\log q\rceil$ bits. Its nonzero
\emph{Teichm\"uller representatives} are the elements $x^{q^{\nu-1}}$, for
the $q^\beta-1$ nonzero polynomials $x$ in $z$ of degree less than $\beta$
with coefficients in $\{0,\dots,q-1\}$.

\begin{lemma}[one coefficient at a time]\label{lem:space-w}
  Let $q$ be a prime, let $\nu,\beta\ge1$ be integers, let
  $\mathsf r=q^\beta-1$, and let $\Gamma$ be the set of nonzero
  Teichm\"uller representatives of $\mathbb G=\mathbb G_{q,\nu,\beta}$. For
  every polynomial $P\in\Z[t]$ of degree less than $\mathsf r$ and every
  $e\in\{0,\dots,\mathsf r-1\}$, the coefficient $c$ of $t^e$ in $P$
  satisfies
  \[
    \mathsf r\,c=\sum_{y\in\Gamma}y^{\mathsf r-e}P(y)\quad\text{in }\mathbb G,
  \]
  and $\mathsf r$ is a unit of $\mathbb G$. So the sum determines $c$
  modulo~$q^\nu$.
\end{lemma}

\begin{proof}
  Let $\mathbb F=\mathbb G/q\mathbb G$, a field with $q^\beta$ elements,
  as $\mathsf f$ is irreducible modulo~$q$; the polynomials $x$ above
  represent its nonzero elements. An element $u$ of $\mathbb G$ with
  nonzero image in $\mathbb F$ is a unit: $uv=1+qv'$ for some
  $v,v'\in\mathbb G$, and $1+qv'$ is a unit because $q^\nu=0$. In
  particular, $\mathsf r$ is a unit, and the map $\Z/q^\nu\Z\to\mathbb G$
  is injective because $\mathsf f$ is monic. For $u,u'\in\mathbb G$ and an
  integer $\ell\ge1$, if $u-u'\in q^\ell\mathbb G$ then
  $u^q-u'^q\in q^{\ell+1}\mathbb G$, by the binomial theorem. So
  $\tilde x=x^{q^{\nu-1}}$ depends only on the image of $x$
  in~$\mathbb F$, and $x\mapsto\tilde x$ is a homomorphism from the
  multiplicative group $\mathbb F^\ast$ to the units of~$\mathbb G$, with
  image~$\Gamma$. The image of $\tilde x$ in $\mathbb F$ is
  $x^{q^{\nu-1}}$, and $x\mapsto x^q$ is injective on~$\mathbb F$, so this
  homomorphism is injective. Let $g$ generate $\mathbb F^\ast$, which is
  cyclic of order~$\mathsf r$, and let $\gamma=\tilde g$; then
  $\gamma^{\mathsf r}=1$ and
  $\Gamma=\{\gamma^i:0\le i<\mathsf r\}$. Let $a$ be an integer. If
  $\mathsf r$ divides $a$, then $\sum_{i<\mathsf r}\gamma^{ia}=\mathsf r$.
  Otherwise $\gamma^a-1$ is a unit, as its image $g^{aq^{\nu-1}}-1$ in
  $\mathbb F$ is nonzero because $\mathsf r$ is coprime to~$q$, and
  $(\gamma^a-1)\sum_{i<\mathsf r}\gamma^{ia}=\gamma^{\mathsf ra}-1=0$, so
  the sum is~$0$. Hence, for $P=\sum_jc_jt^j$,
  \[
    \sum_{y\in\Gamma}y^{\mathsf r-e}P(y)
    =\sum_jc_j\sum_{i<\mathsf r}\gamma^{i(j-e)}=\mathsf r\,c_e ,
  \]
  as $|j-e|<\mathsf r$ for every $j\le\deg P$.
\end{proof}

For an instance $\cI$ over $\Z[t]$ and an element $y$ of a commutative
ring, the value of $Z(\cI)$ at $y$ is the partition function of the
instance over that ring obtained by substituting $y$ for~$t$. So, if $Z(\cI)$ has degree at most
$D$, \cref{lem:space-w} with $q=2$ and the least $\beta$ with
$2^\beta\ge D+2$ gives each coefficient of $Z(\cI)$ modulo $2^\nu$ from at
most $2D+2$ partition functions over $\mathbb G_{2,\nu,\beta}$, a ring in
which $2^\nu=0$ and whose elements have $\beta\nu=O(\nu\log(D+2))$ bits.
For an instance over $\Z[t_1,\dots,t_s]$ whose partition function has
degree at most $D$ in each indeterminate, first substitute
$t^{(D+1)^{i-1}}$ for $t_i$, for every $i\in[s]$: the coefficient of
$t_1^{e_1}\cdots t_s^{e_s}$ becomes that of $t^e$ with
$e=\sum_ie_i(D+1)^{i-1}$, and the degree is less than $(D+1)^s$; then
proceed as above with $(D+1)^s-1$ in place of~$D$. We call this
\emph{computing the coefficients one at a time, modulo $2^\nu$ and with
the degree bound~$D$}; it needs at most $2(D+1)^{2s}$ partition functions
for all coefficients.

\subsection{Sums over the satisfying assignments of formulas}\label{sec:sums-formulas}

By sparsification (\cref{lem:lemmaA}), the number of clauses of bounded
width does not enter the bounds on the sums $Z_\cC(F)$ of
\cref{def:weighted-sum}.

\begin{corollary}[weighted counting]\label{cor:weighted}
  Let $k\ge2$ be an integer and let $\delta>0$. For a $k$-CNF formula $F$
  on $n$ variables and a set $\cC$ of constraints of width at most $k$ and
  total width~$L$, the sum $Z_\cC(F)$ can be computed with
  $O_{\delta,k}(2^{\delta(n+L)})$ operations.
\end{corollary}

\begin{proof}
  Apply \cref{lem:lemmaA} as in the proof of \cref{cor:main}, with the same
  $\varepsilon$, $\gamma$ and $\bar t$; then $Z_\cC(F)=\sum_iZ_\cC(F_i)$. For each
  $i$ let $\cI_i$ be the instance over $\Ring$ with variable set $V$, all
  domains $\bits$, one constraint for each clause of $F_i$ as in $\cI_{F_i}$,
  and the constraints of~$\cC$. Then $Z(\cI_i)=Z_\cC(F_i)$, the constraint
  widths are at most $k$ and the total width is at most
  $k\gamma n+L\le k\gamma(n+L)$. \Cref{thm:rcsp} with $\delta/(4k\gamma)$ in
  place of $\varepsilon$ computes $Z(\cI_i)$ with
  $O_{\delta,k}(2^{\delta(n+L)/4})$ operations, and the total number of operations is
  $\bar t\cdot O_{\delta,k}(2^{\delta(n+L)/4})=O_{\delta,k}(2^{\delta(n+L)})$.
\end{proof}

For the weighted model count, $L=n$, so it takes
$O_{\delta,k}(2^{\delta n})$ operations.

\Cref{cor:weighted} extends to clauses of any width if few clauses are
long.

\begin{corollary}[long clauses]\label{cor:wide}
  Let $k\ge2$ and $A\ge1$ be integers and let $\delta>0$. For a set $\cC$
  of constraints of width at most $k$ and total width~$L$ and a CNF formula
  $F$ on $n$ variables in which at most $A(n+L)$ clauses have more than $k$
  literals, the sum $Z_\cC(F)$ can be computed with
  $O_{\delta,k,A}(2^{\delta(n+L)})$ operations.
\end{corollary}

\begin{proof}
  Let $N=n+L$, and let $k'\ge k$ be an integer with
  $\log(\mathrm e(Ak'+1))\le\delta k'/2$. While some clause $c$ of the formula has more
  than $k'$ literals, let $c'$ consist of $k'$ literals of $c$ and branch:
  either replace $c$ by $c'$, or set the literals of $c'$ to false, that is,
  add the unit clauses of their complements, remove the other clauses that
  contain one of these complements, and remove the literals of $c'$ from the
  remaining clauses; if a clause becomes empty, discard this branch. Every
  satisfying assignment of the formula satisfies exactly one of the new
  formulas, and no other assignment satisfies any of them. So $Z_\cC(F)$ is the
  sum of $Z_\cC(F')$ over the formulas $F'$ at the leaves of the branching
  tree, which are $k'$-CNF formulas on the variables of~$F$.

  A branch of the first kind lowers the number of clauses with more than $k'$
  literals, which is at most $AN$ at the start and never increases. A branch
  of the second kind sets $k'$ further variables, since a clause with more than
  $k'$ literals contains no literal of a variable that is already set. So a
  path from the root takes at most $AN$ branches of the first kind and at most
  $\lfloor N/k'\rfloor$ of the second, and the tree has at most
  \[
    \binom{AN+\lfloor N/k'\rfloor}{\lfloor N/k'\rfloor}
    \le\bigl(\mathrm e(Ak'+1)\bigr)^{N/k'}\le2^{\delta N/2}
  \]
  leaves. Compute each $Z_\cC(F')$ by \cref{cor:weighted} with $k'$ in place of
  $k$ and $\delta/2$ in place of~$\delta$. The branching takes time
  $2^{\delta N/2}(AN)^{O(k)}$, since every formula of the tree has at most
  $(2n+1)^k+AN$ clauses.
\end{proof}

The branching is the width reduction of Calabro, Impagliazzo and
Paturi~\cite{CalabroImpagliazzoPaturi2006}, who reformulate an
algorithm of Schuler~\cite{Schuler2005}.

The next corollary combines costs with sparsification: it is
\cref{cor:wide} over a truncated polynomial ring, as \cref{cor:genfun} is
\cref{thm:rcsp-sqrt} over such a ring.

\begin{corollary}[costs with sparsification]\label{cor:costs}
  Let $k\ge2$ and $A,s,W\ge1$ be integers and let $\delta>0$.
  Let $F$ be a CNF formula on $n$ variables, and let $\cC$ be a set of
  constraints with nonempty scopes among these variables, of width at most
  $k$ and total width $L$, whose constraint functions have $W$-bounded
  values in $\Z[t_1,\dots,t_s]$. If at most $A(n+L)$ clauses of $F$ have
  more than $k$ literals, then $Z_\cC(F)$ can be computed in time
  $O_{\delta,k,A}(2^{\delta(n+L)})\,(n+L+W)^{O(s)}$.
\end{corollary}

\begin{proof}
  Let $m=|\cC|$; then $m\le L$, since the variables are Boolean and the
  scopes are nonempty. We argue as in the proof of \cref{cor:genfun}, with
  the at most $2^n$ satisfying assignments of $F$ in place of the
  $2^{w(X)}$ assignments: the absolute values of the coefficients of
  $Z_\cC(F)$ sum to at most $2^n\bigl((W+1)^s2^W\bigr)^m<2^{N-1}$, where now
  $N=n+m(W+s\lceil\log(W+1)\rceil)+2$, and $Z_\cC(F)$ has degree at most
  $mW$ in each indeterminate. So by \cref{lem:recovery}, $Z_\cC(F)$ computed
  over $\Ring=\mathbb T_{N,mW}^{s}$ determines $Z_\cC(F)$, and a ring operation
  in $\Ring$, and the reduction of a value of a constraint function to
  $\Ring$, take time $\poly(N(mW+1)^s)=(n+L+W)^{O(s)}$. Apply \cref{cor:wide}
  over $\Ring$ and convert by \cref{rem:cost}.
\end{proof}

Multiplicative weights alone need no indeterminate: for integer
values of absolute value less than $2^W$, \cref{cor:weighted,cor:wide}
over $\Z/2^\nu\Z$ with $\nu=n+LW+2$, with \cref{lem:recovery,rem:cost},
give the running time $O_{\delta,k,A}(2^{\delta(n+L)})\poly(n,L,W)$, so
$W$ may be as large as $2^{o(n+L)}$.

\Cref{thm:weighted-rate} bounds the same sums in the number of variables.
For additive costs given as powers of indeterminates, as in
\cref{sec:costs}, the coefficients count assignments, so it applies over
$\Ring=\mathbb T_{n+1,D}^{s}$, for an upper bound $D$ on the costs, with
$\nu=n+1$ (\cref{lem:recovery}).

Linear constraints on the variables of a formula need no further
variables, unlike their encodings by binary
counters~\cite{KunduEtAl2026}.

For integers $s,W\ge1$, a CNF formula $F$ on variables $x_1,\dots,x_n$ and
coefficients $a_{j,i}\in\{0,\dots,W\}$, where $j\in[s]$ and $i\in[n]$, let
$N_v$ be the number of satisfying assignments of $F$ with
$\sum_ia_{j,i}x_i=v_j$ for every $j\in[s]$, for every
$v\in\{0,\dots,nW\}^s$.

\begin{corollary}[linear constraints]\label{cor:linear-constraints}
  Let $k\ge2$ and $A\ge1$ be integers. All numbers $N_v$ can be computed
  \begin{enumerate}[label=(\alph*)]
    \item\label{it:linear-rate} in time
      $2^{O_k(n\log\log n/\sqrt{\log n})}\allowbreak(nW)^{O(s)}$ if $F$ is
      a $k$-CNF formula, and
    \item\label{it:linear-sparse} in time
      $2^{O_A(n/\sqrt{\log(2+n)})}\allowbreak(nW)^{O(s)}$ if $F$ has at
      most $An$ literal occurrences.
  \end{enumerate}
\end{corollary}

\begin{proof}
  Let $\cC$ consist of the constraints with scope $\{x_i\}$ and value
  $t_1^{a_{1,i}x_i}\cdots t_s^{a_{s,i}x_i}$ for $i\in[n]$, so $L=n$ and
  $N_v$ is the coefficient of $t_1^{v_1}\cdots t_s^{v_s}$ in $Z_\cC(F)$.
  Let $\Ring=\mathbb T_{n+1,nW}^{s}$. A ring operation in $\Ring$ takes time
  $(nW)^{O(s)}$, and $Z_\cC(F)$ computed over $\Ring$ gives every $N_v$
  exactly, since $N_v\le2^n$ (\cref{lem:recovery}). Part~\ref{it:linear-rate} is \cref{thm:weighted-rate} over
  $\Ring$, with $\nu=n+1$. For part~\ref{it:linear-sparse}, each clause is a
  constraint in matrix-product form of bond dimension~$2$
  (\cref{rem:bond-two}), so the clauses and $\cC$ form an instance of total
  width at most $(A+1)n$, and \cref{cor:small-width}\ref{it:sw-structured} applies over~$\Ring$.
\end{proof}

If at most $An$ clauses of $F$ have more than $k$ literals, \cref{cor:costs}
with the same $\cC$ computes all numbers $N_v$ in time
$O_{\delta,k,A}(2^{\delta n})(nW)^{O(s)}$, for every $\delta>0$.
For integers $b_j$ and $q\ge1$, the number of satisfying assignments of
$F$ with $\sum_ia_{j,i}x_i\le b_j$, or with
$\sum_ia_{j,i}x_i\equiv b_j\pmod q$, for every $j\in[s]$ is a sum of
numbers $N_v$; for negative coefficients, shift by $\sum_i|a_{j,i}|$
(\cref{rem:negative-costs}).

Cut\&Count~\cite{CyganEtAl2022CutCount} writes a problem as a formula in
which a candidate solution has an odd number of extensions to a satisfying
assignment exactly when it is a solution. The next corollary turns such a
formula into a randomised algorithm for the least weight of a solution, by
putting isolating weights~\cite{MulmuleyVaziraniVazirani1987} into the
exponent of an indeterminate. \Cref{tab:further} applies it to connected
problems. A CNF formula $F$ whose variables include $x_v$ for every element
$v$ of a set $V$ \emph{represents} a family $\mathcal F\subseteq2^V$
\emph{by parity} if, for every $X\subseteq V$, the number of satisfying
assignments of $F$ with $x_v=\one[v\in X]$ for all $v\in V$ is odd if and
only if $X\in\mathcal F$. For a family $\mathcal F\subseteq2^V$ and weights
$\wt\colon V\to\{0,1,2,\dots\}$ let $\wt(X)=\sum_{v\in X}\wt(v)$ and
$\wt^\ast=\min_{X\in\mathcal F}\wt(X)$, with $\wt^\ast=\infty$ if
$\mathcal F=\emptyset$. A randomised algorithm computes an element of $\Z\cup\{\infty\}$
\emph{with one-sided error} if it returns an element of
$\Z\cup\{\infty\}$ that is never less than the one sought and equals it
with probability at least~$1/2$.

\begin{corollary}[parity with isolation]\label{cor:parity-isolation}
  Let $k\ge2$, $b\ge1$ and $W\ge0$ be integers, let $V$ be a set of $n$
  elements with weights $\wt\colon V\to\{0,\dots,W\}$, and let $F$ be a
  $k$-CNF formula on at most $bn$ variables that represents a family
  $\mathcal F\subseteq2^V$ by parity. Given $F$ and $\wt$, $\wt^\ast$ can
  be computed with one-sided error in time
  $2^{O_{k,b}(n\log\log n/\sqrt{\log n})}\poly(W)$.
\end{corollary}

\begin{proof}
  Choose $\wt'(v)\in\{1,\dots,2n\}$ uniformly and independently for every
  $v\in V$, let $D=(2n^2+1)(nW+1)$, and let $\cC$ consist of the
  constraints with scope $\{x_v\}$ and value $t^{e_vx_v}$ for $v\in V$,
  where $e_v=(2n^2+1)\wt(v)+\wt'(v)$. Compute $Z_\cC(F)$ over
  $\mathbb T_{1,D}^{1}$ (\cref{lem:recovery}). Since
  $\wt'(X)=\sum_{v\in X}\wt'(v)\le2n^2$, the coefficient of
  $t^{(2n^2+1)a+z}$ with $0\le z\le2n^2$ is the parity of the number of sets
  $X\in\mathcal{F}$ with $\wt(X)=a$ and $\wt'(X)=z$. Return the least $a$ for which
  such a coefficient is nonzero, or $\infty$. A nonzero coefficient needs a
  member of $\mathcal{F}$ of weight $a$, so the result is never less than
  $\wt^\ast$. If $\mathcal{F}\ne\emptyset$, by the isolation
  lemma~\cite{MulmuleyVaziraniVazirani1987} the members of $\mathcal{F}$ of
  weight $\wt^\ast$ have a unique member of least $\wt'$, of value $z$ say,
  with probability at least $1-n/(2n)=1/2$; then the coefficient for
  $a=\wt^\ast$ and this $z$ is~$1$. The time is that of \cref{thm:weighted-rate},
  with $L=n$ and $\nu=1$, times the time $\poly(D)=\poly(n,W)$ of a ring
  operation (\cref{rem:cost}).
\end{proof}

If $F$ has at most $bn$ clauses, the clauses and $\cC$ form an instance of
total width at most $(kb+1)n$ and largest constraint width~$k$, and
\cref{thm:rcsp-sqrt} in place of \cref{thm:weighted-rate} gives the time
$2^{O_{k,b}(n/\sqrt{\log n})}\poly(W)$. Fixing the variables $x_v$ one at a time so that the coefficient stays
odd recovers a solution of the weight found~\cite{KunduEtAl2026},
and the least result of $j$ independent runs equals $\wt^\ast$ with
probability at least $1-2^{-j}$.

\section{Sparsification}\label{sec:sparsification}

A \emph{sparsification} replaces an instance by a list of sparser
instances, written out one at a time, such that the answer for the
instance is obtained from the answers for the list: for counting, the
solutions of the instance are partitioned among the instances of the
list, and for optimisation, some instance of the list keeps an optimal
solution. Our bounds are in the total width, so sparsification is what
makes them bounds in the number of variables, elements or vertices.
\Cref{lem:lemmaA} does this for $k$-CNF formulas and is used by
\cref{cor:main,cor:weighted,thm:weighted-rate}; the container lemma
(\cref{prop:containers}) is used by
\cref{thm:setcover,thm:packing,thm:tsp,thm:subset-cycles}. In this
section, \cref{sec:query-contract} describes sparsifications that branch
on whether a set lies in the solution, \cref{sec:sparsify-clauses}
derives \cref{lem:lemmaA} in this way, with a weaker bound on the
occurrences, from the container lemma of Campos and Samotij, and
\cref{sec:sparsify-canonical} proves \cref{prop:containers}, whose
containers cover every member of a family, and bounds the number of pieces
of the one canonical optimal solution that \cref{thm:setcover,lem:cycle-containers}
keep.

\subsection{Query rules}\label{sec:query-contract}

A \emph{hypergraph} $H$ on a finite set $V$ is a set of nonempty subsets
of $V$, its \emph{edges}, and $\mathcal I(H)$ is the family of its
\emph{independent sets}, the sets $I\subseteq V$ that contain no edge.
For $Q\subseteq V$, the \emph{link} of $Q$ is
$\partial_QH=\{E\setminus Q: Q\subseteq E\in H,\ E\neq Q\}$, and $\min H$
is the set of edges of $H$ that contain no other edge; then
$\mathcal I(\min H)=\mathcal I(H)$. A \emph{query rule} assigns to every
pair $(S',H')$ of a set $S'\subseteq V$ and a hypergraph $H'$ on $V$
either \emph{stop} or a pair $(Q,F)$ of a nonempty set $Q\subseteq V$ and
a set $F\subseteq\partial_QH'$. The \emph{run} of a query rule on a
hypergraph $H$ and a set $X\subseteq V$ starts with $H_0=H$ and
$S_0=\emptyset$. At step $i$, if the rule stops on $(S_i,H_i)$, the run
returns $(S_i,H_i)$; otherwise, for its pair $(Q_i,F_i)$, the run asks
whether $Q_i\subseteq X$, and sets $S_{i+1}=S_i\cup Q_i$ and
$H_{i+1}=\min(H_i\cup F_i)$ if so, and $S_{i+1}=S_i$ and
$H_{i+1}=\min(H_i\cup\{Q_i\})$ if not. We consider rules whose runs stop.
The returned set $S$ is the \emph{fingerprint} of~$X$. A set $S$ is
\emph{closed} if the run on $S$ returns $S$ as its fingerprint.

\begin{lemma}[partition by fingerprints]\label{lem:partition}
  Fix a query rule and a hypergraph $H$ on $V$. For every closed set $S$,
  let $(S,H_S)$ be the result of the run on $S$. Then $\mathcal I(H)$ is
  the disjoint union, over the closed sets $S$, of the families
  $\{I\subseteq V: S\subseteq I,\ I\in\mathcal I(H_S)\}$, and every
  $I\in\mathcal I(H)$ lies in the family of its fingerprint.
\end{lemma}

\begin{proof}
  Let $I\in\mathcal I(H)$, and consider the run on $I$. By induction on
  $i$, $S_i\subseteq I$ and $I\in\mathcal I(H_i)$: if $Q_i\subseteq I$, an
  edge $E\setminus Q_i$ of $F_i$ inside $I$ would put the edge $E$ of $H_i$
  inside~$I$, and if $Q_i\not\subseteq I$, then $I$ avoids the new edge
  $Q_i$. Let $S$ be the fingerprint of $I$. The answers of the run on $I$
  are those of the run on $S$: a set $Q_i$ answered yes lies in
  $S$, and one answered no is not contained in $I\supseteq S$. So the two
  runs pass through the same pairs $(S_i,H_i)$, $S$ is closed, and $I$
  lies in the family of~$S$.
  Conversely, let $S$ be closed and let $I\supseteq S$ be independent in
  $H_S$. The run on $I$ gives the answers of the run on $S$, as a set
  answered yes lies in $S\subseteq I$ and a set answered no contains an edge
  of $H_S$, so the fingerprint of $I$ is $S$. Every edge of $H$ contains an
  edge of $H_S$, as each step only adds edges and removes edges that contain
  other edges, so $I\in\mathcal I(H)$. Hence the families are disjoint and
  their union is $\mathcal I(H)$.
\end{proof}

So the classes are listed by running the rule on every candidate
fingerprint and keeping the closed ones. In the class of a closed set $S$,
an independent set is $S\cup I'$ with $I'$ independent in the hypergraph
$\{E\setminus S:E\in H_S\}$ on $V\setminus S$; the class is empty if this
hypergraph has the empty set as an edge.

\subsection{Clauses}\label{sec:sparsify-clauses}

The container lemma of Campos and Samotij~\cite{CamposSamotij2026} is a
query rule with few closed sets whose final hypergraphs have few edges.
For a real $p\in(0,1)$, the \emph{$p$-weight} of a hypergraph $G$ is
$\sum_{E\in G}p^{|E|}$. For an integer $r\ge2$, an $r$-uniform hypergraph
$H$ on $V$ and a rational $p\in(0,1/(8r^2)]$, they give a query rule
(with ties broken by a fixed order of the subsets of $V$), computed in
time $|V|^{O(r)}$, whose runs on every set $X\subseteq V$ have the
following properties: the fingerprint has at most $8r^2p|V|$ elements;
the run has at most $\sum_{j<r}\binom{|V|}j$ steps, since each step adds
to the up-set of the current hypergraph a set of fewer than $r$ elements
that it did not contain; and the final hypergraph consists of singletons
$\{v\}$ for the vertices $v$ outside a set $C\subseteq V$ and a
hypergraph of edges of sizes $2,\dots,r$ of $p$-weight at most $p|C|$.
These statements are in their proof for every $X$, not only for
independent sets $X$. Below, $h(\theta)=-\theta\log\theta-(1-\theta)\log(1-\theta)$
is the binary entropy, and a set of $N'$ elements has at most
$2^{h(\theta)N'}$ subsets of at most $\theta N'$ elements for
$\theta\le1/2$. For an integer $k\ge2$ and a real $\varepsilon\in(0,1]$, let
$\gamma=4\bigl(64k^2\varepsilon^{-1}\log(4\mathrm e/\varepsilon)\bigr)^{k-1}$
and $\Delta=\lceil2k\gamma/\varepsilon\rceil$.

\begin{proposition}[hypergraph sparsification]\label{prop:hypergraph-sparsify}
  Given a hypergraph $H$ on
  a set $V$ of $N$ elements with edges of size at most $k$, one can list,
  in time $2^{\varepsilon(N+k)}N^{O(k)}$, at most $2^{\varepsilon(N+k)}$
  pairs $(S'_j,H'_j)$ of a set $S'_j\subseteq V$ and a hypergraph $H'_j$ on
  $V\setminus S'_j$ with edges of size at most $k$, at most $\gamma(N+k)$
  edges and every element in at most $\Delta$ edges, such that
  $\mathcal I(H)$ is the disjoint union of the families
  $\{S'_j\cup I': I'\in\mathcal I(H'_j)\}$.
\end{proposition}

\begin{proof}
  Let $D=\{\mathsf v_1,\dots,\mathsf v_{k-1}\}$ be a set of new elements, $V^+=V\cup D$
  and $N^+=N+k-1$, and let $H^+$ consist of the sets
  $E\cup\{\mathsf v_1,\dots,\mathsf v_{k-|E|}\}$ for $E\in H$. Then $H^+$ is $k$-uniform,
  and $I\mapsto I\cup D$ is a bijection from $\mathcal I(H)$ onto the
  independent sets of $H^+$ that contain~$D$.

  Let $\theta=\varepsilon/(4\log(4\mathrm e/\varepsilon))$, so that
  $\theta\le1/2$, and let $p$ be the largest power of two with
  $p\le\theta/(8k^2)$, so that $p^{1-k}\le(16k^2/\theta)^{k-1}$.
  As $\log(\mathrm e/\theta)\le2\log(4\mathrm e/\varepsilon)$, we have
  $h(\theta)\le\theta\log(\mathrm e/\theta)\le\varepsilon/2$. Run the
  query rule of Campos and Samotij for $H^+$ and $p$ on every set of at
  most $\theta N^+$ elements of $V^+$; there are at most
  $2^{h(\theta)N^+}\le2^{\varepsilon N^+/2}$ of them, and every closed set is
  among them. For each closed set $S$ with final hypergraph
  $H_S$, let $G_S=\{E\setminus(S\cup D):E\in H_S\}$, a hypergraph on
  $V\setminus S$, and drop $S$ if $\emptyset\in G_S$. By \cref{lem:partition}
  and the bijection, $\mathcal I(H)$ is the disjoint union of the families
  $\{(S\setminus D)\cup I':I'\in\mathcal I(G_S)\}$. The edges of $H_S$ of
  size $j\ge2$ number at most $p^{1-j}N^+$, as their $p$-weight is at most
  $pN^+$, and there are at most $N^+$ singletons; so $G_S$ has at most
  $N^++\sum_{j=2}^kp^{1-j}N^+\le3p^{1-k}N^+$ edges, all of size at most~$k$.

  As $\gamma\ge4p^{1-k}$, at most
  $3kp^{1-k}N^+/\Delta\le\varepsilon(N+k)/2$ elements lie in more than
  $\Delta$ edges of $G_S$. Apply to $G_S$ the query rule that, while some
  element $v\notin S'$ lies in more than $\Delta$ edges of the current
  hypergraph $G'$, queries the first such $v$ in a fixed order of $V$ with
  $Q=\{v\}$ and $F=\partial_{\{v\}}G'$, and stops otherwise. Replacing
  edges by their links does not raise the number of edges in which
  another element lies, and after its query $v$ lies in $S'$ or in the
  single edge $\{v\}$; so each element is queried at most once, every
  queried element has degree above $\Delta$ in $G_S$, and the
  fingerprints are subsets of the at most $\varepsilon(N+k)/2$ elements of
  degree above $\Delta$ in $G_S$. \Cref{lem:partition}, with these subsets
  as candidates, splits each family again into at most
  $2^{\varepsilon(N+k)/2}$ families of the required form. They have at most
  $3p^{1-k}N^++\varepsilon(N+k)/2\le\gamma(N+k)$ edges, as this rule adds
  one singleton for each element answered no and never raises the number
  of edges otherwise. Each run of either rule takes time $N^{O(k)}$.
\end{proof}

For a $k$-CNF formula on $n\ge k$ variables, take as $V$ the $2n$
literals, as edges the sets of literals of the clauses and the pairs
$\{x,\neg x\}$, and identify an assignment with the set of literals that
it makes false. The satisfying assignments are the independent sets that
contain one literal of each pair. Apply \cref{prop:hypergraph-sparsify}
with $\varepsilon/2$ in place of $\varepsilon$, and to each pair
$(S'_j,H'_j)$ associate the formula with a unit clause $\neg\ell$ for
every literal $\ell\in S'_j$ and the clause $\bigvee E$ for every edge
$E$ of $H'_j$ that contains no two complementary literals; the other
edges are dropped, as no assignment makes two complementary literals
false. For $n<k$, take the input formula itself, which has fewer than
$3^k$ clauses. This gives at most $2^{\varepsilon n}2^k$ formulas whose sets of
satisfying assignments partition that of the input, each with at most
$n+3\gamma n$ clauses, for the $\gamma$ of $\varepsilon/2$, and each
variable in at most $2\Delta+1$ clauses. This is \cref{lem:lemmaA} with
$\gamma_k(\varepsilon)=\bigl\lceil\bigl(O(k^2\varepsilon^{-1}\log(2/\varepsilon))\bigr)^{k-1}\bigr\rceil$
and with at most $O_k(\varepsilon^{-k}\log(2/\varepsilon)^{k-1})$
occurrences of each variable, a factor $O_k(1/\varepsilon)$ more
than~\eqref{eq:occurrences}. The proof of \cref{thm:weighted-rate} uses
only that the logarithm of this bound is $O(k\log\log n)$ (for fixed $k$;
it gives $\Delta\le n^{o(1)}$, which is all the bound on $P_0$ uses), so it
holds with either. The same reading gives the sparsification of
\textsc{$k$-Hitting Set}~\cite{ImpagliazzoPaturiZane2001}, whose solutions
are the complements of the independent sets, and of instances with
$0/1$-valued constraints of arity at most $r$ over domains of size at most
$d$: the elements are the pairs of a variable and a value, the edges are
the forbidden tuples of values and the pairs of values of one variable,
and the condition that every variable has a value is kept aside. Since the
families are disjoint, any further constraints with values in a ring are
summed over each part, as in \cref{cor:weighted}.

The width reduction in the proof of \cref{cor:wide} branches in the same
way on the same hypergraph of literals: it queries the set of $k'$
literals of a longer clause, with the whole link as $F$, followed by
removing the elements of $S$ from the edges. The construction of
containers by Koana, Kumabe and Nederlof~\cite{KoanaKumabeNederlof2026}
branches in the same way on the hypergraph of the minimal sets outside a
downward-closed family, querying single elements; they note that the sparsification lemma and the container lemma of
Campos and Samotij use the same branching. Their container lemma cannot
be obtained from \cref{prop:hypergraph-sparsify}: there the logarithm of
the number of parts is a fraction of $|V|$, whereas in
\cref{thm:setcover} the ground set is the set of input sets, whose number
does not enter the bound.

\subsection{Canonical solutions}\label{sec:sparsify-canonical}

The sparsification of \cref{thm:setcover,lem:cycle-containers} keeps one
optimal solution, determined by an injective weight, rather than all
solutions. The small pieces of such a solution are themselves optimal
among the pieces that can replace them, and \cref{lem:first-pieces} bounds
their number.

\begin{lemma}[first compatible pieces]\label{lem:first-pieces}
  Let $\mathcal P$ and $\mathcal K$ be finite sets, $\prec$ a linear order
  on $\mathcal P$, and $M$ a matrix over a field with rows indexed by
  $\mathcal P$ and columns by $\mathcal K$, with entries $0$ and $1$. For
  every $K\in\mathcal K$ whose column has a nonzero entry, let
  $\pi(K)$ be the $\prec$-first $P$ with $M_{P,K}=1$. Then
  $|\{\pi(K):K\in\mathcal K\}|\le\operatorname{rank}M$.
\end{lemma}

\begin{proof}
  List the distinct values as $P_1\prec\dots\prec P_t$ and choose $K_j$
  with $\pi(K_j)=P_j$. Then $M_{P_j,K_j}=1$ and $M_{P_i,K_j}=0$ for $i<j$, so the
  rows $P_1,\dots,P_t$ restricted to the columns $K_1,\dots,K_t$ form a
  triangular matrix with ones on the diagonal, and $t\le\operatorname{rank}M$.
\end{proof}

In \cref{thm:setcover,prop:linkages}, $\mathcal P$ is a set of pieces
with a common signature, ordered by the injective weight, $\mathcal K$ is
a set of possible remainders, and $M_{P,K}=1$ if $P$ and $K$ together form
a solution. In \cref{thm:setcover} the signature of a piece is its union,
every piece is compatible with every remainder, $M$ has rank one, and
there is one first piece for each union. In \cref{prop:linkages} the
signature is the triple of first, inner and last vertices, and $M$ is a
submatrix of a matchings connectivity
matrix~\cite{CyganKratschNederlof2018} of rank at most $2^j$ for
linkages of $j$ arcs, as in the proof of Koana, Kumabe and
Nederlof~\cite{KoanaKumabeNederlof2026}; \cref{prop:packing-sparsify}
uses preferred packings for the same purpose. The containers then come
from \cref{lem:heavy-containers}, in which only the $\ell$-element
subsets of the solution need to be first pieces.

\begin{lemma}[heavy-element containers]\label{lem:heavy-containers}
  Let $U$ be a finite set, $\ell\ge1$ an integer, $\mathsf d\ge1$ a real
  and $\mathcal A$ a family of $\ell$-element subsets of $U$ with
  $|\mathcal A|\le\mathsf d^\ell$. For $Y\subseteq U$ let
  $\mathcal A_Y=\{A\in\mathcal A:Y\subseteq A\}$ and
  $\mathsf H_Y=\{u\in U:|\mathcal A_{Y\cup\{u\}}|\ge|\mathcal A_Y|/\mathsf d\}$.
  \begin{enumerate}[label=(\alph*)]
    \item\label{it:heavy-cover} If $S\subseteq U$ has at least $\ell$
      elements and all its $\ell$-element subsets lie in $\mathcal A$,
      then $S\subseteq\mathsf H_Y$ for some $Y\subseteq S$ with $|Y|<\ell$.
    \item\label{it:heavy-size} If $\mathcal A_Y\ne\emptyset$, then
      $|\mathsf H_Y\cap T|\le\mathsf d\max_{A\in\mathcal A_Y}|A\cap T|$ for every
      $T\subseteq U$; in particular $|\mathsf H_Y|\le\ell\mathsf d$.
  \end{enumerate}
\end{lemma}

\begin{proof}
  \ref{it:heavy-cover} Start with $Y=\emptyset$, and while some $u\in S$
  is not in $\mathsf H_Y$, add it to $Y$. As $\mathcal A_{Y\cup\{y\}}=\mathcal A_Y$
  for $y\in Y$, we have $Y\subseteq\mathsf H_Y$, so $u\notin Y$, and
  $|\mathcal A_{Y\cup\{u\}}|<|\mathcal A_Y|/\mathsf d$. After $j$ additions
  $|\mathcal A_Y|<\mathsf d^{\ell-j}$. While $|Y|\le\ell$, the set
  $Y\subseteq S$ lies in an $\ell$-element subset of $S$, which is in
  $\mathcal A_Y$; so $|Y|$ never reaches $\ell$, and the process stops at
  some $Y$ with $|Y|<\ell$ and $S\subseteq\mathsf H_Y$.
  \ref{it:heavy-size} Counting pairs,
  $\sum_{u\in T}|\mathcal A_{Y\cup\{u\}}|=\sum_{A\in\mathcal A_Y}|A\cap T|$,
  and every element of $\mathsf H_Y\cap T$ contributes at least
  $|\mathcal A_Y|/\mathsf d>0$ to the left side. With $T=U$, every
  $|A\cap U|=\ell$.
\end{proof}

The heavy elements are the rule of the sparsification of Ajaykrishnan,
Lokshtanov, Saurabh and Xue~\cite{AjaykrishnanEtAl2026Hamiltonicity},
who prove part~\ref{it:heavy-cover} for Hamiltonian cycles and
part~\ref{it:heavy-size} for the arcs that leave one vertex. For a
downward-closed family it gives the container lemma of Koana, Kumabe and
Nederlof, with their size bound $2\ell\mathsf d$ sharpened to
$\ell\mathsf d$. A family $\mathcal S$ of subsets of a finite set $U$ is
\emph{downward-closed} if it contains every subset of each of its members,
and $\mathcal S_{\le\ell}$ and $\mathcal S_{<\ell}$ denote its members of
size at most $\ell$ and less than~$\ell$. A \emph{membership oracle} for a
family decides whether a given set belongs to it.

\begin{proposition}[container lemma, after~\cite{KoanaKumabeNederlof2026,AjaykrishnanEtAl2026Hamiltonicity}]\label{prop:containers}
  Let $\mathcal S\subseteq2^U$ be downward-closed, and let $\ell\ge1$ be an
  integer and $\mathsf d\ge1$ a rational with
  $|\mathcal S_{\le\ell}|<\mathsf d^\ell$. Then there are $q<\mathsf d^\ell$
  sets $C_1,\dots,C_q\subseteq U$ such that every member of $\mathcal S$
  is contained in some~$C_i$, and
  $|C_i\cap T|\le\mathsf d\max_{S\in\mathcal S_{\le\ell}}|S\cap T|$ for
  every $T\subseteq U$; in particular $|C_i|\le\ell\mathsf d$. They can be
  listed with $\mathsf d^{2\ell}|U|^{O(1)}$ steps, where a call of a
  membership oracle for $\mathcal S_{\le\ell}$ counts as one step, and in
  space $|U|^{O(1)}$ apart from the calls.
\end{proposition}

\begin{proof}
  Let $\mathcal A$ be the set of members of $\mathcal S$ with exactly $\ell$
  elements, and for $Y\in\mathcal S_{<\ell}$ let $C_Y=\mathsf H_Y$ as in
  \cref{lem:heavy-containers} if $\mathcal A_Y\ne\emptyset$, and $C_Y=Y$
  otherwise. These are fewer than $\mathsf d^\ell$ sets. A member $S$ with
  $|S|\ge\ell$ has all its $\ell$-element subsets in $\mathcal A$, so
  \cref{lem:heavy-containers}\ref{it:heavy-cover} gives $Y\subseteq S$
  with $|Y|<\ell$ and $S\subseteq\mathsf H_Y$, where $Y\in\mathcal S_{<\ell}$ and
  $\mathcal A_Y\ne\emptyset$. A member $S$ with $|S|<\ell$ lies in $C_S$,
  as $Y\subseteq\mathsf H_Y$. The bound on $|C_Y\cap T|$ is
  \cref{lem:heavy-containers}\ref{it:heavy-size}, or holds as
  $Y\in\mathcal S_{\le\ell}$ and $\mathsf d\ge1$. For the listing, order
  $U$; the members of $\mathcal S_{\le\ell}$ form a tree in which the
  parent of a nonempty member is the member without its largest element,
  and a depth-first traversal lists them with $|U|$ calls each and space
  $|U|^{O(1)}$. Traverse it once to enumerate the sets $Y$ and, for each
  $Y$, once more to compute $|\mathcal A_Y|$ and all
  $|\mathcal A_{Y\cup\{u\}}|$ with $|U|+1$ counters of at most $|U|$ bits.
  This takes $|\mathcal S_{\le\ell}|^2|U|^{O(1)}<\mathsf d^{2\ell}|U|^{O(1)}$ steps.
\end{proof}

\section{Applications}\label{sec:applications}

\subsection{Problems with large weights}\label{sec:weighted-problems}

\paragraph{Costs as exponents.}
\Cref{tab:weighted} lists weighted problems to which the bounds of
\cref{sec:costs,sec:sums-formulas} apply.
Costs and weights are integers in $\{0,\dots,W\}$, or in
$\{-W,\dots,W\}$ after the shift of \cref{rem:negative-costs}. In each row the
partition function gives the number of solutions of each cost, and of each
cost and size with a second indeterminate, so the optimum and the number of
optimal solutions follow. The rows marked (G) follow from
\cref{cor:genfun} and \cref{cor:small-width}\ref{it:sw-structured}, in time $2^{O(p/\sqrt{\log(2+p)})}$. In
the rows marked (K) the formula is a $k$-CNF formula for a fixed $k$, and
\cref{thm:weighted-rate} over $\mathbb T_{\nu,D}^{s}$ (\cref{lem:recovery}), for an upper bound $D$ on the costs and with $\nu$ one
more than the number of variables of the formula, gives the time
$2^{O(p\log\log p/\sqrt{\log p})}$. In the rows marked (S) the formula has
long clauses, and \cref{cor:costs} gives the time $O_\delta(2^{\delta p})$
for every $\delta>0$. In all rows the time is multiplied by a polynomial in
$W$ and in the size of the instance; $p$ is the parameter in the second
column, and the hidden constants depend on the fixed numbers $d$, $k$, $q$
and~$A$ of the row.

\begin{table}[ht]
  \centering\small
  \begin{tabularx}{\textwidth}{>{\raggedright\arraybackslash}Xll}
    \toprule
    problem, with integer weights in $\{0,\dots,W\}$ & parameter $p$ & via\\
    \midrule
    \textsc{Max-Cut} with edge weights & edges $m$ & (G)\\
    \textsc{Max-$k$-SAT} with clause weights & clauses $m$ & (G)\\
    \textsc{Max-SAT} with clause weights and clauses of any width & literal occurrences & (G)\\
    \textsc{Max 2-CSP} with domains of size at most $d$, binary and unary scores & binary constraints $m$ & (G)\\
    \textsc{Minimum} and \textsc{Maximum Bisection} with edge weights & edges $m$ & (G)\\
    \midrule
    \textsc{Independent Set}, \textsc{Clique}, \textsc{Vertex Cover} with vertex weights & vertices $n$ & (K)\\
    \textsc{$d$-Hitting Set} and \textsc{Min-Ones $k$-SAT} with element weights & elements $n$ & (K)\\
    \textsc{Partial Max-$k$-SAT}: any hard $k$-clauses, soft constraints of width at most $k$ and total width at most $An$ & variables $n$ & (K)\\
    \textsc{Minimum-Cost $q$-Colouring} with vertex--colour costs & vertices $n$ & (K)\\
    \midrule
    \textsc{Dominating Set}, also independent and total, with vertex weights & vertices $n$ & (S)\\
    \textsc{Hitting Set} with at most $An$ sets of more than $k$ elements & elements $n$ & (S)\\
    \textsc{Set Cover} with set weights, at most $Am$ elements & sets $m$ & (S)\\
    \midrule
    \textsc{$k$-Set Cover} with set weights, $k\le\sqrt{\log n}/3$ & elements $n$ & \cref{thm:setcover}\\
    \textsc{Maximum-Weight $d$-Set Packing}, \textsc{Max $k$-Coverage} with element weights & solution size $k$ & \cref{thm:packing}\\
    \textsc{TSP} with arc weights, any density & vertices $n$ & \cref{thm:tsp}\\
    \textsc{Prize-Collecting TSP}, \textsc{Orienteering}, any density & vertices $n$ & \cref{thm:subset-cycles}\\
    \bottomrule
  \end{tabularx}
  \caption{Weighted problems for which the number of solutions of each
    cost (in the last four rows, the optimum) is computed, for arbitrary
    integer costs and weights in
    $\{0,\dots,W\}$; (G), (K) and (S) as in the text, and the last four rows
  with the bounds of the statements named.}\label{tab:weighted}
\end{table}

The encodings are the following, with one Boolean variable for each vertex,
element, set or clause as appropriate, and with $\wt$ the weight function.
For \textsc{Max-Cut}, an edge $uv$ has the constraint
$t^{\wt(uv)\one[x_u\ne x_v]}$; for \textsc{Max-$k$-SAT}, a clause $c$ has
the constraint with value $t^{\wt(c)}$ on its satisfying assignments and $1$
on the others. This function has bond dimension~$2$ for clauses of any
width (\cref{rem:bond-two}), so the \textsc{Max-SAT} row is
\cref{cor:small-width}\ref{it:sw-structured} over the ring of the proof of \cref{cor:genfun},
with $p$ the number of literal occurrences. In \textsc{Max 2-CSP}, the instance has $n$ variables with
domains of size at most~$d$, $m$ binary constraints and any unary scores.
The score of a variable that lies in a binary constraint is added to the
score of one such constraint, which does not change the widths; every other
variable $x$ contributes the factor $\sum_{a}t^{u_x(a)}$, where $u_x$ is its
score. These factors do not depend on the other variables, so the
partition function is their product, computed with $O(n)$ ring operations,
times the partition function of the instance formed by the binary
constraints. That instance has total width at most $2m\log d$, while the
total score may be as large as $mW+nW$, which only enters the polynomial
factor. For
bisections, a second indeterminate $t_2$ with the constraint $t_2^{x_v}$
for every vertex $v$ records the size of one side; these constraints are
joined to edge constraints in the same way, and isolated vertices give a
factor $(1+t_2)$ each.

In the rows marked (K) and (S), the clauses $\neg x_u\vee\neg x_v$ for the edges, or
the non-edges, give independent sets and cliques, and vertex covers are the
complements of independent sets. A set of the hitting set instance gives
the clause of its elements, a dominating set the clause
$\bigvee_{u\in N[v]}x_u$ for every vertex~$v$ (for a total dominating set,
$\bigvee_{u\in N(v)}x_u$ with the open neighbourhood $N(v)$), and a set cover the clause of
the sets that contain each element. These clauses may be long, which \cref{cor:costs} allows; the
Anthropic ETH preprint~\cite{Claude2026ETH} shortens them in the same way for dominating sets of a given size. The weight $\wt(v)$ of an element,
vertex or set $v$ is the constraint $t^{\wt(v)x_v}$ on $\{x_v\}$, so $L$ is the number of variables:
$L=n$, except in the set cover row, whose variables are the $m$ sets. In the partial
\textsc{Max-$k$-SAT} row the soft constraints are the constraints of~$\cC$.
For \textsc{Minimum-Cost $q$-Colouring}, a variable $x_{v,i}$ says that $v$
has colour $i\in[q]$, the clauses say that every vertex has exactly one
colour and that adjacent vertices have different colours, and
$t^{\mathrm{cost}(v,i)x_{v,i}}$ adds the cost of the colour; the formula has
$qn$ variables and width~$q$.

For sparse instances the rows (K) and (S) have faster running times. If
the clauses of such a row have at most $ap$ literal occurrences in total,
for a constant $a$, then its bound improves to
$2^{O_a(p/\sqrt{\log(2+p)})}\poly(W)$, times a polynomial in the size of
the instance: as in the \textsc{Max-SAT} row, \cref{cor:small-width}\ref{it:sw-structured} applies over the
ring of the proof of \cref{cor:genfun}. This covers independent
sets, vertex covers, dominating sets and colourings of graphs with $O(n)$
edges, \textsc{$d$-Hitting Set} and \textsc{Hitting Set} with $O(n)$ sets
of total size $O(n)$, and \textsc{Set Cover} with sets of total size
$O(m)$.

\paragraph{Containers and packings.}
Two further results combine our bounds with the container lemma of Koana,
Kumabe and Nederlof~\cite{KoanaKumabeNederlof2026}
(\cref{prop:containers}), the second also with a variant, in polynomial
space, of the packing sparsification of Kundu, Panolan, Saurabh and
Zehavi~\cite{KunduPanolanSaurabhZehavi2026Packing}. In \textsc{$k$-Set Cover}
we are given $m$ subsets $F_1,\dots,F_m$ of $[n]$ of size at most $k$; a
\emph{cover} is a set $S\subseteq[m]$ with $\bigcup_{i\in S}F_i=[n]$, and
for weights $\wt_1,\dots,\wt_m$ its weight is $\wt(S)=\sum_{i\in S}\wt_i$.
Koana, Kumabe and Nederlof~\cite{KoanaKumabeNederlof2026}
compute the least size of a cover in time $2^{O(\varkappa\log(1/\varkappa)n)}$
times a polynomial in $n+m$, where $\varkappa=k/\sqrt{\log n}\le1/3$. Chen, Mao and Zhang~\cite{ChenMaoZhang2026} decide whether $n$ elements
can be covered by a given number of sets in time $2^{o(n)}$ times a
polynomial in the input size whenever $k=o(\log n)$, without weights.

\begin{theorem}[weighted $k$-Set Cover]\label{thm:setcover}
  Let $n\ge2$, $k\ge1$ and $W\ge0$ be integers with
  $\varkappa=k/\sqrt{\log n}\le1/3$. The least weight of a cover of a
  \textsc{$k$-Set Cover} instance with $n$ elements, $m$ sets and weights in
  $\{0,\dots,W\}$ can be computed in time
  $2^{O(\varkappa\log(1/\varkappa)n)}\poly(n,m,W)$ and space
  $\poly(n,m,\log W)$.
\end{theorem}

\begin{proof}
  We follow the proof of Theorem~1.1 of Koana, Kumabe and
  Nederlof~\cite{KoanaKumabeNederlof2026}, with the weight of a cover in
  place of its size. Let $\wt'_i=m2^m\wt_i+2^m-2^{m-i}$ for $i\in[m]$ and
  $\wt'(S)=\sum_{i\in S}\wt'_i$. Then
  $\wt'(S)=m2^m\wt(S)+\bigl(|S|2^m-\sum_{i\in S}2^{m-i}\bigr)$, and the
  bracket, which lies in $\{0,\dots,m2^m-1\}$, orders the subsets of $[m]$
  by size and then lexicographically, as in their proof. So $\wt'$ orders
  the subsets of $[m]$ first by weight, it takes distinct values on
  distinct subsets, and $\wt'_i>0$. For every union $X$ of sets of the
  instance, let $S^\ast(X)$ be the subset of $[m]$ of least $\wt'$ among
  those with union~$X$, and let $\mathcal S$ be the family of these sets.
  Then $S^\ast([n])$, if defined, is a cover of least weight.

  \emph{$\mathcal S$ is downward-closed}, as in their Claim~4.2: let
  $S=S^\ast(X)$, $T\subseteq S$, $Y=\bigcup_{i\in T}F_i$, $T'=S^\ast(Y)$ and
  $S'=T'\cup(S\setminus T)$. Then $S'$ has union $X$, so
  $\wt'(S)\le\wt'(S')\le\wt'(T')+\wt'(S\setminus T)\le\wt'(T)+\wt'(S\setminus T)=\wt'(S)$,
  as the $\wt'_i$ are positive. Hence $\wt'(T')=\wt'(T)$ and $T=T'\in\mathcal S$.

  \emph{$\mathcal S$ has few small members}, as in their Claim~4.3: a member
  of $\mathcal S$ is determined by its union, and $\ell$ sets cover at most
  $k\ell$ elements. So, with $\binom ni\le(\mathrm en/i)^i$, for every integer
  $\ell\ge1$ with $k\ell\le n/2$ and $\mathsf d=(6n/(k\ell))^k$,
  \[
    |\mathcal S_{\le\ell}|\le\sum_{i=0}^{k\ell}\binom ni\le(k\ell+1)\Bigl(\frac{\mathrm en}{k\ell}\Bigr)^{k\ell}<\Bigl(\frac{6n}{k\ell}\Bigr)^{k\ell}=\mathsf d^\ell .
  \]

  \emph{The oracle.} Let $X=\bigcup_{i\in S}F_i$; then $S\in\mathcal S$ if
  and only if no $S'\subseteq[m]$ with union $X$ has $\wt'(S')<\wt'(S)$.
  For $Y\subseteq X$, $J\subseteq[m]$ and integers $b,a\ge0$, the number
  of sets $J'\subseteq J$ with $|J'|=b$, $\wt(J')=a$ and
  $Y\subseteq\bigcup_{j\in J'}F_j$ is, by inclusion and exclusion, the
  coefficient of $y^bt^a$ in the sum over $Y'\subseteq Y$ of
  $(-1)^{|Y'|}\prod_{j\in J,\,F_j\cap Y'=\emptyset}(1+yt^{\wt_j})$. This
  polynomial has degree at most $m$ in $y$ and at most $mW$ in $t$, and its
  coefficients are such numbers, so they are at most~$2^m$. Computing
  them one at a time, modulo $2^{m+1}$ and with the degree bound $mW+m$
  (as described after \cref{lem:space-w}, with this polynomial in place
  of a partition function), each from $\poly(m,W)$ values of the polynomial in a ring whose elements
  have $O(m\log(mW+m+2))$ bits, and each value as a sum of $2^{|Y|}$ products, one
  term at a time, takes time $2^{|Y|}\poly(m,W)$ and space
  $\poly(n,m,\log W)$. As
  in their Claim~4.4, an $S'$ with union $X$ and $\wt'(S')<\wt'(S)$ exists
  if and only if one exists with $\wt(S')<\wt(S)$, or with
  $\wt(S')=\wt(S)$ and $|S'|<|S|$, or with $\wt(S')=\wt(S)$, $|S'|=|S|$ and
  $S'\cap[i]=(S\cap[i-1])\cup\{i\}$ for some $i\notin S$. For the first two
  cases take $Y=X$ and $J=\{j:F_j\subseteq X\}$ and try all $b$ and $a$.
  For the third, for every $i\notin S$ with $F_i\subseteq X$, take
  $J=\{j>i:F_j\subseteq X\}$, $Y=X\setminus\bigl(F_i\cup\bigcup_{j\in S\cap[i-1]}F_j\bigr)$,
  $b=|S|-|S\cap[i-1]|-1$ (skip $i$ if $b<0$) and
  $a=\wt(S)-\wt(S\cap[i-1])-\wt_i$. These are $\poly(m,W)$ counts with
  $|Y|\le|X|\le k|S|$,
  so the oracle takes time $2^{k|S|}\poly(n,m,W)$ and space
  $\poly(n,m,\log W)$.
  With $Y=[n]$ and $J=[m]$, the same counts for all $b$ and $a$ give the
  least weight of a cover in time $2^n\poly(m,W)$ and space
  $\poly(n,m,\log W)$,
  which proves the theorem for $n$ below any absolute constant. So we may
  assume that
  \begin{equation}\label{eq:setcover-large}
    \bigl(12\sqrt{\log n}\bigr)^{\sqrt{\log n}/3}\le\frac{n^{1/10}}2
    \qquad\text{and}\qquad
    2n^{3/4}\log n\,\bigl(n^{1/10}+3\bigr)\le n^{9/10},
  \end{equation}
  as both hold for all $n$ above an absolute constant.

  \emph{Sparsification.} Let $\ell=\lfloor n/\sqrt{\log n}\rfloor$ and
  $\mathsf d=(6n/(k\ell))^k$. As in their proof, $k\ell\le\varkappa n\le n/2$ and
  $\mathsf d\le(12/\varkappa)^k$, so $\mathsf d^\ell\le(12/\varkappa)^{\varkappa n}$.
  \Cref{prop:containers} with $U=[m]$ lists
  fewer than $\mathsf d^\ell=2^{O(\varkappa\log(1/\varkappa)n)}$ sets $C_i\subseteq[m]$ of
  size at most $\ell\mathsf d$, in time $2^{k\ell}\mathsf d^{2\ell}\poly(n,m,W)$, which
  is $2^{O(\varkappa\log(1/\varkappa)n)}\poly(n,m,W)$, and space
  $\poly(n,m,\log W)$. Some $C_i$ contains $S^\ast([n])$, so the least
  weight of a cover is the least, over $i$, of the least weight of a cover
  by the sets $F_j$ with $j\in C_i$, which is $\infty$ if there is none. Each of these sparse
  instances has $m_i\le\ell\mathsf d$ sets, so $km_i/n\le\mathsf dk\ell/n\le\mathsf d\le(12/\varkappa)^k$.
  As $1\le k\le\sqrt{\log n}/3$, we have
  $(12/\varkappa)^k\le(12\sqrt{\log n})^{\sqrt{\log n}/3}$, so
  $m_i\le\ell\mathsf d\le n^{11/10}$ by \eqref{eq:setcover-large}, and
  $k\le\log n$.

  \emph{The sparse instances.} It remains to compute the least weight of a
  cover of an instance with $m\le n^{11/10}$ sets and $k\le\log n$, which
  Koana, Kumabe and Nederlof do for the least size. A cover that is minimal
  under inclusion has, for each of its sets, an element in no other of its
  sets; so, as the weights are nonnegative, the least weight of a cover is
  the least, over all semi-matchings (sets of pairs $(i,u)$ with $u\in F_i$
  containing exactly one pair for each $u\in[n]$), of the weight of the
  sets $i\in[m]$ that occur in the semi-matching, and every such set of
  indices is a cover. As they do, partition $[m]$ and $[n]$ into
  $z=\lceil n^{1/4}\rceil$ parts $I_1,\dots,I_z$ and $U_1,\dots,U_z$ of
  sizes at most $\lceil m/z\rceil$ and $\lceil n/z\rceil$, let $E_{p,q}$ be
  the set of pairs $(i,u)$ with $u\in F_i$, $i\in I_p$ and $u\in U_q$, and
  guess the numbers $g_{p,q}\le|E_{p,q}|$ of pairs of the semi-matching in
  $E_{p,q}$, with $\sum_pg_{p,q}=|U_q|$; there are at most
  $(n+1)^{z^2}=2^{O(\sqrt n\log n)}$ guesses. A block $X_{p,q}$ of
  $\lceil\log\binom{|E_{p,q}|}{g_{p,q}}\rceil$ Boolean variables encodes a
  subset of $E_{p,q}$ of size $g_{p,q}$, injectively, and the constraint
  $C_q$ on the blocks $X_{1,q},\dots,X_{z,q}$ has value $1$ if each block
  encodes a set and each $u\in U_q$ lies in exactly one of the encoded
  pairs, and $0$ otherwise. They also guess the numbers of used sets in
  each $I_p$; we drop these guesses, and give the constraint $C'_p$ on
  the blocks $X_{p,1},\dots,X_{p,z}$ the value $t^{a}$, where $a$ is the
  weight of the sets of $I_p$ that occur in the encoded pairs. Over
  $\Ring=\mathbb T_{N+1,nW}^{1}$ (\cref{lem:recovery}), where $N$ is the
  number of variables, the partition function is $\sum_Mt^{\wt(M)}$ over the
  semi-matchings $M$ with the guessed numbers $g_{p,q}$, where $\wt(M)$ is
  the weight of the sets that meet~$M$. Each such set contains an element
  matched to it, so $\wt(M)\le nW$, and each coefficient is at most $2^N$.
  So the least exponent with a nonzero coefficient, minimised over the
  guesses, is the least weight of a cover.

  As computed by Koana, Kumabe and Nederlof, since $\sum_{p,q}g_{p,q}=n$
  and $\sum_{p,q}|E_{p,q}|\le km$, we have
  $N\le z^2+\log\binom{km}{n}=O(n\log(1+km/n))$. A block $X_{p,q}$ with
  $g_{p,q}\ge1$ has at most $\min\{|E_{p,q}|,\,1+g_{p,q}\log|E_{p,q}|\}$
  variables, and one with $g_{p,q}=0$ has none. So the scope of $C'_p$ has
  at most $\sum_q|E_{p,q}|=\sum_{i\in I_p}|F_i|\le k\lceil m/z\rceil$
  variables, and that of $C_q$ at most
  $\sum_p(1+g_{p,q}\log(km))=z+|U_q|\log(km)$. Both numbers are at most
  $2n^{3/4}\log n\,(n^{1/10}+3)$, as $k\le\log n$, $m\le n^{11/10}$,
  $n^{1/4}\le z\le2n^{1/4}$, $|U_q|\le2n^{3/4}$ and $km\le n^3$; hence
  they are at most $n^{9/10}$ by \eqref{eq:setcover-large}. Every
  variable lies in exactly two scopes, so the total width $L$ satisfies
  $N\le L\le2N$. If $N\le n^{19/20}$, \cref{thm:rcsp-sqrt} takes time
  $2^{O(n^{19/20})}$; otherwise $L/n^{9/10}\ge n^{1/20}$, and it takes time
  $2^{O(N/\sqrt{\log n})}=(1+km/n)^{O(n/\sqrt{\log n})}$, in both cases
  times $\poly(N,nW)$ for the ring operations (\cref{rem:cost}).

  \emph{Total.} For the sparse instances listed above,
  $(1+km_i/n)^{O(n/\sqrt{\log n})}\le(12/\varkappa+1)^{O(kn/\sqrt{\log n})}
  =2^{O(\varkappa\log(1/\varkappa)n)}$, which also absorbs the
  $2^{O(\sqrt n\log n)}$ guesses, as $\varkappa n\ge n/\sqrt{\log n}$; an
  instance with $km_i<n$ has no cover and is skipped. Summing over the
  listed instances and adding the time of the listing gives the time
  bound. For the space,
  the sets $C_i$ are listed one at a time in space $\poly(n,m,\log W)$ by
  \cref{prop:containers} and our oracle, and the guesses $g_{p,q}$ are
  tried one at a time. For each guess, the coefficients of the partition
  function are computed one at a time, modulo $2^{N+1}$ and with the
  degree bound $nW$ (\cref{lem:space-w}), in increasing order of the
  exponent, by
  \cref{thm:rcsp-sqrt} over a ring whose elements have
  $O(N\log(nW+2))$ bits; this uses space polynomial in $N$ and $\log W$ by
  \cref{prop:space}\ref{it:space-ring}
  and multiplies the time by a factor polynomial in $n$ and~$W$. So the
  algorithm uses space $\poly(n,m,\log W)$.
\end{proof}

The ring replaces the guesses of the numbers of used sets in each part~$I_p$. Guessing the weight of the used sets
in each of the $z$ parts~$I_p$ instead would multiply the
time by up to $(nW+1)^{z}$, which is subexponential in $n$ only for
$W=2^{o(n^{3/4})}$. The containers keep one cover of each union, so this
route does not count covers.

In \textsc{Maximum-Weight $d$-Set Packing}, for an integer $d\ge2$, we are
given a family $\mathcal A$ of $m$ nonempty sets of size at most $d$, weights
$\wt\colon\mathcal A\to\{0,\dots,W\}$ and an integer $k\ge1$, and we ask
for the largest weight $\wt(\mathcal P)=\sum_{A\in\mathcal P}\wt(A)$ of a
\emph{packing} $\mathcal P\subseteq\mathcal A$, a family of pairwise
disjoint sets, with $|\mathcal P|\le k$. In \textsc{Max $k$-Coverage} with
element weights $u\colon\bigcup\mathcal A\to\{0,\dots,W\}$ we ask instead
for the largest weight $\sum_{v\in\bigcup\mathcal A'}u(v)$ of the union of a
family $\mathcal A'\subseteq\mathcal A$ with $|\mathcal A'|\le k$. Kundu,
Panolan, Saurabh and Zehavi~\cite{KunduPanolanSaurabhZehavi2026Packing}
solve both problems in time $2^{o(k)}$ times a polynomial in the input size
when $W$ is a constant, under an assumption on the running time of
\textsc{$d$-SAT} that follows from the counting bound of the Anthropic ETH
preprint~\cite{Claude2026ETH} (its Theorem~1).

Their algorithm lists families of few sets of $\mathcal A$, one of which
contains a packing of largest weight. It stores lists of packings, built
with representative
families~\cite{FominLokshtanovPanolanSaurabh2016}, whose length is bounded
by a binomial coefficient that is not polynomial in the input size, and
it derives the families from these lists by a frequency argument. We list
families with the same guarantees in polynomial space
(\cref{prop:packing-sparsify}). The proof keeps their exchange argument.
It replaces the stored lists by universal
hashing~\cite{CarterWegman1979}, a lopsided universal family
(\cref{lem:lopsided}) and divide and
colour~\cite{KneisMolleRichterRossmanith2006,ChenEtAl2009DivideConquer}
(\cref{lem:preferred-packing}), and the frequency argument by the
container lemma (\cref{prop:containers}).

For integers $n,N\ge1$, let $\mathfrak p$ be the least prime greater than~$n$,
which is at most $2n$ by Bertrand's postulate and is found in time
polynomial in~$n$. Let $\mathcal H_{n,N}$ be the list of the maps
$v\mapsto1+\bigl(((\theta v+\theta')\bmod\mathfrak p)\bmod N\bigr)$ from $[n]$ to
$[N]$, one for each of the $\mathfrak p(\mathfrak p-1)<4n^2$ pairs $(\theta,\theta')$ of
integers with $1\le\theta\le\mathfrak p-1$ and $0\le\theta'\le\mathfrak p-1$. This list is
universal~\cite{CarterWegman1979}: two distinct elements $v,v'$ of $[n]$
have the same image under at most $|\mathcal H_{n,N}|/N$ of its entries.
Indeed,
$(\theta,\theta')\mapsto((\theta v+\theta')\bmod\mathfrak p,(\theta v'+\theta')\bmod\mathfrak p)$
is a bijection onto the ordered pairs of distinct elements of
$\{0,\dots,\mathfrak p-1\}$, and at most $\mathfrak p(\mathfrak p-1)/N$ of these pairs consist of
two numbers that are congruent modulo~$N$, as each element of
$\{0,\dots,\mathfrak p-1\}$ is congruent to at most
$\lceil\mathfrak p/N\rceil-1\le(\mathfrak p-1)/N$ others.

For integers $N\ge1$ and $1\le a\le c$, a family or a list of subsets of
$[N]$ is \emph{$(a,c)$-lopsided universal} if for all disjoint sets
$X,Y\subseteq[N]$ with $|X|\le a$ and $|Y|\le c$ it contains a set $g$ with
$X\subseteq g$ and $g\cap Y=\emptyset$. Such families correspond to the
cover-free families of design theory~\cite{BshoutyGabizon2017}; Fomin,
Lokshtanov, Panolan and
Saurabh~\cite{FominLokshtanovPanolanSaurabh2016} use them in parameterized
algorithms under the present name and construct one of size
$\binom{a+c}{a}2^{o(a+c)}\log N$, which is too large for our purpose when
$a$ is much smaller than~$c$. Families of size $2^{O(a\log(2c/a))}$ times a
polynomial in $c$ and $\log N$ have explicit
constructions~\cite{GabizonLokshtanovPilipczuk2015,BshoutyGabizon2017}. We
need to write out such a list of length $2^{O(a\log(2c/a))}N^{O(1)}$ in
polynomial space, and give a short construction from universal hashing and the
powering construction of small-bias spaces of Alon, Goldreich, H{\aa}stad
and Peralta~\cite{AlonGoldreichHastadPeralta1992}, which yields universal
sets as in the work of Naor and Naor~\cite{NaorNaor1993}.

\begin{lemma}[lopsided universal family]\label{lem:lopsided}
  Let $N\ge1$ and $1\le a\le c$ be integers. There is an $(a,c)$-lopsided
  universal list of at most $16N^4(16\mathrm ec/a)^a$ subsets of $[N]$,
  which we call $\mathcal L_{N,a,c}$, that can be written out in time
  $(N+c)^{O(1)}2^{O(a)}(c/a)^a$ and space $(N+c)^{O(1)}$.
\end{lemma}

\begin{proof}
  Let $\mu=\lceil\log N\rceil+2a$ and let $\mathbb F=\mathbb G_{2,1,\mu}$,
  a field with $2^\mu$ elements, which are the polynomials in $z$ of degree
  less than $\mu$ with coefficients in $\Z/2\Z$. For $\xi,\eta\in\mathbb F$
  let $\langle\xi,\eta\rangle\in\Z/2\Z$ be the sum of the products of the
  coefficients of $\xi$ and $\eta$ of equal degree, and let
  $g_{\xi,\eta}=\{v\in[N]:\langle\xi^v,\eta\rangle=1\}$. The form
  $\langle\cdot,\cdot\rangle$ is bilinear over $\Z/2\Z$, and for
  $\xi'\in\mathbb F$ the sum of $(-1)^{\langle\xi',\eta\rangle}$ over
  $\eta\in\mathbb F$ is $2^\mu$ if $\xi'=0$ and $0$ otherwise.

  We first show that for every set $T\subseteq[N]$ with $|T|\le2a$ and
  every $T'\subseteq T$ there are $\xi,\eta\in\mathbb F$ with
  $g_{\xi,\eta}\cap T=T'$. For $S\subseteq T$ let
  \[
    E_S=\sum_{\xi,\eta\in\mathbb F}(-1)^{\sum_{v\in S}\langle\xi^v,\eta\rangle}
    =\sum_{\xi\in\mathbb F}\sum_{\eta\in\mathbb F}
    (-1)^{\langle\sum_{v\in S}\xi^v,\eta\rangle}.
  \]
  Then $E_\emptyset=4^\mu$, and for $S\ne\emptyset$ the sum $E_S$ is $2^\mu$
  times the number of roots in $\mathbb F$ of the polynomial
  $\sum_{v\in S}\mathsf x^v$ in an indeterminate~$\mathsf x$. This
  polynomial is nonzero, as its exponents are distinct, and of degree at
  most~$N$, so it has at most $N$ roots and $0\le E_S\le N2^\mu$. Let $\tau_v=1$ for $v\in T'$ and $\tau_v=0$
  for $v\in T\setminus T'$. The number of pairs $(\xi,\eta)$ with
  $g_{\xi,\eta}\cap T=T'$ is
  \[
    \sum_{\xi,\eta\in\mathbb F}\prod_{v\in T}
    \frac{1+(-1)^{\tau_v+\langle\xi^v,\eta\rangle}}{2}
    =2^{-|T|}\sum_{S\subseteq T}(-1)^{|S\cap T'|}E_S
    \ge2^{-|T|}\bigl(4^\mu-(2^{|T|}-1)N2^\mu\bigr)>0,
  \]
  as $2^\mu\ge4^aN\ge2^{|T|}N$.

  Let $\mathcal L_{N,a,c}$ be the list of the sets
  $h^{-1}(C)\cap g_{\xi,\eta}$, one for each triple of an entry $h$ of
  $\mathcal H_{N,c}$, a set $C\subseteq[c]$ with $|C|\le a$ and a pair
  $(\xi,\eta)$ of elements of~$\mathbb F$. There are fewer than $4N^2$
  entries~$h$, at most $\sum_{i\le a}\binom ci\le(\mathrm ec/a)^a$
  sets~$C$ and $4^\mu<4N^216^a$ pairs $(\xi,\eta)$, which gives the bound
  on the length.
  Let $X$ and $Y$ be disjoint subsets of $[N]$ with $|X|\le a$ and
  $|Y|\le c$. As $\mathcal H_{N,c}$ is universal, the number of triples
  $(h,x,y)$ of an entry $h$ and elements $x\in X$ and $y\in Y$ with
  $h(x)=h(y)$ is at most $|X||Y||\mathcal H_{N,c}|/c\le a|\mathcal H_{N,c}|$,
  so for some entry $h$ at most $a$ pairs $(x,y)\in X\times Y$ have
  $h(x)=h(y)$. Let $C=h(X)$ and $Y'=Y\cap h^{-1}(C)$. Then $|C|\le a$ and
  $|Y'|\le a$, as every element of $Y'$ belongs to such a pair. By the
  first part there are $\xi,\eta$ with
  $g_{\xi,\eta}\cap(X\cup Y')=X$. The set $g=h^{-1}(C)\cap g_{\xi,\eta}$
  contains $X$, and $g\cap Y=g_{\xi,\eta}\cap Y'=\emptyset$.

  To write out the list, we find $\mathfrak p$ and the polynomial
  $\mathsf f$ that defines $\mathbb F$, in time
  $2^{O(\mu)}=N^{O(1)}2^{O(a)}$, and go through the triples
  $(h,C,(\xi,\eta))$, each of $O(\log N+a\lceil\log(c+1)\rceil+\mu)$ bits.
  For each triple and each $v\in[N]$, computing $h(v)$ and
  $\langle\xi^v,\eta\rangle$ and testing whether $h(v)\in C$ takes time
  polynomial in $\mu$, $a$ and $\log(N+c)$, and
  $\mu\le1+\log N+2a\le1+\log N+2c$.
\end{proof}

Let $A_1,\dots,A_m$ be nonempty subsets of $[n]$ of size at most~$d$, for
an integer $d\ge1$, with weights $\wt_1,\dots,\wt_m\in\{0,\dots,W\}$; the
sets need not be distinct, and $|I|\ge n+m$ denotes the size of this
input. The statements below hold for every such list, also for lists of
subsets of another ground set $[N]$, with $N$ in place of~$n$. For such a list, a \emph{packing} is a set
$F\subseteq[m]$ such that the sets $A_i$ with $i\in F$ are pairwise
disjoint, and a \emph{$j$-packing} is a packing with $|F|=j$; its weight
is $\wt(F)=\sum_{i\in F}\wt_i$. When $A_1,\dots,A_m$ are the sets of
$\mathcal A$, these are the sets of indices of the packings
$\mathcal P\subseteq\mathcal A$, and we identify a packing with its set
of indices. For a set $g\subseteq[n]$, a packing $F$ is
\emph{in $g$} if $A_i\subseteq g$ for every $i\in F$. Let
$\omega_i=2^m\wt_i+2^{m-i}$ and $\omega(F)=\sum_{i\in F}\omega_i$. As the
number $\sum_{i\in F}2^{m-i}<2^m$ determines~$F$, the map $\omega$ takes
distinct values on distinct subsets of $[m]$, and
$\omega(F)\ge\omega(F')$ implies $\wt(F)\ge\wt(F')$. The \emph{preferred
$j$-packing in $g$} is the $j$-packing in $g$ of largest~$\omega$, if
there is one; it has the largest weight among the $j$-packings in~$g$.
Kundu, Panolan, Saurabh and
Zehavi~\cite{KunduPanolanSaurabhZehavi2026Packing} prefer packings in the
same order: by weight, and then lexicographically.

Chen et al.~\cite{ChenEtAl2009DivideConquer} compute a packing of $k$ sets
of largest weight by randomised divide and conquer in polynomial space;
the deterministic
versions~\cite{ChenEtAl2009DivideConquer,ChenFengLiuLuWang2011} split with
universal sets that are constructed in advance. The next lemma splits
with the entries of the lists of \cref{lem:lopsided}, produced one at a
time.

\begin{lemma}[preferred packings by divide and colour]\label{lem:preferred-packing}
  Let $\rho\ge1$ be an integer and $g\subseteq[n]$. The preferred
  $\rho$-packing in~$g$ can be computed, or found not to exist, in time
  $n^{O(1+\log\rho)}2^{O(d\rho)}|I|^{O(1)}$ and space $|I|^{O(1)}$.
\end{lemma}

\begin{proof}
  If $\rho>\min(n,m)$, there is no $\rho$-packing, as $\rho$ disjoint
  nonempty subsets of $[n]$ have at least $\rho$ elements; so let
  $\rho\le\min(n,m)$. We may also assume $d\le n$, replacing $d$ by
  $\min(d,n)$. For $\rho=1$ the answer is the index $i$ with
  $A_i\subseteq g$ of largest~$\omega_i$, if there is one. For $\rho\ge2$
  let $\rho_1=\lceil\rho/2\rceil$ and $\rho_2=\lfloor\rho/2\rfloor$. For
  every entry $g'$ of $\mathcal L_{n,d\rho_2,d\rho_1}$, compute
  recursively the preferred $\rho_1$-packing $F_1$ in $g\setminus g'$ and
  the preferred $\rho_2$-packing $F_2$ in $g\cap g'$; if both exist,
  $F_1\cup F_2$ is a \emph{candidate}. The output is the candidate of
  largest~$\omega$, or the answer that no $\rho$-packing in $g$ exists if
  there is no candidate.

  Every candidate is a $\rho$-packing in $g$: the sets $A_i$ with
  $i\in F_1$ are disjoint from those with $i\in F_2$, and they are
  nonempty, so $F_1\cap F_2=\emptyset$. It remains to show that the
  preferred $\rho$-packing $F$ in~$g$, if it exists, is a candidate; it
  is then the candidate of largest~$\omega$. Split $F$ into sets
  $F_1^\ast$ of $\rho_1$ indices and $F_2^\ast$ of $\rho_2$ indices. The
  unions $Y$ of the sets $A_i$ with $i\in F_1^\ast$ and $X$ of those with
  $i\in F_2^\ast$ are disjoint, with $|X|\le d\rho_2$ and
  $|Y|\le d\rho_1$, so some entry $g'$ has $X\subseteq g'$ and
  $g'\cap Y=\emptyset$. For this $g'$, the set $F_1^\ast$ is a
  $\rho_1$-packing in $g\setminus g'$ and $F_2^\ast$ is a
  $\rho_2$-packing in $g\cap g'$, so, by induction on~$\rho$, the
  recursive calls return packings $F_1$ and $F_2$ with
  $\omega(F_1)\ge\omega(F_1^\ast)$ and $\omega(F_2)\ge\omega(F_2^\ast)$.
  The candidate $F_1\cup F_2$ has $\omega(F_1\cup F_2)\ge\omega(F)$, so it
  equals~$F$, as $F$ is preferred and $\omega$ takes distinct values on
  distinct sets.

  By \cref{lem:lopsided}, as $\rho_1\le2\rho_2$, the list has at most
  $16n^4(32\mathrm e)^{d\rho/2}$ entries, and writing it out takes time
  $n^{O(1)}2^{O(d\rho)}$. The numbers of indices along a branch of the
  recursion are at most
  $\rho,\lceil\rho/2\rceil,\lceil\rho/4\rceil,\dots$; these bounds reach
  $1$ after $\lceil\log\rho\rceil$ steps, and their sum is at
  most~$3\rho$. So the running time is at most
  $(32n^4)^{\lceil\log\rho\rceil}(32\mathrm e)^{3d\rho/2}$ times
  $n^{O(1)}2^{O(d\rho)}|I|^{O(1)}$. Each of the at most $1+\lceil\log\rho\rceil$
  levels of the recursion stores its set~$g$, the triple that defines the
  current entry of its list, and two packings.
\end{proof}

The \emph{image list} of a map $h\colon[n]\to[N]$ consists of the sets
$h(A_1),\dots,h(A_m)$, in this order, with the weights
$\wt_1,\dots,\wt_m$. Its sets are
nonempty subsets of $[N]$ of size at most~$d$, and each of its packings
is a packing of $A_1,\dots,A_m$, as sets with disjoint images are
disjoint. For an integer $j\ge1$, we call $h$ \emph{good for $j$} if some
$j$-packing of largest weight of $A_1,\dots,A_m$ is a packing of the image
list of~$h$; then the $j$-packings of largest weight of the image list
are $j$-packings of largest weight of $A_1,\dots,A_m$. If a $j$-packing
exists and $N=(dj)^2$, then some entry of $\mathcal H_{n,N}$ is good
for~$j$. Indeed, the union of the sets of a $j$-packing of largest weight
has at most $dj$ elements, so, as the list is universal, at most
$\binom{dj}2|\mathcal H_{n,N}|/N$ of its entries, which are fewer than
half of them, take the same value on two distinct elements of this union;
under each other entry the sets of the packing have disjoint images.

\begin{proposition}[packing sparsification in polynomial space]\label{prop:packing-sparsify}
  Let $j,\rho\ge1$ be integers with $\log(dj)\le\rho\le j/2$. One can
  list, in time $2^{O(d\rho\log(j/\rho))}|I|^{O(1)}$ and space
  $|I|^{O(1)}$, subsets of $[m]$ of size less than
  $2^{O(d)}\rho(j/\rho)^d$, one of which contains a $j$-packing of largest
  weight if a $j$-packing exists.
\end{proposition}

\begin{proof}
  We may assume $d\le n$, replacing $d$ by $\min(d,n)$, and $j\le m$, as
  there is no $j$-packing otherwise. Let $N=(dj)^2$, $a=d\rho$ and
  $c=d(j-\rho)$, so that $a\le c$. The algorithm does the following for
  every entry $h$ of $\mathcal H_{n,N}$; in this description, packings are
  those of the image list of~$h$. For $g\in\mathcal L_{N,a,c}$ let $Q_g$
  be the preferred $\rho$-packing in~$g$, if there is one, and let
  $\mathcal S$ be the family of the sets $F\subseteq[m]$ such that every
  subset of $F$ of size at most $\rho$ is contained in $Q_g$ for
  some~$g$. This family is downward-closed, and $\mathcal S_{\le\rho}$
  consists of the subsets of the sets~$Q_g$. So, by \cref{lem:lopsided}
  and as $dj\le2^\rho$,
  \[
    |\mathcal S_{\le\rho}|\le2^\rho|\mathcal L_{N,a,c}|
    \le2^\rho\cdot16(dj)^8(16\mathrm ej/\rho)^{d\rho}<\mathsf d^\rho
    \qquad\text{for }\mathsf d=2^{14}(48j/\rho)^d .
  \]
  A membership oracle for $\mathcal S_{\le\rho}$ goes through the entries
  $g$ of $\mathcal L_{N,a,c}$ one at a time, computes $Q_g$ by
  \cref{lem:preferred-packing} and tests whether the given set is
  contained in it, keeping only the current $g$ and~$Q_g$. With this
  oracle, the algorithm lists the fewer than $\mathsf d^\rho$ sets of
  \cref{prop:containers} for $U=[m]$ and $\ell=\rho$. They have size at most
  $\rho\mathsf d=2^{O(d)}\rho(j/\rho)^d$, and every member of
  $\mathcal S$ is contained in one of them.

  Suppose that a $j$-packing exists, let $h$ be an entry that is good
  for~$j$, which exists as shown before the statement, and let $P$
  be the preferred $j$-packing in $[N]$ of the image list of~$h$, which
  is a $j$-packing of largest weight of $A_1,\dots,A_m$. We show that
  $P\in\mathcal S$. Let $F\subseteq P$ with $|F|\le\rho$, and let $Q$ be a
  set of $\rho$ indices with $F\subseteq Q\subseteq P$. The union $X$ of
  the sets $h(A_i)$ with $i\in Q$ and the union $Y$ of those with
  $i\in P\setminus Q$ are disjoint, with $|X|\le a$ and $|Y|\le c$, so
  some $g\in\mathcal L_{N,a,c}$ has $X\subseteq g$ and
  $g\cap Y=\emptyset$. We claim that $Q_g=Q$, by the exchange argument of
  Kundu, Panolan, Saurabh and
  Zehavi~\cite{KunduPanolanSaurabhZehavi2026Packing}. As $Q$ is a
  $\rho$-packing in~$g$, the packing $Q_g$ exists and
  $\omega(Q_g)\ge\omega(Q)$. Its sets $h(A_i)$ are subsets of~$g$, so they
  are disjoint from~$Y$ and hence from the sets $h(A_i)$ with
  $i\in P\setminus Q$; as all these sets are nonempty,
  $Q_g\cap(P\setminus Q)=\emptyset$. So $(P\setminus Q)\cup Q_g$ is a
  $j$-packing with $\omega$-value
  $\omega(P)-\omega(Q)+\omega(Q_g)\ge\omega(P)$. As $P$ is preferred and
  $\omega$ takes distinct values on distinct sets, this packing is~$P$.
  Hence $Q_g\subseteq Q$, and $Q_g=Q\supseteq F$ as $|Q_g|=|Q|$.

  The list $\mathcal H_{n,N}$ has fewer than $4n^2$ entries.
  \Cref{prop:containers} takes $\mathsf d^{2\rho}m^{O(1)}$ steps, and an
  oracle call takes time
  $|\mathcal L_{N,a,c}|\,N^{O(1+\log\rho)}2^{O(d\rho)}|I|^{O(1)}$ and
  space $|I|^{O(1)}$, by \cref{lem:lopsided,lem:preferred-packing} and as
  $N\le|I|^4$. As $j/\rho\ge2$ and $dj\le2^\rho$, the numbers
  $\mathsf d^{2\rho}$, $|\mathcal L_{N,a,c}|$ and $2^{O(d\rho)}$ are
  $2^{O(d\rho\log(j/\rho))}$. So is $N^{O(1+\log\rho)}$: its logarithm is
  $O(\log(dj)(1+\log\rho))$, and
  $\log(dj)=\log d+\log\rho+\log(j/\rho)$, where
  $\log d\,(1+\log\rho)\le2d\rho$,
  $\log\rho\,(1+\log\rho)\le2\rho$ and
  $\log(j/\rho)(1+\log\rho)\le2\rho\log(j/\rho)$. The algorithm treats
  the entries $h$ one after the other and outputs each set when
  \cref{prop:containers} lists it, so it uses space $|I|^{O(1)}$.
\end{proof}

For an integer $b$ with $2\le b\le j$ and
$\rho=\lfloor j/b\rfloor\ge\log(dj)$, the sizes and the running time of
\cref{prop:packing-sparsify} become $2^{O(d)}jb^{d-1}$ and
$2^{O(d(j/b)\log b)}|I|^{O(1)}$. These are the bounds of the
sparsification theorem of Kundu, Panolan, Saurabh and
Zehavi~\cite{KunduPanolanSaurabhZehavi2026Packing}, up to the constants
and the polynomial factor;
their theorem needs no lower bound on~$\rho$.

\begin{theorem}[weighted packing and coverage]\label{thm:packing}
  Let $d\ge2$ and $k\ge1$ be integers. \textsc{Maximum-Weight $d$-Set
  Packing} and \textsc{Max $k$-Coverage} with element weights, for sets of
  size at most~$d$, solutions of at most $k$ sets and weights in
  $\{0,\dots,W\}$, can be solved deterministically in time
  \[
    2^{O_d(k(\log\log(k+4))^{1-1/d}/(\log(k+2))^{1/(2d)})}\,|I|^{O_d(1)}\poly(W)
  \]
  and space $|I|^{O_d(1)}$, where $|I|$ is the input size.
\end{theorem}

\begin{proof}
  Let $\ell_1=\log(k+2)$ and $\ell_2=\log\log(k+4)$, and let
  $b=\lceil(\sqrt{\ell_1}\,\ell_2)^{1/d}\rceil$; as $\ell_1\ge\log3$ and
  $\ell_2\ge\log\log5>1$, we have $\sqrt{\ell_1}\,\ell_2>1$ and hence
  $b\ge2$. We first treat packings, and assume $m\ge1$, as the answer
  is~$0$ otherwise. Let $A_1,\dots,A_m$ be the sets of
  $\mathcal A$, with the elements of $\bigcup\mathcal A$ renamed
  $1,\dots,n$, in the notation above. For each
  $j\in\{1,\dots,\min(k,m)\}$ we compute the largest weight of a
  $j$-packing, if there is one, as follows; the answer is the largest of
  these weights, as the weights are nonnegative. Let $\rho=\max(\lfloor j/b\rfloor,\lceil\log(dj)\rceil)$.

  If $\rho>j/2$, then $j<2\log(dj)+2$, as $\lfloor j/b\rfloor\le j/2$, and
  hence $j<4\log d+12$, as $2\log j\le j/2+4$. For every entry $h$ of $\mathcal H_{n,(dj)^2}$ we
  compute the preferred $j$-packing in $[(dj)^2]$ of the image list
  of~$h$, if there is one, by \cref{lem:preferred-packing}, in time
  $2^{O_d(1)}|I|^{O(1)}$ and space $|I|^{O(1)}$. The largest of their weights is
  the largest weight of a $j$-packing, as some entry is good for~$j$ if a
  $j$-packing exists.

  Otherwise \cref{prop:packing-sparsify} applies. Here $j/\rho\le2b$: if
  $j\ge b$ then $\rho\ge\lfloor j/b\rfloor\ge j/(2b)$, and otherwise
  $j/\rho\le j<b$. Moreover $\rho\le k/b+\log(dk)+1=O_d(k/b)$, as
  $b\le\ell_1+1$ and $\ell_1^2=O(k)$; here $b\le\ell_1+1$ because
  $\ell_2\le\ell_1$ and $d\ge2$ give
  $(\sqrt{\ell_1}\,\ell_2)^{1/d}\le\ell_1^{3/(2d)}\le\ell_1$. So the algorithm of
  \cref{prop:packing-sparsify} lists, in time
  $2^{O_d((k/b)\log b)}|I|^{O(1)}$ and space $|I|^{O(1)}$, subsets of $[m]$
  of size $O_d(kb^{d-1})$, and the number of listed subsets is at most
  this time bound. Each listed subset is treated when it is listed: let
  $\mathcal F$ be the family
  of the sets $A_i$ with $i$ in it, with $n'=|\mathcal F|$, and let
  $\cI_{\mathcal F}$ have a Boolean variable $x_A$ for
  every $A\in\mathcal F$, the constraint $t_1^{\wt(A)x_A}t_2^{x_A}$ on
  $\{x_A\}$ for every $A\in\mathcal F$, and, for every element $v$ of a set
  of $\mathcal F$, the constraint on $\{x_A:v\in A\in\mathcal F\}$ that is
  $1$ if at most one of these variables is~$1$ and $0$ otherwise. Its total
  width is at most $(d+1)n'$, and its constraint functions have bond
  dimension at most~$2$ (\cref{rem:bond-two}). Over
  $\mathbb T_{n'+1,n'W+n'}^{2}$ (\cref{lem:recovery}), the coefficient of $t_1^et_2^j$ in
  $Z(\cI_{\mathcal F})$ is the number of packings in $\mathcal F$ of $j$
  sets and weight~$e$, which is less than $2^{n'+1}$. So the largest
  integer $e$ with a nonzero coefficient, maximised over the listed families, is the
  largest weight of a packing of $j$ sets. A ring operation takes time
  $\poly(n',W)$, so by \cref{rem:cost} the algorithm of \cref{cor:small-width}\ref{it:sw-structured}, with bond dimension~$2$ and
  domains of size~$2$, takes time
  $2^{O(dn'/\sqrt{\log(2+n')})}\poly(n',W)$ for each family. As
  $n'=O_d(kb^{d-1})$ and $x/\sqrt{\log(2+x)}$ increases with $x$, this is
  $2^{O_d(kb^{d-1}/\sqrt{\ell_1})}\poly(k,W)$. Computing the coefficients
  one at a time, modulo $2^{n'+1}$ and with the degree bound $n'W+n'$
  (\cref{lem:space-w}), keeps this time bound and uses space
  $\poly(n',\log W)$ for each family
  (\cref{prop:space}\ref{it:space-ring}), which is $|I|^{O(1)}$ as
  $n'\le m$.

  Since $(\sqrt{\ell_1}\,\ell_2)^{1/d}\le b\le2(\sqrt{\ell_1}\,\ell_2)^{1/d}$,
  $\log\ell_1\le\ell_2$ and $\ell_2\ge1$, we have
  $\log b\le1+(\tfrac12\log\ell_1+\log\ell_2)/d\le1+\ell_2\le2\ell_2$, so both
  $(k/b)\log b$ and $kb^{d-1}/\sqrt{\ell_1}$ are
  $O_d(k\ell_2^{1-1/d}/\ell_1^{1/(2d)})$, and summing over the at most $k$
  values of $j$ gives the time bound. For coverage, every set $A$ is
  replaced by its nonempty subsets $A'$, at most $2^d-1$ of them, with
  weight $\sum_{v\in A'}u(v)\le dW$, which multiplies the input size by
  at most $2^d$ and $W$ by~$d$; the largest weight of a packing of at
  most $k$ of these sets equals the largest weight of the union of at most
  $k$ sets of $\mathcal A$~\cite{KunduPanolanSaurabhZehavi2026Packing}.
\end{proof}

For every fixed $d\ge3$, Kundu, Panolan, Saurabh and Zehavi ask, under
their Quantitative $d$-SAT Assumption, whether
the largest weight of a packing of at most $k$ sets of size at most~$d$,
with nonnegative rational weights given in binary, can be computed in time
$2^{o(k)}|I|^{O_d(1)}$. By \cref{thm:packing}, integer weights of $o(k)$
bits keep this running time, deterministically and unconditionally, which
partially answers their question; it remains open for weights with more
bits. The exponent of \cref{thm:packing} equals theirs for their encoding
of linear size; with a constant $W$ they obtain the smaller exponent
$O_{d,W}(k(\log\log(k+4))^4/\sqrt{\log(k+2)})$, by naming the chosen
sets with short addresses.

\subsection{Chromatic number and travelling salesperson}\label{sec:colour-tour}

Two further problems use features of Ring CSPs that encodings into CNF
formulas lack: domains whose size grows with the instance, and costs in the
exponent of an indeterminate.

\paragraph{Chromatic number.}
A graph is \emph{$q$-colourable}, for an integer $q\ge1$, if it has a
proper colouring with $q$ colours, and its \emph{chromatic number} is the
least such~$q$.

\begin{corollary}[chromatic number]\label{cor:chromatic}
  The chromatic number of a graph with $m$ edges can be computed
  deterministically in polynomial space and time
  $2^{O(m\log\log m/\sqrt{\log m})}$.
\end{corollary}

\begin{proof}
  Let $G$ be the graph. Isolated vertices do not change the chromatic number,
  so we remove them; then $G$ has $n\le2m$ vertices. For $q=1,2,\dots,n$ in
  turn we decide whether $G$ is $q$-colourable, and we return the first $q$
  for which it is. Let $q_0=\lceil\sqrt{\log m}\,\rceil$.

  If $q\le q_0$, let $N=\lfloor n\log q\rfloor+1$, and consider the instance
  over $\Z/2^N\Z$ with one variable with domain $[q]$ for each vertex and one
  constraint for each edge $uv$, with scope $\{u,v\}$ and function
  $f_{uv}(a,b)=\one[a\ne b]$. Its partition function is the number of proper
  $q$-colourings of $G$, which is less than $2^N$, so it is determined by its
  residue (\cref{lem:recovery}). The instance has total width $2m\log q$ and largest constraint
  width $2\log q$, so \cref{thm:rcsp-sqrt} computes the partition function in
  time $2^{O(m\log q/\sqrt{\log m})}$, times $\poly(N)=\poly(m)$ for a ring
  operation (\cref{rem:cost}). As $\log q\le\log q_0=O(\log\log m)$, this is within the bound.

  If $q>q_0$, we delete vertices of degree less than $q$ from $G$, one at a
  time, as long as there is one, and call the remaining graph $H$. Then $G$ is
  $q$-colourable if and only if $H$ is: a proper $q$-colouring of $H$ extends
  to the deleted vertices in the reverse order of deletion, because each of
  them has fewer than $q$ neighbours that are coloured when it is coloured.
  Every vertex of $H$ has degree at least $q$, so $H$ has at most
  $2m/q<2m/\sqrt{\log m}$ vertices. The algorithm of Björklund, Husfeldt and
  Koivisto~\cite{BjorklundHusfeldtKoivisto2009} computes the chromatic
  number of a graph with $n'$ vertices in polynomial space and time
  $O(2.2461^{n'})$, which here is $2^{O(m/\sqrt{\log m})}$.

  There are at most $n\le2m$ values of $q$. The space is polynomial by
  \cref{prop:space} and by~\cite{BjorklundHusfeldtKoivisto2009}.
\end{proof}

Encoded into a CNF formula, a $q$-colouring needs $\lceil\log q\rceil$
Boolean variables for each vertex and $q$ clauses of width
$2\lceil\log q\rceil$ for each edge, so the total width is of order
$mq\log q$ in place of $2m\log q$. With the running time
$2^{O(L/\sqrt{\log(L/B)})}$ of the Anthropic ETH preprint~\cite{Claude2026ETH}
for formulas of total width $L$ and clause width at most $B$, the same
argument, with a threshold $q_0$ of order
$(\log m)^{1/4}/\sqrt{\log\log m}$, gives only the running time
$2^{O(m\sqrt{\log\log m}/(\log m)^{1/4})}$. A Boolean tensor network needs
no such clauses: with $\lceil\log q\rceil$ wires for the colour of a vertex
at each of its edges, and tensors of $O(\log q)$ wires that copy the colour
of a vertex and compare the colours of two neighbours, it has
$O(m\log q)$ wires, and the bound~\eqref{eq:openai-bound} with
$n_{\mathrm w}$ of order $m\log q$ and $\nu=\lfloor n\log q\rfloor+1$
gives the same running time as the first case of the proof, and hence
\cref{cor:chromatic}. The domains $[q]$ of the Ring CSP save this
encoding.

\paragraph{Travelling salesperson.}
In \textsc{TSP} we are given a digraph $G$ on $n$ vertices and arc
weights $\wt\colon E(G)\to\{0,\dots,W\}$ for an integer $W\ge1$, and we ask
for the least weight $\wt(H)=\sum_{e\in E(H)}\wt(e)$ of a Hamiltonian cycle~$H$; for undirected graphs, replace every
edge by its two orientations. Koana, Kumabe and
Nederlof~\cite{KoanaKumabeNederlof2026} and Ajaykrishnan,
Lokshtanov, Saurabh and Xue~\cite{AjaykrishnanEtAl2026Hamiltonicity}
decide Hamiltonicity in subexponential time, and both reduce the input
to sparse graphs of which one contains a Hamiltonian cycle of least
weight. Neither paper states
a running time for \textsc{TSP}. Independently of the present work,
Jabal Ameli, Mohrin, Nederlof and Wang~\cite{JabalAmeliEtAl2026TSP}
solve \textsc{TSP} on digraphs of any density with a randomised algorithm
that finds a Hamiltonian cycle of least weight with constant probability
in time $2^{O(n\log\log n/(\log n)^{1/36})}$ times a polynomial in $n$
and $\log(W+2)$, through their algorithm for sparse CSPs recalled in
\cref{sec:related}. Their running time is polynomial in the bit length of the
weights; that of \cref{thm:tsp} is polynomial in $W$, so it is
subexponential in $n$ only if $\log W=o(n)$, but it is deterministic,
counts the Hamiltonian cycles of each weight of digraphs with
$O(n\log^2n)$ arcs, and its exponent is of lower order whenever
$\log W=o(n\log\log n/(\log n)^{1/36})$. Hajiaghayi and
Mittal~\cite{HajiaghayiMittal2026} remark that the subexponential
algorithms for \textsc{TSP} derived from the preprints apply only to
sparse graphs. Among these, Tulsyan~\cite{Tulsyan2026Repository} counts
the Hamiltonian cycles of each weight of a digraph with at most $An$
arcs, for every integer $A\ge1$ and every $\delta>0$, deterministically
and in time $O_{\delta,A}(2^{\delta n})\,(W+2)^{O_{\delta,A}(1)}$, from
results of the Anthropic ETH preprint. A manuscript of
Gajulapalli~\cite{Gajulapalli2026Contraction}, which we know through the
statement recorded for its formalisation, has a randomised algorithm with
one-sided error that finds a Hamiltonian cycle of least cost in a directed
or undirected graph with $n$ vertices and $m$ edges, for integer costs of
$O(n^{3/4})$ bits, in polynomial space and in time
$2^{O(n\log(2+m/n)/\sqrt{\log n})}$ times a polynomial in the input length.
This is $2^{O(n/\sqrt{\log n})}$ for $m=O(n)$, and it is subexponential
in~$n$ only if $\log(2+m/n)=o(\sqrt{\log n})$. We take the sparse arc
sets (\cref{lem:cycle-containers}) and the encoding (\cref{prop:ham-csp})
from Koana, Kumabe and Nederlof and put the weights in the exponent of an
indeterminate (\cref{thm:tsp}). The ring is
$(\Z/2^\nu\Z)[t]/(t^{nW+1})$ with $\nu=O(n\log n)$; for a single instance
of \cref{prop:ham-csp}, whose coefficients are at most its number of
assignments, $\nu=O(n(\log\log n)^2)$ suffices. The
bound~\eqref{eq:openai-bound} allows degrees up to a constant times its
parameter $n_{\mathrm w}$, which for these instances is of order
$n(\log\log n)^2$; so, as stated, it gives the running time of \cref{thm:tsp} for
$W=O((\log\log n)^2)$, and for larger $W$ an exponent of order
$nW/\sqrt{\log(nW)}$, which is $o(n)$ only if $W=o(\sqrt{\log n})$. Over
the rings of Wu and Wang~\cite{WuWang2026}, interpolation in $t$
(\cref{sec:related}) gives the running time of \cref{thm:tsp} for $W$
polynomial in~$n$.

We reduce to sparse digraphs with the container lemma
(\cref{prop:containers}) and a result from the Hamiltonicity algorithm of
Koana, Kumabe and Nederlof~\cite{KoanaKumabeNederlof2026}. A cycle has at
least two vertices.
Let $G=(V,E)$ be a digraph on $n$
vertices. A \emph{linkage} is a set of arcs that forms vertex-disjoint
directed paths, each with at least two vertices; if $X$, $I$ and $Y$ are the
sets of first, internal and last vertices of these paths, it is an
\emph{$(X,Y)$-linkage through~$I$}. It is \emph{compatible} with a perfect
matching $M$ between $X$ and $Y$ if the undirected multigraph formed by its
arcs and $M$ is a single cycle. For an arc weight $\omega\colon E\to\Z$
that takes distinct values $\omega(S)=\sum_{e\in S}\omega(e)$ on distinct
arc sets $S$, let $P_\omega(X,I,Y,M)$ be the compatible $(X,Y)$-linkage
through $I$ of least $\omega$, if there is one, and let $\mathcal S_\omega$
consist of $\emptyset$ and these linkages. For $n\ge4$ let
$\ell_{\mathrm c}=\lceil n/\log^2n\rceil$ and
$\mathsf d_{\mathrm c}=4(3n/\ell_{\mathrm c})^2$.

\begin{proposition}[linkage family~\cite{KoanaKumabeNederlof2026}]\label{prop:linkages}
  For every such $\omega$, the family $\mathcal S_\omega$ is
  downward-closed, and
  $|(\mathcal S_\omega)_{\le\ell_{\mathrm c}}|<\mathsf d_{\mathrm c}^{\ell_{\mathrm c}}$
  if $n\ge4$.
  Whether an arc set $S$ belongs to $\mathcal S_\omega$ is decided in time
  $n^{O(|S|)}$ times a polynomial in the size of $G$ and~$\omega$, and in
  space polynomial in this size.
\end{proposition}

Koana, Kumabe and Nederlof prove this (their Claims~5.2 to~5.4) for
$\omega(e_i)=2^{|E|}-2^{|E|-i}$, where $e_1,\dots,e_{|E|}$ are the arcs, and
remark that the proof is the same for $\omega(e_i)=2^{|E|}c(e_i)-2^{|E|-i}$
with integer arc costs $c$; their proofs use only that $\omega$ is additive
and takes distinct values on distinct arc sets, and that
$\ell_{\mathrm c}\le n/2$, which holds for $n\ge4$, and they bound $|(\mathcal S_\omega)_{\le\ell_{\mathrm c}}|$
with $\mathrm e$ in place of~$3$ in $\mathsf d_{\mathrm c}$. Their count of
the linkages with given first, inner and last vertices is an application
of \cref{lem:first-pieces} to a matchings connectivity matrix.

\begin{lemma}[sparse arc sets]\label{lem:cycle-containers}
  Let $G=(V,E)$ be a digraph on $n$ vertices with arc weights
  $\wt\colon E\to\{0,\dots,W\}$. One can list, in time
  $2^{O(n/\log n)}\poly(\log W)$ and space $\poly(n,\log W)$, at most
  $2^{O(n\log\log n/\log^2n)}$ sets $E_1,E_2,\ldots\subseteq E$ of
  $O(n\log^2n)$ arcs each such that, for every vertex set $U$ of a cycle of
  $G$, some $E_i$ contains a cycle on $U$ of least weight among the cycles
  of $G$ on~$U$.
\end{lemma}

\begin{proof}
  Let $e_1,\dots,e_m$ be the arcs and
  $\omega(e_i)=2^m\wt(e_i)-2^{m-i}$. Then
  $\omega(S)=2^m\wt(S)-\sum_{e_i\in S}2^{m-i}$ with $0\le\sum_{e_i\in S}2^{m-i}<2^m$,
  so $\omega$ takes distinct values on distinct arc sets and orders them by
  $\wt$ first. If $n<4$, list $E$ alone. Otherwise apply \cref{prop:containers} to $\mathcal S_\omega$ with the
  parameters of \cref{prop:linkages}, and list $C\cup\{e\}$ for every listed
  set $C$ and every arc $e$. As $\ell_{\mathrm c}\log \mathsf d_{\mathrm c}=O(n\log\log n/\log^2n)$ and
  $\mathsf d_{\mathrm c}^{2\ell_{\mathrm c}}=n^{O(\ell_{\mathrm c})}$, these are at most $m\,\mathsf d_{\mathrm c}^{\ell_{\mathrm c}}$ sets of at most
  $\ell_{\mathrm c}\mathsf d_{\mathrm c}+1=O(n\log^2n)$ arcs, listed in time $n^{O(\ell_{\mathrm c})}\poly(\log W)$
  and space $\poly(n,\log W)$. Let $U$ be the vertex set of a cycle, let $H$ be
  the cycle on $U$ of least $\omega$, which has least weight among the
  cycles on $U$, and let $(x,y)$ be an arc of $H$. Every
  $(\{y\},\{x\})$-linkage through $U\setminus\{x,y\}$ is compatible with
  $\{\{x,y\}\}$ and forms with $(x,y)$ a cycle on $U$, so
  $H\setminus\{(x,y)\}=P_\omega(\{y\},U\setminus\{x,y\},\{x\},\{\{x,y\}\})\in\mathcal S_\omega$.
  Some listed $C$ contains it, and $C\cup\{(x,y)\}$ contains~$H$.
\end{proof}

For digraphs of small out-degree, Koana, Kumabe and
Nederlof~\cite{KoanaKumabeNederlof2026} encode a Hamiltonian
cycle by triples of vertices. For a digraph on $n=2^\eta+1$ vertices, where
$\eta$ is an integer, and a vertex $v_0$, write a Hamiltonian cycle as $v_0,v_1,\dots,v_{2^\eta}$ followed
by the closing arc $(v_{2^\eta},v_0)$, and describe it at each level
$\ell\in\{0,\dots,\eta-1\}$ by the set $\mathcal T_\ell$ of triples
$(v_{i_1},v_{i_2},v_{i_3})$
with $(i_1,i_2,i_3)$ in a fixed set $\mathcal P_\ell$ of $2^\ell$ triples of
positions: $\mathcal P_0$ consists of $(0,2^{\eta-1},2^\eta)$, and every triple
$(i_1,i_2,i_3)\in\mathcal P_\ell$ with $\ell<\eta-1$ has the two halves
$(i_1,\frac{i_1+i_2}2,i_2)$ and $(i_2,\frac{i_2+i_3}2,i_3)$ in $\mathcal P_{\ell+1}$.
In the CSP instances of \cref{prop:ham-csp}, the vertices are
partitioned into \emph{groups} $Q_1,\dots,Q_z$, for an integer~$z$, and the
variables, which are Boolean, into \emph{blocks} $X_{\ell,p,q}$, for
$0\le\ell<\eta$ and $p,q\in[z]$; each assignment of a block encodes at most
one set of triples of vertices. A Hamiltonian cycle is \emph{encoded} by
the assignment whose block
$X_{\ell,p,q}$ encodes the triples of $\mathcal T_\ell$ with last two
vertices in $Q_p$ and~$Q_q$.

\begin{proposition}[Hamiltonian cycles as a CSP~\cite{KoanaKumabeNederlof2026}]\label{prop:ham-csp}
  Let $G$ be a digraph on $n=2^\eta+1$ vertices of out-degree at most
  $\lceil(\log n)^4\rceil$, and let $v_0$ be a vertex of~$G$. One can compute a partition of the vertices into groups
  $Q_1,\dots,Q_z$ and $2^{O(n/\log n)}$ CSP instances on Boolean variables
  in blocks, with constraint functions evaluated in polynomial time, such
  that encoding is a bijection from the Hamiltonian cycles of $G$ onto the
  satisfying assignments of the instances. Every instance has
  $O(n(\log\log n)^2)$ variables, every scope has $O(n^{2/3}\log^2n)$
  variables, every variable lies in at most four scopes, and for every
  $h\in[z]$ and $\ell\in\{0,\eta-1\}$ one scope contains the blocks
  $X_{\ell,p,h}$ with $p\in[z]$.
\end{proposition}

This follows from the proof of their Lemma~5.5, once sets of triples are
encoded injectively and a constraint whose scope contains a block checks
that the block encodes a set. Each of their instances comes with the
sizes $g_{\ell,p,q}$ of the sets that its blocks $X_{\ell,p,q}$ encode, so a
cycle gives an assignment of exactly one instance. Conversely, the triples
encoded by a satisfying assignment, expanded from the triple of level~$0$,
form a complete binary tree whose leaves cover the consecutive arcs of a
Hamiltonian path $v_0,\dots,v_{2^\eta}$, closed by the arc from the last vertex
of the root to $v_0$; a triple at level $\ell$ spans $2^{\eta-\ell}$
consecutive arcs, so the triples of level $\ell$ form the set $\mathcal T_\ell$ of
this cycle.

\begin{theorem}[travelling salesperson]\label{thm:tsp}
  Let $G$ be a digraph on $n$ vertices with arc weights in
  $\{0,\dots,W\}$. The least weight of a Hamiltonian cycle of $G$, or $\infty$
  if there is none, can be computed deterministically in time
  $2^{O(n(\log\log n)^2/\sqrt{\log n})}\poly(W)$ and space
  $\poly(n,\log W)$. If $G$ has
  $O(n\log^2n)$ arcs, the number of Hamiltonian cycles of each weight is
  computed within the same bounds, where the space does not include the
  output.
\end{theorem}

\begin{proof}
  We first compute the number of Hamiltonian cycles of each weight when
  $G$ has out-degree at most $\lceil(\log n)^4\rceil$. Replacing a
  vertex by a directed path, whose arcs have weight~$0$, with the arcs into
  the vertex entering the first vertex of the path and the arcs out of it
  leaving the last, changes neither the number of Hamiltonian cycles of each
  weight nor the largest out-degree, and makes the number of vertices of the
  form $2^\eta+1$; this at most doubles~$n$. Take the instances of
  \cref{prop:ham-csp}. We make two changes.

  First, for every group $Q_h$ we add a constraint $C_h$ on the blocks
  $X_{0,p,h}$ and $X_{\eta-1,p,h}$ for $p\in[z]$. Its value is $0$ unless
  each of these blocks encodes a set, and then it is $t^{a_h}$, where $a_h$
  is the sum of $\wt(u,v)+\wt(v,w)$ over the encoded triples $(u,v,w)$ of
  level $\eta-1$ with $w\in Q_h$, plus $\wt(w,v_0)$ if the encoded triple
  $(v_0,v,w)$ of level~$0$ has $w\in Q_h$; here $\wt(x,y)=0$ if $(x,y)$ is
  not an arc. For a Hamiltonian cycle $v_0,\dots,v_{2^\eta}$, the set
  $\mathcal T_{\eta-1}$ consists of the triples $(v_{2i},v_{2i+1},v_{2i+2})$, which
  contain every arc of the path exactly once, and the triple of $\mathcal T_0$ ends
  in $v_{2^\eta}$; so on the assignment of the cycle the product of the values
  of the constraints $C_h$ is $t$ raised to the weight of the cycle. By
  \cref{prop:ham-csp}, the blocks
  of $C_h$ lie in two scopes, so the scope of $C_h$ has
  $O(n^{2/3}\log^2n)$ variables, and every variable lies in at most five
  scopes.

  Second, we read the instance as a Ring CSP over
  $\Ring=\mathbb T_{N,nW}^{1}$ with $N=\lceil n\log n\rceil+1$, with
  values $0$ and $1$ for the constraints of \cref{prop:ham-csp}, so that
  only their satisfying assignments contribute to the partition function.
  By \cref{prop:ham-csp} these are the assignments of the Hamiltonian
  cycles, so the sum of the partition
  functions of the instances is the generating function in $t$ of the
  Hamiltonian cycles of $G$, by weight. Its
  coefficients are less than $n!<2^N$, and the weight of a cycle is at most
  $nW$, so it is exact by \cref{lem:recovery}. As
  $n^{2/3}\log^2n=O(n^{19/20})$, there is an integer
  $n_{\mathrm v}=O(n(\log\log n)^2)$ such that every instance has at most $n_{\mathrm v}$
  variables and every scope has at most $n_{\mathrm v}^{19/20}$ variables. Add Boolean
  variables, each with a unary constraint that is $1$ at~$0$ and $0$ at~$1$,
  until the instance has exactly $n_{\mathrm v}$ variables; this does not change the
  partition function. \Cref{cor:large-constraints}, with $n_{\mathrm v}$ variables,
  $A=5$ and $\alpha=1/20$, computes each partition function in time
  $2^{O(n_{\mathrm v}/\sqrt{\log n_{\mathrm v}})}$ times $\poly(n,W)$ for a ring operation and an
  evaluation of a constraint function (\cref{rem:cost}). The instances number
  $2^{O(n/\log n)}$, so the sum of their partition functions is computed
  within the time bound of the theorem. The instances are
  treated one at a time, so this uses space polynomial in $n$ and in the
  bit length $N(nW+1)$ of a ring element (\cref{prop:space}), that is, in
  $n$ and~$W$.

  For space $\poly(n,\log W)$, we compute the coefficients of the sum one
  at a time, for $e=0,1,\dots,nW$, by \cref{lem:space-w} with $\beta=1$,
  $\nu=N$ and the least prime $q\ge nW+2$, which is found by trial
  division; so $\log q=O(\log(nW+2))$. Read over $\Z[t]$, the partition
  function $P$ of an instance has degree at most $nW$, and the sum of
  these polynomials has coefficients less than~$2^N\le q^N$; we add up
  the sums of the lemma over the instances. Each value
  $P(y)$ at a nonzero Teichm\"uller representative $y$ of $\Z/q^N\Z$ is
  the partition function of the instance with $y$ in place of~$t$,
  computed as above over $\Z/q^N\Z$, whose elements have $O(N\log q)$
  bits, in space $\poly(n,\log W)$
  (\cref{prop:space}\ref{it:space-ring}). This multiplies
  the running time by a factor polynomial in $n$ and~$W$, which the bound
  of the theorem absorbs. The counts are written out as they are
  computed.

  For the second statement, $G$ has $O(n\log^2n)$ arcs, so only
  $O(n/\log^2n)$ vertices have out-degree above $\lceil(\log n)^4\rceil$.
  As in the proof of Lemma~5.5 of Koana, Kumabe and
  Nederlof~\cite{KoanaKumabeNederlof2026}, choose one arc that leaves each
  of these vertices and delete the other arcs that leave it. The
  $2^{O(n/\log n)}$ choices give subgraphs of out-degree at most
  $\lceil(\log n)^4\rceil$, and every Hamiltonian cycle of $G$ lies in
  exactly one of them. For each weight $e$ in turn, add up their numbers of
  Hamiltonian cycles of weight~$e$, one subgraph at a time.

  For the first statement, list the arc sets of
  \cref{lem:cycle-containers}: at most $2^{O(n\log\log n/\log^2n)}$ sets
  of $O(n\log^2n)$ arcs, in time $2^{O(n/\log n)}\poly(\log W)$ and space
  $\poly(n,\log W)$. For each listed set, one at a time, the second
  statement gives the number of Hamiltonian cycles of each weight of the
  subgraph of $G$ with this arc set, in increasing order of the weight;
  only the least weight that has occurred so far is kept. Return it, or
  $\infty$ if none occurs.
  Every Hamiltonian cycle of such a subgraph is one of $G$, and if $G$ has
  a Hamiltonian cycle, some listed set contains one of least weight, by
  the lemma for the set of all vertices.
\end{proof}

Let $G$ be a digraph on $n$ vertices with arc weights and vertex weights
$\wt$ in $\{0,\dots,W\}$. A cycle $H$ of $G$ has
vertex set $V(H)$ and weight $\wt(H)$, the sum of the weights of its arcs.
\textsc{Longest Cycle} asks for the largest $|V(H)|$;
\textsc{Prize-Collecting TSP} asks for the least
$\wt(H)+\sum_{v\notin V(H)}\wt(v)$; and \textsc{Orienteering}, given a
budget $b$, asks for the largest prize $\sum_{v\in V(H)}\wt(v)$ of a cycle
$H$ with $\wt(H)\le b$.

\Cref{thm:tsp} uses \cref{lem:cycle-containers} only for the vertex set of
a Hamiltonian cycle, and \textsc{Longest Cycle} and \textsc{Prize-Collecting
TSP} reduce to \cref{thm:tsp}. For these three problems, in which one cost
function is fixed in advance, the sparsification of Ajaykrishnan,
Lokshtanov, Saurabh and Xue~\cite{AjaykrishnanEtAl2026Hamiltonicity}
(their Theorem~1.2) would serve as well: for a digraph with integer arc
costs and an integer $r_{\mathrm s}$ with $1\le r_{\mathrm s}\le n$, it
lists, in polynomial space and in time $n^{O(r_{\mathrm s})}$ times a
polynomial in the input length, at most $n^{O(r_{\mathrm s})}$ subgraphs of
out-degree at most $36\lceil n/r_{\mathrm s}\rceil^2$, one of which
contains a Hamiltonian cycle of least cost, if there is one.
\textsc{Orienteering} needs \cref{lem:cycle-containers}: a cycle of largest
prize within the budget need not have least cost for any fixed combination
of its weight and its prize, and the lemma keeps, for every vertex set of a
cycle, a cycle of least weight on this set.

\begin{theorem}[cycles through a subset]\label{thm:subset-cycles}
  \textsc{Longest Cycle}, \textsc{Prize-Collecting TSP} and
  \textsc{Orienteering} on digraphs with $n$ vertices and weights in
  $\{0,\dots,W\}$ can be solved deterministically in time
  $2^{O(n(\log\log n)^2/\sqrt{\log n})}\poly(W)$ and space
  $\poly(n,\log W)$, also for the cycles through a given vertex.
\end{theorem}

\begin{proof}
  All three problems reduce to \cref{thm:tsp}. Order the vertices. For every vertex $x$, taken as the least vertex of the cycle,
  let $u_1,\dots,u_{n-1}$ be the other vertices in order, and let $G_x$ be
  the digraph on $3n$ vertices $x^{\mathrm s}$, $x^{\mathrm e}$, $u^-$ and
  $u^+$ for $u\ne x$, and $a_0,\dots,a_{n-1}$, with the arcs $u^-\to u^+$,
  an arc from $u^+$ (from $x^{\mathrm s}$ if $u=x$) to $v^-$ (to
  $x^{\mathrm e}$ if $v=x$) for every arc $(u,v)$ of $G$, the arcs
  $x^{\mathrm e}\to a_0$ and $a_{n-1}\to x^{\mathrm s}$, the \emph{detours}
  $a_{j-1}\to u_j^-$ and $u_j^+\to a_j$, and, if $u_j>x$, the
  \emph{bypass} $a_{j-1}\to a_j$. The vertices $u^-$, $x^{\mathrm e}$ and
  $a_{j-1}$ have no other out-arcs, and $x^{\mathrm s}$ and $a_j$ no other
  in-arcs, so a Hamiltonian cycle of $G_x$ runs along the chain, taking at
  each $j$ the detour through $u_j^-,u_j^+$ or the bypass, and returns from
  $x^{\mathrm s}$ to $x^{\mathrm e}$ through the bypassed vertices along
  arcs of $G$. This is a bijection with the cycles $H$ of $G$ with least
  vertex~$x$, in which $u_j\in V(H)$ exactly when the bypass at $j$ is used.
  With weight $\wt(u_j)$ on the detour $a_{j-1}\to u_j^-$ and $\wt$ on the
  arcs of $G$, a Hamiltonian cycle weighs
  $\wt(H)+\sum_{v\notin V(H)}\wt(v)$; with weight $1$ on that detour and $0$
  elsewhere, it weighs $n-|V(H)|$. The first statement of \cref{thm:tsp}
  gives the least of these weights. For \textsc{Orienteering}, the arcs of
  $G$ get $(\wt(V)+1)\wt$ with $\wt(V)=\sum_v\wt(v)$ and the detours
  $a_{j-1}\to u_j^-$ keep the weight $\wt(u_j)$, so a Hamiltonian cycle
  weighs $(\wt(V)+1)\wt(H)+\sum_{v\notin V(H)}\wt(v)$, which determines
  both $\wt(H)$ and the prize $\wt(V)-\sum_{v\notin V(H)}\wt(v)$, and the second statement of
  \cref{thm:tsp} counts the Hamiltonian cycles of $G_x$ of each weight, with
  $G_x$ built from each arc set that \cref{lem:cycle-containers} lists for
  the weights $\wt$ of the arcs of $G$. For every vertex set $U$ of a cycle,
  some listed set contains a cycle on $U$ of least $\wt$, so a cycle of
  largest prize within the budget may be replaced by one on the same vertex
  set in a listed arc set.
  For the cycles through a given vertex, make that vertex the least vertex and use
  only its $G_x$. The digraphs $G_x$ have $3n$ vertices and weights at most
  $(nW+1)W$. They and the listed arc sets are treated one at a time, and
  of the coefficients that the algorithm of \cref{thm:tsp} computes, only
  the best value found so far is kept; so the space is
  $\poly(n,\log W)$.
\end{proof}

Replacing every edge of an undirected graph by its two orientations
creates cycles on two vertices, which are not cycles of the graph; so
\cref{thm:subset-cycles} is stated for digraphs only.

With randomisation, one factor $\log\log n$ disappears from the first
statement of \cref{thm:tsp} (\cref{prop:tsp-randomised}).
The encoding of \cref{prop:ham-csp} spends $\Theta(n\log\log n)$ variables
on each of about $\log\log n$ levels; we replace it by coloured cycle
covers, as in Cut\&Count~\cite{CyganEtAl2022CutCount} and in the
randomised reduction of Ajaykrishnan, Lokshtanov, Saurabh and
Xue~\cite{AjaykrishnanEtAl2026Hamiltonicity}. A \emph{cycle cover} is a
set of arcs such that exactly one of them leaves and exactly one enters
each vertex. For a fixed vertex $v_0$, a \emph{colouring} of a cycle cover gives
each of its arcs a colour in $\{0,1\}$ such that the arcs entering and
leaving each vertex have the same colour and the arc leaving $v_0$ has
colour~$0$; a cycle cover with $c$ cycles has $2^{c-1}$ colourings, so
modulo~$2$ only the Hamiltonian cycles remain.
Senge~\cite{Senge2026EthCorollaries} decides Hamiltonicity of undirected
graphs with $O(n)$ edges in this way, with one-sided error and in time
$O(2^{\delta n})$ for every $\delta>0$: he computes the parity of the
number of Hamiltonian cycles through a CNF formula for these colourings
and the counting bounds of the preprints, and isolates one cycle.

In the next proposition, computing with one-sided error is defined as
before \cref{cor:parity-isolation}.

\begin{proposition}[randomised travelling salesperson]\label{prop:tsp-randomised}
  Let $G$ be a digraph on $n$ vertices with arc weights in
  $\{0,\dots,W\}$. The least weight of a Hamiltonian cycle of $G$, or
  $\infty$ if there is none, can be computed with one-sided error in time
  $2^{O(n\log\log n/\sqrt{\log n})}\poly(W)$ and space $\poly(n,\log W)$.
\end{proposition}

\begin{proof}
  Fix a vertex $v_0$ of~$G$.
  Let $E_i$ be one of the arc sets that \cref{lem:cycle-containers}
  lists, with
  $m_i=|E_i|=O(n\log^2n)$ arcs, and choose $\wt'(e)\in\{1,\dots,2m_i\}$
  uniformly and independently for every $e\in E_i$. Partition the vertices
  into $z=\lceil n^{1/3}\rceil$ groups $Q_1,\dots,Q_z$ of at most
  $\lceil n^{2/3}\rceil$ vertices, let $E_{p,q}$ be the set of arcs of $E_i$ from
  $Q_p$ to $Q_q$, and guess the numbers $g_{p,q}\le|E_{p,q}|$ of arcs of the
  cycle cover from $Q_p$ to $Q_q$, with $\sum_qg_{p,q}=|Q_p|=\sum_qg_{q,p}$
  for every $p\in[z]$; there are $2^{O(n^{2/3}\log n)}$ guesses. For a guess, a
  block $X_{p,q}$ of $\lceil\log\binom{2|E_{p,q}|}{g_{p,q}}\rceil$ Boolean
  variables encodes injectively a set of $g_{p,q}$ pairs of an arc of
  $E_{p,q}$ and a colour. For every group $Q_h$, one constraint on the
  blocks $X_{h,q}$ and $X_{p,h}$, for $p,q\in[z]$, has value $0$ unless they
  encode sets in which every vertex of $Q_h$ is the tail of exactly one pair
  and the head of exactly one pair, both with the same colour, and colour $0$
  if the vertex is $v_0$; then its value is $t$ raised to the sum of
  $(2nm_i+1)\wt(e)+\wt'(e)$ over the encoded arcs $e$ with tail in $Q_h$.
  Over $\mathbb T_{1,D}^{1}$ with $D=(2nm_i+1)(nW+1)$, the partition
  functions of the guesses sum to
  $\sum_Ht^{(2nm_i+1)\wt(H)+\wt'(H)}$ over the Hamiltonian cycles $H$ of
  $(V,E_i)$, where $\wt'(H)=\sum_{e\in E(H)}\wt'(e)\le2nm_i$. As
  $\sum_{p,q}g_{p,q}=n$, an instance has at most
  $z^2+\log\binom{2m_i}n=O(n\log\log n)$ Boolean variables; every block
  lies in at most two scopes, and every scope has $O(n^{2/3}\log n)$
  variables, which is $O(n^{3/4})$. So there is an integer
  $n_{\mathrm v}=O(n\log\log n)$ with $n_{\mathrm v}\ge n$ such that every
  instance has at most $n_{\mathrm v}$ variables and every scope has at
  most $n_{\mathrm v}^{3/4}$ variables. Pad the instance to exactly
  $n_{\mathrm v}$ variables as in the proof of \cref{thm:tsp}. Then
  \cref{cor:large-constraints}, with $A=2$ and $\alpha=1/4$, computes each
  partition function with $2^{O(n\log\log n/\sqrt{\log n})}$ operations, each
  in time $\poly(n,W)$. Over all $E_i$, return the least
  $\lfloor j/(2nm_i+1)\rfloor$ for which the coefficient of $t^j$ is nonzero,
  or $\infty$. As in the proof of \cref{cor:parity-isolation}, a nonzero
  coefficient needs a Hamiltonian cycle of that weight, and the isolation
  lemma~\cite{MulmuleyVaziraniVazirani1987}, applied to the Hamiltonian
  cycles of least weight in an arc set $E_i$ that contains one of them,
  gives probability at least $1/2$: the weights $\wt'$ are drawn from
  $2m_i$ values for each of the $m_i$ arcs.

  For the space bound, compute the coefficient of each $t^j$ separately.
  Let $\beta$ be the least integer with $2^\beta\ge D+2$. Over $\Z[t]$,
  the partition function of a guess has degree less than~$D$, as an
  assignment with a nonzero value encodes $n$ arcs and so has exponent at
  most $(2nm_i+1)nW+2nm_i$. So by
  \cref{lem:space-w} the parity of its coefficient of $t^j$ is obtained
  from its values at the nonzero elements of the field
  $\mathbb G_{2,1,\beta}$, whose elements have $\beta=O(\log(nW+2))$ bits.
  Each value is the partition function of the guess over this field with
  that element in place of~$t$. \Cref{cor:large-constraints} computes it
  in space $\poly(n,\log W)$ (\cref{prop:space}\ref{it:space-ring}), and
  we add up the
  parities over the guesses. This multiplies the running time by a factor
  polynomial in $n$ and~$W$.
\end{proof}

For Hamiltonicity, where all weights are~$0$, the running time
$2^{O(n\log\log n/\sqrt{\log n})}$ of the algorithm of \cref{prop:tsp-randomised} is below
the randomised bound $2^{O_\delta(n/(\log n)^{1/2-\delta})}$ of
Ajaykrishnan, Lokshtanov, Saurabh and
Xue~\cite{AjaykrishnanEtAl2026Hamiltonicity}. Compared with the
deterministic bound $2^{O(n(\log\log n)^2/\sqrt{\log n})}$ of Koana,
Kumabe and Nederlof~\cite{KoanaKumabeNederlof2026}, it has one factor
$\log\log n$ less in the exponent and uses randomisation. A
deterministic algorithm for Hamiltonicity with running time
$2^{O(n\log\log n/\sqrt{\log n})}$ is announced, without proof, in the
concluding section of Ajaykrishnan et al.: it counts the Hamiltonian
cycles of every subgraph of their sparsification by the
bound~\eqref{eq:openai-bound}. This running time also follows from
\cref{lem:cycle-containers} and a second algorithm of
Tulsyan~\cite{Tulsyan2026Repository}, which also rests on results of
the Anthropic ETH preprint and counts the Hamiltonian cycles of an
undirected graph with $n$ vertices and $m$ edges in time
$2^{O(n\log(2+m/n)/\sqrt{\log n})}$: his replacement of every vertex of
a digraph by an undirected path on three vertices, with an edge from the
last vertex of the path of $u$ to the first vertex of the path of~$v$
for every arc $(u,v)$, gives an undirected graph with the same number of
Hamiltonian cycles. Neither algorithm counts the Hamiltonian cycles of
each weight, and Tulsyan's count by weight, recalled before
\cref{prop:linkages}, is for $O(n)$ arcs, so they do not give
\cref{thm:tsp}. The randomised algorithm of
Gajulapalli~\cite{Gajulapalli2026Contraction}, recalled there as well,
applied to the digraphs with the arc sets of
\cref{lem:cycle-containers}, also
gives the running time of \cref{prop:tsp-randomised}, for weights of $O(n^{3/4})$
bits. A deterministic count of
the Hamiltonian cycles of each weight in time
$2^{O(n\log\log n/\sqrt{\log n})}\poly(W)$, for digraphs of out-degree at
most $\lceil(\log n)^4\rceil$, would remove one factor $\log\log n$ from
\cref{thm:tsp}.

\subsection{Quantum circuits with arbitrary gates}\label{sec:circuits}

A quantum circuit on $n$ qubits with $m$ gates is a product
$U=G_m\cdots G_1$ in which every gate $G_j$ is a complex
$2^{k_j}\times2^{k_j}$ matrix acting on $k_j$ of the qubits, extended by the
identity on the others; gates need not be unitary. For $x,y\in\bits^n$ the
\emph{amplitude} $\langle y|U|x\rangle$ is the entry of $U$ in row $y$ and
column~$x$. Gheorghiu and Gupte~\cite{GheorghiuGupte2026} compute it
exactly in time $2^{O(m/\sqrt{\log m})}$ when the gates come from a fixed
finite set with algebraic entries. The next theorem needs no fixed gate
set. Let $\mathbb K\subseteq\mathbb C$ be a number field and
$\vartheta\in\mathbb K$ an algebraic integer with
$\mathbb K=\mathbb Q(\vartheta)$, both fixed, and let $\phi$ be the minimal
polynomial of~$\vartheta$, which is monic with integer coefficients. An
element of $\mathbb K$ is given by its rational coordinates in the basis
$1,\vartheta,\dots,\vartheta^{\deg\phi-1}$, and its \emph{height} is the
largest bit length of a numerator or denominator of these coordinates.
The gates of a circuit are \emph{approximable} if, for every integer
$b'\ge1$, the real and the imaginary part of every entry of every gate can
be approximated within $2^{-b'}$ in time $\poly(b')$.

\begin{theorem}[quantum circuits with arbitrary gates]\label{thm:circuits}
  Let $U=G_m\cdots G_1$ be a circuit on $n$ qubits with $m\ge1$ gates,
  each acting on at most $k$ qubits, for an integer $k\ge1$, and let
  $x,y\in\bits^n$. The
  amplitude $\langle y|U|x\rangle$ can be computed deterministically
  \begin{enumerate}[label=(\alph*)]
    \item\label{it:circ-exact} exactly, if all entries of the gates lie
      in $\mathbb K$ and have height at most an integer $b\ge1$, in time
      $2^{O_{\mathbb K,\vartheta}(km/\sqrt{\log(2+m)})}\poly(n,b)$, and
    \item\label{it:circ-approx} within $\varepsilon$, for every
      $\varepsilon\in(0,1)$, if the gates are approximable and have
      operator norm at most~$1$, in time
      $2^{O(km/\sqrt{\log(2+m)})}\poly(n,\log(1/\varepsilon))$.
  \end{enumerate}
\end{theorem}

\begin{proof}
  \ref{it:circ-exact} As $\phi$ is monic with integer coefficients,
  $\Z[\vartheta]\cong\Z[t]/(\phi)$ has the
  basis $1,\vartheta,\dots,\vartheta^{\deg\phi-1}$ as a $\Z$-module. Let $q_j$ be the
  least common multiple of the denominators of the coordinates of the
  entries of $G_j$; it has at most $4^kb\deg\phi$ bits, and $q_jG_j$ has entries in
  $\Z[\vartheta]$ with coordinates of $O(4^kb)$ bits. Qubits on which no gate
  acts contribute the factor $1$ if $x$ and $y$ agree on them and $0$
  otherwise, so we may assume that every qubit is acted on and $n\le km$.
  The gates acting on a qubit cut its wire into segments; we take one
  variable with domain $\bits$ for each segment, one constraint for each
  gate~$G_j$, on the segments that enter and leave it, whose value is the
  corresponding entry of $q_jG_j$, and for each qubit $i$ one constraint
  on its first segment with value $[\,\cdot=x_i]$ and one on its last
  segment with value $[\,\cdot=y_i]$. Every segment lies in exactly two
  scopes, so the instance is read-twice; it has $w(X)\le2km$ and constraint
  widths at most $2k$, and its partition function is
  $P=q_1\cdots q_m\langle y|U|x\rangle$, the sum over the paths of the
  products of the entries of the $q_jG_j$. Each such product has
  coordinates of absolute value $2^{O(4^kbm)}$, with a constant that
  depends on $\phi$, and there are at most $2^{2km}$ paths, so the
  coordinates of $P$ are integers of absolute value less than $2^{N-1}$ for
  some $N=O(4^kbm+km)$. Reduction
  modulo $2^N$ is a ring homomorphism from $\Z[t]/(\phi)$ onto
  $(\Z/2^N\Z)[t]/(\phi)$ that acts on the coordinates, so \cref{cor:small-width}\ref{it:sw-tensor}
  over $(\Z/2^N\Z)[t]/(\phi)$ gives the coordinates of $P$ modulo $2^N$,
  hence the coordinates themselves, with
  $2^{O(km/\sqrt{\log(2+m)})}$ operations; a ring operation and the
  evaluation of a constraint function take time $\poly(4^k,b,m)$, so
  \cref{rem:cost} gives the running time, as
  $\poly(4^k,m)=2^{O(km/\sqrt{\log(2+m)})}$. Dividing by $q_1\cdots q_m$
  gives $\langle y|U|x\rangle$.

  \ref{it:circ-approx} Let $b=\lceil\log(m/\varepsilon)\rceil+k+3$. Rounding approximations
  within $2^{-b-1}$ gives matrices $\tilde G_j$ whose entries have real and
  imaginary parts that are multiples of $2^{-b}$ and within $2^{-b}$ of
  those of~$G_j$. The operator norm of $E_j=\tilde G_j-G_j$ is at
  most its Frobenius norm, which is at most
  $\delta=2^{k+1-b}\le\varepsilon/(4m)$, so $\|\tilde G_j\|\le1+\delta$. With
  $\tilde U=\tilde G_m\cdots\tilde G_1$,
  \[
    \tilde U-U=\sum_{j=1}^m\tilde G_m\cdots\tilde G_{j+1}\,E_j\,G_{j-1}\cdots G_1,
  \]
  so, using $\|G_j\|\le1$ and $m\delta\le1$,
  \[
    \|\tilde U-U\|\le\sum_{j=1}^m(1+\delta)^{m-j}\delta\le(1+\delta)^m-1\le2m\delta\le\frac\varepsilon2.
  \]
  The entries of the $\tilde G_j$ lie in the field
  $\mathbb Q(i)$ with $\vartheta=i$ and have height at most
  $b+O(1)=O(k+\log(m/\varepsilon))$, so~\ref{it:circ-exact} computes
  $\langle y|\tilde U|x\rangle$ exactly in the stated time; the $m4^k$
  calls for the approximations and the rounding take time
  $m4^k\poly(k,\log(m/\varepsilon))$, which this bound absorbs, and
  $|\langle y|\tilde U|x\rangle-\langle y|U|x\rangle|\le\|\tilde U-U\|<\varepsilon$.
\end{proof}

By \cref{prop:space}, the algorithm of part~\ref{it:circ-exact} uses space
$\poly(n,m,4^k,b)$, and that of part~\ref{it:circ-approx} uses space
$\poly(n,m,4^k,\log(1/\varepsilon))$ in addition to that of the
approximations. For a fixed finite set of gates, part~\ref{it:circ-exact}
is the bound of Gheorghiu and Gupte, who also sample from the output
distribution, and Tulsyan~\cite{Tulsyan2026Amplitudes} and Meichanetzidis
et al.~\cite{MeichanetzidisEtAl2026} compute amplitudes for fixed gate
sets, including Clifford+T: Tulsyan exactly in time
$2^{O(m/\sqrt{\log m})}$ for $m$ two-qubit gates, from results of the
Anthropic ETH preprint, and Meichanetzidis et al.\ in time subexponential
in $n$ when $m=o(n\sqrt{\log n})$, through algorithms for
\#\textsc{3-SAT}; part~\ref{it:circ-exact} contains these fixed gate
sets. The precision $N$ in the proof of
part~\ref{it:circ-exact} is of order $4^kbm$. For fixed $k$ and heights
$b=O(1)$ it is within the cap of the bound~\eqref{eq:openai-bound}, which
then also gives part~\ref{it:circ-exact}, with the entries read as
polynomials in $t$ over $(\Z/2^N\Z)[t]/(t^{m(\deg\phi-1)+1})$ and a
reduction modulo $\phi$ at the end. For larger heights, also with the
rings of Wu and Wang~\cite{WuWang2026}, its parameter $n_{\mathrm w}$ must
be of order $bm$, and its exponent of order $bm/\sqrt{\log(bm)}$, which
in part~\ref{it:circ-approx}, where $b$ is of order $\log(m/\varepsilon)$,
is of order $m\sqrt{\log m}$ for $\varepsilon=1/\poly(m)$. The bound of
Gheorghiu and Gupte does not give part~\ref{it:circ-approx}: a fixed
finite set of gates approximates most single-qubit gates within
$\varepsilon/m$ only with $\Omega(\log(m/\varepsilon))$ gates, as the
$\delta$-balls in $\mathrm{SU}(2)$ have volume $\Theta(\delta^3)$, and
$O(\log(m/\varepsilon))$ gates of Clifford+T suffice for rotations about
one axis~\cite{RossSelinger2016}; the compiled circuit has
$\Theta(m\log(m/\varepsilon))$ gates, for which the bound of Gheorghiu and
Gupte is $2^{O(m\sqrt{\log m})}$ when $\varepsilon=1/\poly(m)$.
Part~\ref{it:circ-approx} applies, for example, to circuits with random
single-qubit gates and to circuits with gates whose angles are set by
calibration. For circuits on qudits of dimension $d$,
the same proof with one variable of domain $[d]$ for each wire segment
gives the bounds of \cref{thm:circuits} with $km$ replaced by $km\log d$,
as \cref{cor:small-width}\ref{it:sw-tensor} has no factor exponential in the constraint widths. For noisy circuits whose gates are
trace-preserving channels $\rho\mapsto\sum_{l=1}^{h}A_{j,l}\,\rho\,A_{j,l}^\dagger$, with at
most $h$ Kraus operators on at most $k$ qubits, each of operator norm at
most~$1$ as $\sum_lA_{j,l}^\dagger A_{j,l}$ is the identity, the probability
$\langle y|\rho_{\mathrm{out}}|y\rangle$ of the output $y$ on input
$|x\rangle\langle x|$ is the partition function of the read-twice instance
with two variables for each wire segment, one for each side of $\rho$, and
one constraint of width at most $4k$ for each channel, whose values are the
entries $\sum_lA_{j,l}(u,v)\overline{A_{j,l}(u',v')}$, where $A(u,v)$ is the entry of a matrix $A$ in row $u$ and column~$v$; rounding the entries
of the Kraus operators to $O(k+\log(mh/\varepsilon))$ bits changes each
channel by at most $\varepsilon/(2m)$ in the induced trace norm, so this
probability is computed within $\varepsilon$ in time
$2^{O(km/\sqrt{\log(2+m)})}\poly(n,h,\log(1/\varepsilon))$.

\section{Further consequences}\label{sec:further-algorithms}

\begin{table}[tp]
  \footnotesize\setlength{\tabcolsep}{4pt}
  \caption{Further consequences of the toolkit, with the statements and
    the encodings that give them, and other papers on the same
  problems.}\label{tab:further}
  \begin{tabular}{@{}>{\raggedright\arraybackslash}p{0.23\textwidth}>{\raggedright\arraybackslash}p{0.17\textwidth}>{\raggedright\arraybackslash}p{0.33\textwidth}>{\raggedright\arraybackslash}p{0.215\textwidth}@{}}
    \toprule
    problem; parameter & time & via & other work\\
    \midrule
    \textsc{Vertex Cover} with positive integer vertex weights, decision; weight $h$ of the cover
    & $2^{O(h\log\log h/\sqrt{\log h})}$
    & the half-integral optimum of the linear program leaves at most $2h$
    vertices~\cite{NemhauserTrotter1975}, with weights capped at $h+1$;
    then the row (K) of \cref{tab:weighted}
    & \cite{Sukruth2026Parameterized}, unweighted\\
    \textsc{Independent Set} of size at least $h$, \textsc{Dominating Set}
    of size at most $h$, and the number of dominating sets of each size at
    most $h$, maximum degree $\Delta$; $h$
    & $2^{O(h/\sqrt{\log h})}$
    & we may assume $n\le(\Delta+1)h$, as otherwise a greedy independent set
    has size $h$ and no dominating set has size at most $h$; the clauses
    have $O(n)$ literal occurrences, so the sparse bound for the rows (K)
    and (S) of \cref{tab:weighted} applies, with an indeterminate for the
    size
    & \cite{Sukruth2026Parameterized}, the same bound\\
    CSP with $n$ Boolean variables, scopes of size at most $n^{9/10}$ and
    total size $O(n)$, constraints given by circuits, counting; $n$
    & $2^{O(n/\sqrt{\log n})}$
    & \cref{cor:large-constraints} with $\alpha=1/10$ over $\Z/2^{n+1}\Z$
    & \cite{StrassleSubercaseaux2026}, counting, the same bound, giving
    $\mathrm{NTIME}[t]\subseteq\mathrm{DTIME}[2^{O(t/\sqrt{\log t})}]$\\
    \textsc{Connected Dominating Set}, \textsc{Connected Vertex Cover},
    \textsc{Node-Weighted Steiner Tree} with vertex weights, randomised with
    one-sided error, nonempty solutions; vertices $n$
    & $2^{O(n\log\log n/\sqrt{\log n})}$; $2^{O(n/\sqrt{\log n})}$ for $O(n)$ edges
    & for each vertex $v_0$, the formula of~\cite{KunduEtAl2026} without
    counters and with the clause $x_{v_0}$, in which $X\ni v_0$ has an odd number
    of extensions exactly when $X$ is a solution; then
    \cref{cor:parity-isolation} with $k=4$
    & \cite{KunduEtAl2026}, unweighted, randomised,
    $2^{O(n(\log\log n)^3/\sqrt{\log n})}$; \cite{PrincipalIdeal2026CDS},
    \textsc{Connected Dominating Set}, randomised,
    $2^{O(n(\log\log n)^2/\sqrt{\log n})}$; \cite{HajiaghayiMittal2026},
    deterministic, $2^{O(n(\log\log n)^3/\sqrt{\log n})}$ in polynomial
    space, and $2^{O(n\log\log n/\sqrt{\log n})}$ for \textsc{Node-Weighted
    Steiner Tree} with weights of $n^{1-\delta}$ bits\\
    number of list edge colourings, lists $\mathcal L_e$; $\ell^\ast=\sum_e|\mathcal L_e|$
    & $2^{O(\ell^\ast/\sqrt{\log\ell^\ast})}$
    & Boolean $x_{e,c}$ for $c\in\mathcal L_e$, ``exactly one'' at every edge
    and ``at most one'' at every vertex and colour;
    \cref{rem:bond-two} and \cref{cor:small-width}\ref{it:sw-structured}
    & \cite{Zamir2026EdgeColouring}, decision with any lists,
    deterministic, in time $2^{O(m\log\log m/(\log m)^{1/4})}$ and
    polynomial space for $m\le\ell^\ast$ edges, by a reduction to the
    \textsc{$k$-Set Cover} algorithm of~\cite{KoanaKumabeNederlof2026}
    with $k=3$; list total colourings in time
    $2^{O(m\log\log m/(\log m)^{1/6})}$\\
    least total cost $\sum_e\mathrm{cost}(e,c_e)$ of a proper list edge
    colouring $(c_e)_e$ of a loopless multigraph, costs in $\{0,\dots,W\}$,
    such as \textsc{Minimum Sum Edge Colouring} (lists $[2\Delta(G)-1]$ for
    the maximum degree $\Delta(G)$ of the multigraph, cost $c$); edges $m$
    & $2^{O(\frac{m\log\log m}{(\log m)^{1/4}})}$ times $\poly(m,W)$,
    deterministic, space $\poly(m,\log W)$
    & Zamir's reduction~\cite{Zamir2026EdgeColouring} to
    \textsc{$k$-Set Cover} with $k=3$, for each of his hash functions,
    with weight $M+\mathrm{cost}(e,c)$ on the set of edge $e$ and colour
    $c$, weight $M$ on every other set, and $M=mW+1$, so that a cover of
    least weight has least size; then \cref{thm:setcover}, and the least
    value over the hash functions
    & \cite{Zamir2026EdgeColouring}, decision, same time\\
    \bottomrule
  \end{tabular}
\end{table}

Each row of \cref{tab:further} names the statements of the toolkit and,
in its third column, the encoding that give its bound. The last column
names other papers that derive algorithms for these problems from the
running times stated in the preprints, by encodings into CNF formulas or by
reductions to the networks of the Anthropic ETH preprint. The bounds hold
up to a factor polynomial in the size of the input, and in $W$ for integer
weights in $\{0,\dots,W\}$; in the row with maximum degree~$\Delta$, the
constant depends on~$\Delta$.

The cited papers encode into CNF formulas and count with circuits for
sizes and weights (Tseitin encodings of adders and comparators), or, in
the case of Strassle and Subercaseaux, into the Boolean tensor networks
of~\eqref{eq:openai-bound}. Given the toolkit, every
row has a shorter proof than in the cited papers, except the least total
cost of a list edge colouring, which uses the reduction of Zamir with
\cref{thm:setcover} in place of the set cover algorithm that he cites. We
compare row by row.
\textsc{Vertex Cover} is more general: Sukruth~\cite{Sukruth2026Parameterized}
proves the same bound for the unweighted problem, by the same kernel of
Nemhauser and Trotter and a counter circuit for the size. For
\textsc{Independent Set} and \textsc{Dominating Set} of bounded degree the
result is the same as Sukruth's, including the number of dominating sets
of each size, and the derivation differs only in that it needs no counter
circuit. For CSPs with constraints given by circuits the row is the count
of Strassle and Subercaseaux~\cite{StrassleSubercaseaux2026}, and
\cref{cor:large-constraints} is more general: it allows values in any
commutative ring and scopes of size up to $n^{1-\alpha}$ for every
$\alpha>0$, where theirs are Boolean and of size at most $n^{9/10}$. Its
proof is one application of
\cref{thm:rcsp-sqrt}, without their splitting of variables of high
degree into chains of equality tensors. For \textsc{Connected Dominating
Set} and \textsc{Connected Vertex Cover} with vertex weights polynomial
in~$n$, the exponent is smaller than in the other work: by a factor
$(\log\log n)^2$ than for the unweighted algorithms of Kundu, Panolan,
Saurabh, Xue and Zehavi~\cite{KunduEtAl2026}, whose counter for the
random isolation weights takes $O(n\log\log n)$ variables, and by a
factor $\log\log n$ than for the algorithm
of~\cite{PrincipalIdeal2026CDS} for unweighted \textsc{Connected
Dominating Set},
which uses the interpolation route of the OpenAI ETH preprint; the
deterministic algorithms of Hajiaghayi and
Mittal~\cite{HajiaghayiMittal2026} have the larger exponent, but they use
polynomial space and allow weights of $n/(\log n)^{O(1)}$ bits. For
\textsc{Node-Weighted Steiner Tree} their deterministic algorithm, with the
same exponent and weights of $n^{1-\delta}$ bits for every constant
$\delta>0$, is at least as good as the row. New is the count of list edge
colourings, which Zamir~\cite{Zamir2026EdgeColouring} decides; for lists
with $\ell^\ast=O(m)$ it also decides faster than his algorithm. The least
total cost of a list edge colouring is more general than Zamir's
decision, in the same running time.

\section{Related work}\label{sec:related}

\paragraph{Ring CSPs before the preprints.}
Scott and Sorkin~\cite{ScottSorkin2009}, who call $f_c$ a score function,
consider scopes of at most two variables over a common domain with $d$
elements. With $m$ constraints on two variables they compute the partition
function with $O^*(d^{19m/100})$ ring operations in polynomial space and
$O^*(d^{(13/75+o(1))m})$ by dynamic programming, where $O^*$ hides a
polynomial factor; Gaspers and Sorkin~\cite{GaspersSorkin2017} lowered the
first exponent to $(9/50+o(1))m$, and Gaspers~\cite{Gaspers2026Pathwidth}
to $(0.17587+o(1))m$ in polynomial space and $(7/48+o(1))m$ by dynamic
programming. These bounds, and those for the contraction of tensor
networks~\cite{MarkovShi2008}, are exponential in a treewidth, which is
linear in $m$ for expanders of bounded degree. For bounded constraint width,
\cref{cor:small-width}\ref{it:sw-bounded} replaces the constants in their exponents by
$O(1/\sqrt{\log(2+m)})$, and \cref{cor:genfun} does so for polynomially
bounded Polynomial CSPs~\cite{ScottSorkin2009}, asymptotically only.
Merging (\cref{sec:operations}) generalises the Type~2 reduction of Scott
and Sorkin, which sums out a variable in two binary constraints, to
classes of constraints of any arity.

\paragraph{The preprints.}
Special cases of \cref{thm:rcsp,thm:rcsp-sqrt} are in both preprints. The
Anthropic ETH preprint~\cite{Claude2026ETH} evaluates networks with integer
tables. The OpenAI ETH preprint~\cite{OpenAI2026ETH} contracts Boolean
tensor networks, which are read-twice instances (\cref{sec:read-twice})
with Boolean variables, the \emph{wires}: for a constant $C>0$, a bipartite
network with at most $Cn_{\mathrm w}$ wires, at most
$\lceil n_{\mathrm w}^{9/10}\rceil$ wires at each tensor and entries in
$(\Z/2^\nu\Z)[t]/(t^{D+1})$ with $\nu,D+1\le Cn_{\mathrm w}$, whose
description has length $|I|$, and with conditions on the number of
tensors and on the time to compute an entry, is contracted
deterministically in space $(n_{\mathrm w}+|I|)^{O(1)}$ and with
\begin{equation}\label{eq:openai-bound}
  (n_{\mathrm w}+|I|)^{O(1)}\,2^{O(n_{\mathrm w}/\sqrt{\log n_{\mathrm w}})}\quad\text{bit operations.}
\end{equation}
Our statements have four advantages. First, \cref{thm:rcsp} is one
statement for every commutative ring, all finite domains and all arities,
with the dependence on the largest constraint width isolated in the factor
$C_\varepsilon^{\,B}$, and its proof is short; \cref{thm:rcsp-sqrt} has the
same generality and matches the running times of the preprints for their
special cases: the bound for $k$-CNF formulas of the Anthropic ETH preprint
and, through \cref{cor:small-width}\ref{it:sw-tensor} and \cref{rem:cost},
the bound~\eqref{eq:openai-bound}. Second, our algorithms use no division
(\cref{sec:model}), whereas the contraction
behind~\eqref{eq:openai-bound} divides by units and by powers of~$2$ in an
extension of the integers localised at~$2$, the bound in operations of the OpenAI ETH
preprint over commutative $\mathbb Q$-algebras interpolates with rational
numbers, and the Anthropic ETH preprint divides by integers
(\cref{sec:pieces}). This gives the identities of \cref{thm:sum-squares}
over every commutative ring, the circuits over $\Z$ of
\cref{cor:arith-circuits}, and algorithms over $\Z/q^\nu\Z$ for every
prime~$q$ and over the Galois rings of \cref{lem:space-w}; for partition
functions that are integers, such as counts, it is not new in substance.
Third, the precision $\nu$ and the degree $D$ are not capped; they enter
only the time of a ring operation (\cref{lem:recovery}). \Cref{thm:tsp}
uses a degree that is $n$ times the largest arc weight, and
\cref{thm:circuits} a precision that grows with the heights of the
entries of the gates (\cref{sec:colour-tour,sec:circuits}); Wu and
Wang~\cite{WuWang2026} lift the cap on the degree and keep the cap on the
precision (see below). Fourth, domains are arbitrary finite sets and widths
are real numbers, so reductions need no Boolean encoding of the domains
and no rounding of widths (\cref{cor:chromatic,def:profile-network}).

Besides these bounds, the OpenAI ETH preprint counts the satisfying
assignments of a $k$-CNF formula on $n$ variables in time
$2^{O_k(n\log\log n/\sqrt{\log n})}$, as the Anthropic ETH preprint does,
and the solutions of Boolean CSPs of
bounded arity, independent sets, proper colourings and perfect matchings,
and approximates \textnormal{\textsc{Max-$k$-SAT}} within $\varepsilon m$;
so \cref{cor:main}, the Boolean case of the bound for CSPs in
\cref{sec:sat}, and the counts of independent sets and of proper
colourings are known with explicit running times. Neither preprint nor a
follow-up known to us states a result over an arbitrary commutative ring
(Bhattacharjee~\cite{Bhattacharjee2026Weighted} works over commutative
$\mathbb Q$-algebras), and neither preprint states a bound on arithmetic
circuits. As they stand, the proofs of the OpenAI ETH preprint do not give
circuits over~$\Z$ as in \cref{cor:arith-circuits}: besides the divisions
above, the contraction behind~\eqref{eq:openai-bound} discards the terms
whose coefficients are divisible by a power of~$2$ fixed in advance, which
is what keeps their number small.

\paragraph{Write-ups of the refutation.}
Several write-ups have appeared, along the OpenAI
route~\cite{ODonnell2026ETHExposition,Kintali2026ETH,Kominers2026Separation,Lokshtanov2026Exposition}
and along the Anthropic
route~\cite{Zhuang2026Uncrossing,Nederlof2026Exposition,Porat2026Digesting},
and Mazor and Pass~\cite{MazorPass2026} give an elementary refutation by a
different technique; some of them are collected in the community
repository maintained by Impagliazzo, Paturi and
Williams~\cite{ETHRepository2026}. The two write-ups closest to ours
differ as follows: Nederlof~\cite{Nederlof2026Exposition} counts over
$\Z/q\Z$ for instances already in normal form and refutes \#ETH through
independent sets of graphs of maximum degree three, and
Zhuang~\cite{Zhuang2026Uncrossing} decides \SAT{} with a potential
argument in place of the grouping, whereas we count over every
commutative ring, for instances with arbitrary finite domains and
constraints of any width.

\paragraph{Precedents of the crossing lemma.}
Decompositions of the function $T$ of \cref{sec:crossing} into functions of
rank one across the row cut or the column cut were studied before, as the
Anthropic ETH preprint discusses~\cite{Claude2026ETH}. Let $N=2^\lambda$.
Naslund~\cite{Naslund2020} asks whether the least number of such functions
over a field is at least $N^{1+c}$ for some $c>0$; by Hrube\v{s},
Wigderson and Yehudayoff~\cite{HrubesWigdersonYehudayoff2011}, such a bound
would imply exponential lower bounds for non-commutative arithmetic
circuits. \Cref{lem:crossing} uses $2\cdot12^{\lambda/2}<2N^{1.8}$
functions, but in two pieces with integer values and decompositions
computed in polynomial time, as \cref{lem:amplify} needs.
\Cref{thm:sum-squares} uses fewer, and \cref{rem:sum-squares} compares
its bound and its sum-of-squares identities with those of
Hrube\v{s}~\cite{Hrubes2024} and of
Siemaszko~\cite{Zenodo24024689}. Curticapean and
Xia~\cite{CurticapeanXia2015} write the crossing of two bundles of edges as
a linear combination of four planar gadgets, to count perfect matchings in
graphs of bounded genus.

\paragraph{Uses of the preprints.}
Besides those in \cref{sec:weighted-problems,sec:colour-tour} and
\cref{tab:further}, the running times of the preprints give algorithms for
\textsc{Cluster Editing}~\cite{FirbasSorge2026}, for counting feedback
vertex sets of each size~\cite{WuWang2026FVS}, for vertex deletion to
$\mathcal H$-free forests, \textsc{Co-Path Packing} and \textsc{Co-Path
Set}~\cite{Tsur2026}, for \textsc{$d$-Set Packing} and \textsc{Edge
Dominating Set}~\cite{KunduPanolanSaurabhZehavi2026Packing}, and for
Hamiltonian cycles in sparse graphs and Eulerian circuits in graphs of
bounded degree~\cite{Tulsyan2026Hamiltonian,Tulsyan2026Eulerian}, and
for the honest prover of the sum-check protocol for
\#\textsc{3-SAT}~\cite{GoenkaJhanwar2026}.
The algorithms of Ajaykrishnan, Lokshtanov, Saurabh and
Xue~\cite{AjaykrishnanEtAl2026Paths} for \textsc{$k$-Path} and
\textsc{Long Cycle} in undirected graphs run in randomised time
$2^{O(k\log\log k/(\log k)^{1/4})}n^{O(1)}$. Of the preprints they use
only the bound~\eqref{eq:openai-bound} over~$\mathbb F_2$, that is, with
$\nu=1$ and $D=0$, which is also the special
case of \cref{cor:small-width}\ref{it:sw-tensor} with $B\le n_{\mathrm w}^{9/10}$ and
$w(X)=O(n_{\mathrm w})$.

\paragraph{Weights in the preprints and their follow-ups.}
The final results of both preprints concern unweighted problems. Weights
are admitted by intermediate statements: the OpenAI ETH
preprint~\cite{OpenAI2026ETH} sums products of factors with values in any
commutative $\mathbb Q$-algebra, counting operations, given a design, and
its bound~\eqref{eq:openai-bound} admits additive costs whose sum is at
most its cap on the degree; the Anthropic ETH
preprint~\cite{Claude2026ETH} evaluates networks with integer tables of
$b_0$ bits with a number of operations polynomial in $b_0$, but builds
networks only from CNF formulas. Neither preprint carries a weighted
instance through its reductions. In an encoding into a formula, as by
Kundu, Panolan, Saurabh, Xue and Zehavi~\cite{KunduEtAl2026}, a constraint
$\sum_i\wt_ix_i\le b$ on $a$ variables needs $O(a\log(W+2))$ further
variables, so a bound $2^{O(n/\sqrt{\log n})}$ gives $2^{o(a)}$ only if
$\log W=o(\sqrt{\log a})$; \cref{cor:linear-constraints} needs no such
variables. Jabal Ameli, Mohrin, Nederlof and
Wang~\cite{JabalAmeliEtAl2026TSP} reduce the least weight of a
satisfying assignment of a sparse Boolean CSP on $n$ variables, for
variable weights given in binary, to unweighted satisfiability, with a
randomised algorithm whose running time is $2^{O(n\log\log
n/(\log n)^{1/18})}$ times a polynomial in $\log(W+2)$; our results with
costs are polynomial in $W$, with exponents of order $n/\sqrt{\log n}$
up to factors $\log\log n$. Wu and Wang~\cite{WuWang2026} extend the contraction theorem of
the OpenAI ETH preprint to the rings $(\Z/2^\nu\Z)[t]/(\phi)$ with
$\nu=O(n_{\mathrm w})$, for a monic polynomial $\phi$ that is irreducible
modulo~$2$ and of degree $O(\log(n_{\mathrm w}+|I|))$, where $|I|$ is
the length of the description. Such a ring contains $2^{\deg\phi}$ elements
whose pairwise differences are units, as they note. Hence a generating
function of degree less than $2^{\deg\phi}$ in an indeterminate is
recovered by interpolation from its values at these elements, each computed
by one contraction, which allows costs polynomial in the length
of the input; the cap on the precision remains. Bhattacharjee~\cite{Bhattacharjee2026Weighted} computes,
deterministically and in polynomial space, sums of at most $cn$ local
factors of bounded scope with values in any commutative $\mathbb
Q$-algebra with $2^{O(n(\log\log n)^2/\sqrt{\log n})}$ operations, and
integer weights in $\{0,\dots,W\}$ at a factor $\poly(n,W)$; this gives the
rows (G) of \cref{tab:weighted} for \textsc{Max-Cut}, \textsc{Max-$k$-SAT}
and bisections when $m=O(n)$, and the weighted independence polynomial of
every graph in time $2^{O(n(\log\log n)^2/(\log n)^{1/4})}\poly(W)$, while
$k$-CNF formulas with more clauses are only decided. What
\cref{cor:costs,thm:weighted-rate} add is the dense case in general form: a
$k$-CNF formula with any number of clauses, or few long ones, together with
ring-valued constraints of linear total width, which includes weights of
$o(n)$ bits. For instance, \cref{thm:weighted-rate} computes the weighted
independence polynomial of every graph in time
$2^{O(n\log\log n/\sqrt{\log n})}\poly(W)$.

\section{Conclusion}\label{sec:conclusion}

The bound of \cref{thm:rcsp} is in terms of the total width $L$, not of
$w(X)$, so it does not improve on brute force if every variable lies in
many scopes, as in an Ising model on a dense graph. Sparsification removes
this restriction for clauses of bounded width, of which there may be
arbitrarily many (\cref{cor:main,cor:weighted}), because a clause excludes
assignments. A constraint function without zeros, such as the edge
constraints of \textsc{Max-Cut}, excludes none, and we know of no such
reduction for constraint functions with arbitrary values in a ring; this
is why the rows (G) of \cref{tab:weighted} are parameterised by the number
of constraints. Is time $2^{o(w(X))}\poly(L)$ enough for instances with
scopes and domains of bounded size? For the instances of
\cref{tab:weighted} that count the cuts of each size, such an algorithm
would solve \textnormal{\textsc{Max-Cut}} on graphs with $n$ vertices and
any number of edges in time $2^{o(n)}$; the best bounds known to us are
$2^{(\omega/3-c)n+o(n)}$ for a constant
$c>0$~\cite{Williams2005,VassilevskaWilliamsZamir2026}, where $\omega$ is
the exponent of matrix multiplication, which is
$9/4$~\cite{OpenAI2026MatMulUpper,OpenAI2026MatMulExact}; this is
$2^{(3/4-c)n+o(n)}$,
and $O(1.994^n)$ in polynomial space~\cite{JabalAmeliMohrinNederlof2026}.
For bisections, the parameterisation by the number of constraints is
necessary unless \textsc{Max-Cut} on graphs with $n$ vertices can be
solved in time $2^{o(n)}$: add $n$ isolated vertices to a graph $G$ on $n$
vertices, and let $H$ be the complement of the result $G'$; a maximum cut
of $G$ extends to a maximum bisection of $G'$, and
$|E_H(A,B)|=n^2-|E_{G'}(A,B)|$ for every partition of the $2n$ vertices
into two sets $A,B$ of size $n$, so the maximum bisections of $G'$ are
the minimum bisections of~$H$.

The bounds of \cref{tab:weighted} stay subexponential in their parameter
$p$ for costs of value $2^{o(p)}$. For costs of value $2^{\Theta(p)}$ the
generating function may have $2^{\Theta(p)}$ coefficients, and counting
the solutions of each cost, for $p=n$, includes counting the solutions of
\textsc{Subset Sum} with $n$ numbers, as the independent sets of each
weight of a graph with $n$ vertices and no edges. Meet in the middle
counts these in time $2^{n/2}\poly(n)$~\cite{HorowitzSahni1974}, and the
fastest known algorithm that decides \textsc{Subset Sum} is randomised and
takes time $O(2^{0.49n})$~\cite{OpenAI2026SubsetSum}; see
also~\cite{YeLi2026SubsetSum}, and~\cite{Jain2026SubsetSumDerand} for
deterministic algorithms in time $2^{(1/2-c)n}$ for a small constant
$c>0$. The bound on the number of long sets in \cref{tab:weighted} can be
removed only together with a running time $2^{o(n)}$ for \textsc{CNF-SAT}
on $n$ variables with clauses of unbounded width, which is
\textsc{Hitting Set} on the $2n$ literals with the clauses and the pairs
$\{x,\neg x\}$ as sets and a solution of size $n$. For \textsc{Set Cover}
on a universe $U$ with $m$ sets of any size, Koana and
Kumabe~\cite{KoanaKumabe2026} show that time $2^{o(|U|)}(|U|+m)^{O(1)}$
is possible if and only if $\mathrm{FPT}=\mathrm{W[1]}$.

How small can the constant $C_\varepsilon$ of \cref{thm:rcsp} be?
\Cref{rem:necessary} gives the bounds that we know; with them, the results
say nothing about instances of practical size. \Cref{lem:pieces,thm:rcsp-sqrt} carry the
decomposition of Appendix~B of the Anthropic ETH preprint, with ratio
$1/\sqrt2$, over to Ring CSPs. Is there a version of \cref{lem:pieces} in
which $c^\rowo_\theta+c^\colo_\theta$ is at most $a\lambda$ up to
lower-order terms, for a constant $a<2\sqrt2$? It would improve the running
time of \cref{thm:rcsp-sqrt}.

\paragraph{Practicality.}
Our algorithms are galactic. For example, the numbers $\hat e_j$
of~\eqref{eq:sqrt-params} satisfy $3\hat e_j\ge1.2$ for $j\le1$, so the
running time that we prove for its algorithm is below the running time $2^L$
of brute force only if $L/B\ge\hat K_2^{\,9}\ge2^{1674}$, while a computer
with the mass of the Milky Way~\cite{WatkinsEtAl2019}, running since the Big
Bang at the largest number of operations per second that quantum mechanics
allows~\cite{MargolusLevitin1998,Lloyd2000}, would have performed fewer than
$2^{370}$ operations. So these results should not stall research on
exponential-time algorithms for these problems: algorithms that are faster
than brute force on instances of practical size remain as relevant as
before, and we welcome such research.

\paragraph{AI statement.}
This manuscript was prepared with the assistance of Anthropic's Claude (Opus 5.5, Sonnet 5.5, Haiku 5.5, and Fable 5.2), starting from interactions to understand the proofs of the Anthropic and OpenAI ETH preprints \cite{Claude2026ETH,OpenAI2026ETH}. The author proposed the formulation as a Ring CSP and led the remaining research and the organisation of the manuscript, which Claude mainly carried out under the author's advice, direction and supervision.

\appendix
\crefalias{section}{appendix}
\makeatletter
\let\gOldSeccntformat\@seccntformat
\def\gAppendix@section{}
\renewcommand\@seccntformat[1]{%
\ifcsname gAppendix@#1\endcsname Appendix~\fi\gOldSeccntformat{#1}}
\makeatother

\section{Space}\label{sec:space}

Over an arbitrary ring, an element of the ring counts as one unit of space.
Over a ring whose elements are written in bits it counts with its bit
length: $\nu$ for $\Z/2^\nu\Z$, $\nu(D+1)^s$ for the truncated polynomial
ring $\mathbb T_{\nu,D}^{s}$ and $\beta\nu\lceil\log q\rceil$ for the ring
$\mathbb G_{q,\nu,\beta}$ of \cref{sec:costs}, and $N\deg\phi$ for the
ring $(\Z/2^N\Z)[t]/(\phi)$ in the proof of \cref{thm:circuits}. The input, the output
and the evaluations of constraint functions are not counted. Computing the
coefficients one at a time is defined after \cref{lem:space-w}, and the
extension of \cref{cor:main} to CSPs is that of \cref{sec:sat}.

\begin{proposition}[space]\label{prop:space}
  \begin{enumerate}[label=(\alph*)]
    \item\label{it:space-ring} The following algorithms use space
      polynomial in the input size and in the bit length of an element of
      the ring over which they compute: those of \cref{thm:rcsp} for fixed
      $\varepsilon$, of \cref{prop:rcsp-rate}, of \cref{cor:main} and its
      extension to CSPs, of \cref{cor:rates}, of every row of
      \cref{tab:toolkit}, of the rows (G), (K) and (S) of
      \cref{tab:weighted} and of every row of \cref{tab:further} but the
      last.
    \item\label{it:space-costs} Computing the coefficients one at a time,
      the algorithms of
      \cref{cor:genfun}\ref{it:genfun-costs}, of
      \cref{cor:linear-constraints,cor:parity-isolation}, of the rows (G),
      (K) and (S) of \cref{tab:weighted} and of every row of
      \cref{tab:further} but the last meet their time bounds in space
      polynomial in the input size and in $\log W$, and that of
      \cref{cor:value} in space polynomial in the input size; those of
      \cref{cor:genfun}\ref{it:genfun-poly} and \cref{cor:costs} do so in
      space polynomial in the input size, $s$ and~$W$.
  \end{enumerate}
\end{proposition}

\begin{proof}
  \ref{it:space-ring} \emph{\Cref{thm:rcsp,prop:rcsp-rate}.} The algorithm of \cref{lem:general} with
  $K=K_j$, $e=e_j$ and the algorithm of \cref{lem:iterate} as $\mathcal B$
  uses space $\poly(L+K_j)$.
  No table is stored: the time
  bounds of \cref{lem:amplify,lem:general} add and multiply the times of nested computations, each of which
  is repeated whenever its value is needed. These are sums over assignments,
  as in brute force, or over the maps $\sigma$, searches through the maps
  $\pi$, and steps of time, and hence space, $\poly(L+K_j)$; they are nested
  to depth $O(j)$. At a level with $K$ constraints any two of which share
  variables of width at most $\lambda$, the current assignments and maps take $O(K^2\lambda+K_j^7)$ bits, and
  $K^2\lambda=O(L+BK_j^5+K_j^2)$: this holds for $K=K_j$ and $\lambda=\lambda'$
  in the proof of \cref{lem:general}, and
  $K^2\lambda'\le K'^2\lambda+K^2$ in the proof of \cref{lem:amplify} when
  $K\ge256$. In \cref{thm:rcsp} the level $j$ depends only on~$\varepsilon$, and in
  \cref{prop:rcsp-rate} $K_j\le L$, so both use space $\poly(L)$.

  \emph{\Cref{thm:rcsp-sqrt}.} Its algorithm, built from
  \cref{lem:amplify-pieces}, has the same structure, with maps
  $\sigma\colon Q\to\Theta$ in place of maps $\sigma\colon Q\to\{\rowo,\colo\}$,
  and with $\hat K_j\le L$. A map~$\sigma\colon Q\to\Theta$
  takes $O(\hat g_i^4(\lambda/\lambda_{0,i}+1)\log\lambda_{0,i})$ bits at
  level~$i$, and by \eqref{eq:lambda-pieces} and
  \cref{lem:sqrt-params}\ref{it:par-g},
  $\hat K_i^2\lambda'\le\hat K_{i+1}^2\lambda+O(\hat K_{i+1}^2\log\hat
  K_{i+1})$, so at every level the current assignments take $O(L+B\hat
  K_j^5+\hat K_j^2\log\hat K_j)$ bits. The only other data are the values
  of \cref{lem:pieces} on segments of length at most $\lambda_{0,i}$, each
  computed in time, and hence space, $2^{c_0\lambda_{0,i}}$. For the level
  $j$ that the algorithm uses, only steps with $i<j$ occur and
  $x_02^j\le\log\hat K_j\le\log L$, so
  $2^{c_0\lambda_{0,i}}\le2^{c_0\lambda_{0,j}}\le L^{c_02^{2x_0}/x_0}$, and
  the algorithm uses space $\poly(L)$.

  \emph{The other statements.} Each of them applies the algorithms above to
  instances that it produces one at a time, and combines the results. It
  stores, in addition, the description of the current instance and elements
  of its ring.
  \begin{itemize}
    \item \Cref{cor:main}, the bound for CSPs of \cref{sec:sat} and
      \cref{cor:weighted}: the formulas of \cref{lem:lemmaA} are the leaves
      of a branching tree of depth $(n/\varepsilon)^{O_k(1)}$
      (\cref{sec:formulas}); traversed depth first, it produces them one
      after another in space $(n/\varepsilon)^{O_k(1)}$, where $\varepsilon$
      depends only on $\delta$ and~$k$. The ring of \cref{cor:main} is
      $\Z/2^{n+1}\Z$.
    \item \Cref{cor:rates}: one instance, over $\Z/2^{n'+1}\Z$.
    \item \Cref{thm:weighted-rate}: the first step adds polynomially many
      variables and clauses; the tree of \cref{lem:lemmaA} is traversed as
      above, with $1/\varepsilon\le2\sqrt{\log n}$; for each formula, the
      lists of checks of \cref{prop:checks}\ref{it:checks-list} are found
      one after another in polynomial time from sums that are computed
      before; the profiles of \cref{lem:profile-sum} consist of
      $\bar g^2+\bar g$ integers and are tried one at a time; and a
      constraint function is a sum over the settings of a group, of
      $P_0=\poly(n)$ bits each. The cut-off $\bar\varrho$ enters only the
      test whether a profile is admissible, so the instances do not grow
      with~$\nu$. The rings are $\Ring$ and $\Z/2^{\bar N}\Z$
      with $\bar N=O(n)$.
    \item \Cref{cor:small-width,cor:large-constraints}: one instance, with
      polynomially many new variables and constraints in
      \cref{cor:small-width}\ref{it:sw-structured}.
    \item \Cref{cor:genfun}: one instance over the ring
      $\mathbb T_{N,mW}^{s}$ of its proof,
      whose elements have $N(mW+1)^s=(L+W)^{O(s)}$ bits; \cref{cor:value}
      uses it with $W=h$.
    \item \Cref{cor:wide,cor:costs}: the branching tree in the proof of
      \cref{cor:wide} has depth at most $(A+1)(n+L)$ and is traversed depth
      first; then as for \cref{cor:weighted}, for \cref{cor:costs} over
      the ring $\mathbb T_{N,mW}^{s}$ of its proof, with elements of
      $(n+L+W)^{O(s)}$ bits.
    \item \Cref{cor:linear-constraints,cor:parity-isolation}: as for
      \cref{thm:weighted-rate} and
      \cref{cor:small-width}\ref{it:sw-structured}, over
      $\mathbb T_{n+1,nW}^{s}$ and over $\mathbb T_{1,D}^{1}$ with
      $D=\poly(n,W)$.
    \item The rows (G), (K) and (S) of \cref{tab:weighted} and the rows of
      \cref{tab:further} except its last: the instances are
      written in polynomial time, and the statements above apply to them
      as \cref{sec:weighted-problems,sec:further-algorithms} describe, over
      $\Z/2^\nu\Z$ or $\mathbb T_{\nu,D}^{s}$ with $s\le2$ and with $\nu$
      and $D$ polynomial in the input size and in~$W$.
  \end{itemize}

  \ref{it:space-costs} Each of these algorithms reads its output off the
  coefficients of a polynomial of degree at most $D$ in each of $s$
  indeterminates, which an algorithm of part~\ref{it:space-ring} computes
  over a ring $\mathbb T_{\nu,D}^{s}$; that algorithm works over every
  commutative ring, or over every commutative ring in which $2^\nu=0$.
  Here $D$ is polynomial in the input size and in~$W$, with $W=h$ in
  \cref{cor:value} after its costs are capped. In
  \cref{cor:genfun}\ref{it:genfun-poly} and \cref{cor:costs}, $\nu$ is
  polynomial in the input size, $s$ and~$W$. In
  \cref{cor:parity-isolation}, $\nu=1$. In the other statements the polynomial
  counts assignments by cost, so every coefficient is at most the number
  of assignments, and we take for $\nu$ the least integer for which
  $2^\nu$ exceeds this number, which is polynomial in the input size. This
  is the $\nu$ of the proof of \cref{cor:linear-constraints} and of the
  rows~(K), which enters the time bound of \cref{thm:weighted-rate}, and
  it is at most the $\nu$ of the proofs of \cref{cor:genfun,cor:costs}.
  Compute the coefficients one at a time instead, as described after
  \cref{lem:space-w}: run the algorithm over
  $\mathbb G_{2,\nu,\beta}$, for the least $\beta$ with
  $2^\beta\ge(D+1)^s+1$, with powers of a nonzero Teichm\"uller representative in place of the
  indeterminates. In this ring
  $2^\nu=0$, and its elements have $\beta\nu$ bits with
  $\beta=O(s\log(D+2))$, so by part~\ref{it:space-ring} every run uses
  space polynomial in the input size, $s$, $\log W$ and~$\nu$. The
  coefficients modulo $2^\nu$ determine the output as before
  (\cref{lem:recovery}); they are written out, or compared with the best
  value found so far, as they are computed. The polynomial $\mathsf f$ that
  defines the ring is found in time $2^{O(\beta)}=(D+1)^{O(s)}$, there are
  at most $2(D+1)^{2s}$ runs, and a ring operation takes time
  $\poly(\beta\nu)$, so the time stays within the bound of each statement,
  which absorbs a factor $(D+1)^{O(s)}\poly(\nu)$.
\end{proof}

The last row of \cref{tab:further},
\cref{thm:setcover,thm:packing,cor:chromatic,thm:tsp,thm:subset-cycles} and
\cref{prop:tsp-randomised} state their own space bounds, and the space of
\cref{thm:circuits} is derived after its proof. We do not bound the space
of the algorithm that writes the circuit of \cref{cor:arith-circuits}.

\section{Lean development}\label{app:lean}

The Lean development of this paper, in the directory \texttt{anc} of its
repository~\cite{GaspersRingCSPRepository}, proves every formal statement of this paper in Lean~4, including the remarks
and the rows of \cref{tab:toolkit,tab:weighted,tab:further}, over
Mathlib, the Cslib library of computational models and the
query-complexity library Algolean~\cite{Algolean2026}, with no axioms
beyond the three standard ones of Mathlib. The file \texttt{anc/README.md} names the Lean theorem and the specification file of each
statement, lists the deviations in detail, and maps each step of our proof
to the Anthropic ETH preprint and its Lean development.

\emph{Models.} Statements over an arbitrary commutative ring are stated
for straight-line programs, one for each shape of the instance, whose
length bounds the number of ring operations and evaluations but not the
bookkeeping; \cref{thm:rcsp,thm:rcsp-sqrt,cor:small-width} are also proved
for programs written in polynomial time by one explicit machine.
Statements with a running time are stated for single-tape Turing machines,
with the bit costs of \cref{rem:cost}. Space is counted on every cell of
the tape of the machine and the run that meet the time bound, or, for
register programs, in ring elements; the bounds in $\log W$ of
\cref{prop:space}\ref{it:space-costs} are stated for register programs over
the Galois rings of \cref{lem:space-w}. A randomised algorithm is a
deterministic machine that reads its random choices after the instance.
Lean also proves the cited results that our proofs use: the counting
sparsification of the OpenAI ETH preprint~\cite{OpenAI2026ETH}, without
its space bound, which no claim of polynomial space uses, the
sparsification of Ajaykrishnan, Lokshtanov, Saurabh and
Xue~\cite{AjaykrishnanEtAl2026Hamiltonicity}, and the container lemma of
Campos and Samotij~\cite{CamposSamotij2026}.

\emph{Deviations.} The Lean proof of \cref{thm:rcsp-sqrt} uses a version
of \cref{lem:pieces} with the lower-order term $O(\sqrt\lambda\log(\lambda+2))$
in place of $c_0\log(2\lambda)$, which does not change its bound.
\Cref{cor:main} uses the counting sparsification of the Lean development of
the Anthropic ETH preprint~\cite{Claude2026ETH}, and \cref{lem:lemmaA} is
proved with the bound on the occurrences that \cref{sec:sparsify-clauses}
derives from \cref{prop:hypergraph-sparsify}. \Cref{cor:chromatic} uses
brute force on the $q$-core in place of the algorithm of Bj\"orklund,
Husfeldt and Koivisto~\cite{BjorklundHusfeldtKoivisto2009}, within the
same bound. The last row of \cref{tab:further} uses a hash family built
from polynomial and multiplicative hashing, and \cref{prop:tsp-randomised}
draws one value for each arc once for all containers. \Cref{lem:part-lower}
is proved with the constant $3\cdot10^5$ in place of~$5$,
\cref{lem:lopsided} with $(c/a)^{O(a)}$ in place of $(c/a)^a$ in its
running time on a Turing machine, \cref{thm:circuits}\ref{it:circ-approx}
for gates whose rounded entries are part of the input, and
\cref{cor:arith-circuits} with the constants $0$ and~$1$ and negation as
gates in place of the operand~$-1$.

{\small
  \apptocmd{\thebibliography}{\setlength{\itemsep}{0.15\baselineskip plus 0.1\baselineskip}\setlength{\parsep}{0pt}}{}{}
  \bibliographystyle{plainurl}
  \bibliography{references}
}

\end{document}